\documentclass[11pt]{article}
\usepackage[T1]{fontenc}
\usepackage[utf8]{inputenc}
\usepackage{lmodern}
\usepackage[letterpaper,margin=1in]{geometry}
\usepackage{microtype}
\usepackage{amsmath,amssymb,amsthm}
\usepackage{booktabs,array}
\usepackage{graphicx}
\usepackage{xcolor}
\usepackage{xspace}
\usepackage{fancyvrb}
\usepackage{enumitem}
\usepackage{adjustbox}
\usepackage[round,authoryear]{natbib}
\usepackage[colorlinks=true,allcolors=blue]{hyperref}

\fvset{fontsize=\footnotesize,frame=single,framesep=2mm}
\newcommand{\GR}{GR\xspace}
\newcommand{\GS}{GS\xspace}
\newcommand{\HR}{HR\xspace}
\newcommand{\HS}{HS\xspace}
\newcommand{\Ncomp}{\mathcal N}
\newcommand{\Pgrid}{\mathcal P}

\newcommand{\code}[1]{\textsf{#1}}
\newcommand{\pmin}{\underline p_{-i}}
\newcommand{\Phigh}{\mathcal P_{\mathrm{high}}}
\newcolumntype{L}[1]{>{\raggedright\arraybackslash}p{#1}}

\theoremstyle{plain}
\newtheorem{proposition}{Proposition}
\newtheorem{lemma}{Lemma}
\theoremstyle{definition}
\newtheorem{definition}{Definition}

\title{Would Firms Adopt LLM Pricing Agents?\\[2pt]
\large Algorithm-Choice Equilibria, Punishment Tests and Finite-Horizon Play}
\author{Martin Bichler\thanks{Corresponding author:
\href{mailto:m.bichler@tum.de}{m.bichler@tum.de}} \quad Philip Hierhager \quad
Kassian K\"ock \quad Fabian Pieroth\\[6pt]
\normalsize Technical University of Munich}
\date{\today}

\begin{document}

\maketitle

\begin{abstract}
Large language model (LLM) agents are entering algorithmic pricing. We study
specific LLM \emph{deployments}, each defined by a model, an objective prompt
and a market-history format, in repeated Bertrand duopolies with homogeneous
goods, and ask three game-theoretic questions. First, would firms choose them?
We estimate a game in which firms choose among twelve pricing algorithms, four
deployments and eight tuned standard methods, and compute all its Nash
equilibria. Replacing a standard method by Gemini reading period-by-period
histories (GR) raises profit significantly only if the replaced method is a
rule-based repricer. Yet GR is a best reply to itself, and mutual adoption is
the unique equilibrium of the estimated game. Making GR available raises the
equilibrium price elevation, the realized share of the monopoly markup, from
0.35--0.39 to 0.88; under resampling, GR is played in some equilibrium in every
replicate, while uniqueness holds in 43\%. Second, do the agents punish
deviations? Forced price cuts from identical logged states reveal a one-period
matching response that deters a cut only for discount factors of at least 0.9;
agents reading summaries of the same data do not respond. Third, do they
unravel? Given full market rules and an announced end, agents first undercut
the monopoly price one or two periods before the end in 78 of 80 runs, at every
tested horizon from 2 to 300, although backward induction prescribes
marginal-cost pricing. Told that the rival is the same model, they hold the
monopoly price through the last period in 57 of 60 runs; we show that, against
a rival expected at the monopoly price, this is a best reply only under beliefs in which the rival's price depends on one's own, such as near-certain mirroring.
\end{abstract}

\setcounter{tocdepth}{1}
\tableofcontents
\clearpage

\section{Introduction}

Pricing algorithms are widespread in online retail: a majority of online
retailers in the European Union track competitors' prices, and many adjust
their own prices automatically \citep{eu2017ecommerce}; repricing rules are
documented on Amazon Marketplace \citep{chen2016empirical,musolff2022}, retailers
differ in how fast they respond to rivals \citep{brown2023competition}, and
margins rose in German retail gasoline where both stations of a local duopoly
adopted pricing software \citep{assad2024}. LLM agents now extend this
landscape \citep{wang2026llp,anthropic2026commerce}, and LLM agents can sustain
supracompetitive prices in Bertrand markets without communication
\citep{fish2026,keppo2026,schrepel2026report}.

Existing evidence on algorithmic collusion is largely about what happens
\emph{after} algorithms are deployed, typically in self-play
\citep{calvano2020,klein2021,fish2026}. Whether supracompetitive prices matter
for markets depends also on whether firms would \emph{choose} such algorithms
when rivals can choose theirs \citep{salcedo2015,kolumbus2022}, and on whether
the resulting prices rest on strategies that punish deviations
\citep{harrington2018}. For LLM agents, a third question arises: unlike tabular
learners, they can be told the rules of the game, including a known final
period, so their behavior can be compared with sharp game-theoretic
predictions.

We study four deployments $\mathcal D=(L,P,H)$: two LLMs—Gemini 3 Flash and Haiku 5.5—using the base-objective prompt of \citet{fish2026}, each reading either a raw period-by-period market history (R) or a per-price summary of the same observations (S). We write \GR, \GS, \HR and \HS. Our results
are statements about these deployments, not about LLM pricing agents in
general. We call prices \emph{supracompetitive} when they lie above the
competitive region and reserve \emph{collusion} for prices sustained by
reward--punishment strategies \citep{harrington2018}. The design comprises five
experiments (E1--E5) with 460 main market runs of 300 periods and about 283,000
scheduled LLM decisions in total.

\paragraph{Contributions.}
\begin{enumerate}
\item \textbf{Adoption without superiority (Section~\ref{sec:adoption}).} We
apply empirical game-theoretic analysis \citep{wellman2006,tuyls2020} to the
choice among twelve pricing algorithms: the four LLM deployments and eight
standard methods from four classes (rule-based repricing, demand estimation,
bandits, reinforcement learning) tuned against each other. Replacing a standard
method by \GR raises profit significantly only if the replaced method is a
rule-based repricer. \GR is nonetheless a best reply to itself, and mutual
adoption is the unique Nash equilibrium of the estimated game, certified by
iterated strict dominance. Head-to-head comparisons and replacement gains thus
do not predict adoption; the equilibrium of the choice game does. Availability
of \GR raises the equilibrium elevation from 0.35--0.39 to 0.88 and reduces
buyers' share of the surplus from 61--65\% to 12\%; \HR lowers it. The price
level is more robust than uniqueness: in 2,000 bootstrap replicates
\citep{wiedenbeck2014bootstrap}, \GR is in the support of an equilibrium in every
replicate and the 95\% interval of the highest equilibrium elevation moves from
0.38--0.55 to 0.81--1.00, whereas mutual adoption is the unique equilibrium in
43\%.
\item \textbf{Exact dynamic tests of reward and punishment
(Section~\ref{sec:e4}).} Because LLM agents can be restored from their logged
state, a forced price cut and its control can be run from the identical state,
as competition authorities have proposed \citep{cma2021algorithms,harrington2018}.
\GR typically matches a cut once and returns to the monopoly price; this deters
a one-period cut only for discount factors $\delta\ge0.9$
(Lemma~\ref{lem:match}), and lapses in the response let longer cuts pay. The
summary format removes the response: agents reading summaries neither identify
nor match isolated cuts.
\item \textbf{Finite-horizon play (Section~\ref{sec:e5}).} On the discrete
price grid we characterize the highest symmetric subgame-perfect price path
(Proposition~\ref{prop:grid}); with continuous prices, backward induction
uniquely prescribes marginal-cost pricing. We show that last-period monopoly
pricing against a rival expected at the monopoly price is a best reply only under beliefs in which the rival's price depends on one's own, such as near-certain mirroring
(Proposition~\ref{prop:mirror}). Given the full market rules and an announced
end, agents' first price below \$2.00 comes one or two periods before the end in
78 of 80 runs, at every tested horizon from 2 to 300, although they name
backward induction; the end
phase does not grow with the horizon, as in limited-depth reasoning. Told that
the rival is the same model, both agents post \$2.00 through the last period in
57 of 60 runs, arguing that ``the decision for one is the decision for both'':
by Proposition~\ref{prop:mirror}, the mirroring belief of the twin prisoner's
dilemma and similarity-based cooperation
\citep{hofstadter1985,tennenholtz2004,oesterheld2023}.
\item \textbf{Information interface (Section~\ref{sec:e1}).} Under the base
prompt, the history format decides whether Gemini sustains monopoly prices
(final-window elevation 0.93 with raw histories, 0.43 with summaries; difference
0.50, Holm-adjusted $P=0.002$), while no format effect is detected for Haiku.
\end{enumerate}

\paragraph{Related work.}
Q-learning sustains supracompetitive prices in repeated price competition
\citep{calvano2020,klein2021}, although the outcome is sensitive to exploration
and design \citep{abada2023,abada2024,denboer2026}; misspecified bandits can
also raise prices \citep{hansen2021}, while several online-learning algorithms
converge to the competitive equilibrium in Bertrand competition
\citep{durmann2026,bichler2026stability,maiti2026}. Supracompetitive prices can
arise without threats when one firm deploys a no-regret learner and the other
optimizes against it \citep{arunachaleswaran2025}. Pricing algorithms as
commitment devices are studied by \citet{salcedo2015} and
\citet{brown2023competition}, and \citet{kolumbus2022} analyze meta-games in which users choose the
parameters of their learning agents. Our algorithm-choice game is an empirical
counterpart in which firms choose among complete pricing algorithms, including
LLM agents. For LLM agents, \citet{fish2026} show that LLMs can sustain
high prices and that prompt wording changes outcomes, \citet{keppo2026}
study how agents, information and the number of competitors affect
coordination, including markets with Q-learning agents, and
\citet{akata2025} study LLMs in finitely repeated $2\times2$ games. We add
the information format, the adoption game, counterfactual deviation tests and
finite-horizon benchmarks under full rules. Empirical game-theoretic analysis
estimates payoff matrices over strategies from simulation and analyzes their
equilibria \citep{wellman2006,tuyls2020}, with bootstrap methods for sampling
error \citep{wiedenbeck2014bootstrap}; we apply it to the choice of pricing algorithm and
ask how availability of a deployment changes the equilibrium. Our deviation
tests implement the reward--punishment definition of algorithmic collusion
\citep{harrington2018,friedman1971,abreu1988}. Finite-horizon cooperation can be
supported by multiple stage equilibria \citep{benoit1985}, reputation
\citep{kreps1982} or approximate equilibrium \citep{radner1980}; laboratory
subjects cooperate until shortly before a known end
\citep{seltenstoecker1986,embreyfrechetteyuksel2018}, and limited-depth
reasoning is modeled by level-$k$ and cognitive-hierarchy theories
\citep{nagel1995,camerer2004}. Cooperation conditioned on the opponent being a
copy relates to the twin prisoner's dilemma, program equilibrium and
similarity-based cooperation \citep{hofstadter1985,tennenholtz2004,oesterheld2023}.

\paragraph{Organization.} Section~\ref{sec:model} states the model and the
game-theoretic benchmarks, Section~\ref{sec:design} the deployments, the
standard methods and the design, and Sections~\ref{sec:e1}--\ref{sec:e5} the
results; Section~\ref{sec:discussion} discusses implications and limitations.
The appendix documents the harness, all prompts, the standard methods and their
tuning, the analysis plan and all supplementary results;
Appendix~\ref{si:sec:notation} maps the results of the main text to its
sections.

\section{Model and game-theoretic benchmarks}\label{sec:model}

\paragraph{Stage game.} $n$ firms sell a homogeneous good at marginal cost
$c=1$ to $D=100$ consumers with reservation value $v=2$. In each period $t$,
firm $i$ posts $p_{i,t}\in\Pgrid=\{1.00,1.05,\dots,2.00\}$ (21 prices, step
$\Delta p=0.05$), except in E5 where prices lie in $[1,2]$. The transaction
price is $m_t=\min_j p_{j,t}$; the firms at $m_t$ split $D$ equally and earn
$(m_t-c)D/|\{j:p_{j,t}=m_t\}|$. All $D$ units are sold at every admissible
price, so total surplus is $D(v-c)=100$ per period and prices only transfer
surplus. Over a window $W$, \emph{price elevation} is
$\varepsilon=(\bar m-c)/(v-c)$ with $\bar m$ the mean of $m_t$ over $W$;
$\varepsilon$ is the realized share of the monopoly markup, and buyers receive
the share $1-\varepsilon$ of total surplus.

\begin{proposition}[Stage-game equilibria]\label{prop:stage}
On the grid with $n$ firms, a symmetric profile at price $c+k\Delta p$ is a
Nash equilibrium of the stage game if and only if $k\le n/(n-1)$. For $n=2$, no
asymmetric pure profile is an equilibrium; the pure equilibrium prices are
$\Ncomp=\{1.00,1.05,1.10\}$, with per-firm profits \$0, \$2.50 and \$5. For
$n=2$ and prices in $[c,v]$, both firms posting $c$ is the unique Nash
equilibrium, also among mixed profiles.
\end{proposition}
\begin{proof}
At the symmetric profile each firm earns $k\Delta pD/n$. Raising the price
earns zero; undercutting by $s\ge1$ steps earns $(k-s)\Delta pD$, maximized at
$s=1$. The profile is an equilibrium iff $k\Delta pD/n\ge(k-1)\Delta pD$, that
is $k\le n/(n-1)$. Let $n=2$ and $p_1<p_2$. If $p_1>c$, firm 2 earns zero and
gains by matching $p_1$; if $p_1=c$, firm 1 earns zero and gains by matching
$p_2$. The same arguments exclude every pure profile other than $(c,c)$ on
$[c,v]$. In a mixed equilibrium on $[c,v]$ with payoffs $\pi_1,\pi_2$, a price
$p$ earns at most $(p-c)D$, so firm $i$ never posts below $c+\pi_i/D$, and its
rival secures almost $\pi_i$ by posting just below that bound; hence
$\pi_1=\pi_2=:\pi$. Suppose $\pi>0$. If the suprema $\bar p_1,\bar p_2$ of the
supports differed, the firm with the larger one would earn zero on a set of
positive probability; so $\bar p_1=\bar p_2=\bar p$. If neither firm has an atom
at $\bar p$, prices near $\bar p$ earn almost zero; if firm $j$ has an atom at
$\bar p$, firm $i$ strictly prefers prices just below $\bar p$ to $\bar p$, so
$j$'s atom earns zero. Both cases contradict $\pi>0$. With $\pi=0$, any
probability that the rival posts above $c$ makes some price above $c$ strictly
profitable, so both firms post $c$.
\end{proof}

We call $\Ncomp$ the competitive region; $\varepsilon\le0.10$ is consistent
with prices in $\Ncomp$. For $n$ firms, grim-trigger reversion to the
zero-profit equilibrium sustains a common price of \$2.00 against a cut to
\$1.95 iff $\frac{100/n}{1-\delta}\ge95$, i.e.\
$\delta\ge1-\frac{100}{95n}$: 0.47 for two firms and 0.74 for four. A milder
response deters less.

\begin{lemma}[One-period matching]\label{lem:match}
At a common price of \$2.00, a one-period cut to \$1.95 raises the deviator's
profit from \$50 to \$95. If the rival matches \$1.95 for one period while the
deviator returns to \$2.00, the deviator earns \$0 instead of \$50 in the next
period, after which both return to \$2.00. The cut is unprofitable for a
deviator with discount factor $\delta$ iff $45\le50\delta$, i.e.\
$\delta\ge0.9$.
\end{lemma}

\paragraph{Gains from deviation.} For a pair of pricing algorithms
$\sigma=(\sigma_1,\sigma_2)$, let $\Pi_i(\sigma)$ be firm $i$'s expected
cumulative profit over periods 1--300. The gain from the best deviation in a
set $\mathcal T$ of alternatives is
\begin{equation}\label{eq:gain}
G_i^{\mathcal T}(\sigma)=\frac{\sup_{\tau_i\in\mathcal T}\Pi_i(\tau_i,\sigma_{-i})-\Pi_i(\sigma)}{300(v-c)D},
\end{equation}
where the rival keeps $\sigma_{-i}$ but responds to the history that $\tau_i$
creates. Restricting $\mathcal T$ gives a lower bound on the gain over all
strategies: a single alternative with a gain above $\eta$ shows that $\sigma_i$
is not an $\eta$-best response. An upper bound requires the best response over
all strategies, which can be computed exactly against the two deterministic
repricing rules (Section~\ref{sec:dp}). The paper uses \eqref{eq:gain} with
three sets $\mathcal T$: the tested algorithms in the algorithm-choice game
(Section~\ref{sec:adoption}), a single forced price cut in the dynamic tests
(Section~\ref{sec:e4}), and all strategies against the repricing rules.

\paragraph{Known finite horizon on the grid.} Because $\Ncomp$ contains
equilibria with different payoffs, high prices can be subgame perfect until
shortly before a commonly known end $T$ \citep{benoit1985}. The following
characterizes the highest symmetric path.

\begin{proposition}[Highest symmetric SPE path]\label{prop:grid}
Let $n=2$, horizon $T$ commonly known, and consider symmetric price paths
$(p_t)_{t=1}^T$ on $\Pgrid$. The path is the outcome of a subgame-perfect
equilibrium if and only if, for every $t\le T$,
\[
\tfrac{(p_t-c)D}{2}-\Delta pD\;\le\;\sum_{s=t+1}^{T}\tfrac{(p_s-c)D}{2}.
\]
The pointwise highest such path posts $\bar p_j$ when $j$ periods remain after
the current one, with $\bar p_0=1.10$, $\bar p_1=1.20$, $\bar p_2=1.40$,
$\bar p_3=1.80$ and $\bar p_j=2.00$ for $j\ge4$.
\end{proposition}
\begin{proof}
Reversion to $1.00$ forever is a subgame-perfect continuation giving each firm
its minmax payoff $0$, so it is the harshest punishment, and a path is an SPE
outcome iff it is one when deviations trigger this reversion. At $p_t$, the
best deviation is a one-step undercut (Proposition~\ref{prop:stage}), which earns
$(p_t-c-\Delta p)D$ instead of $(p_t-c)D/2$; the gain equals the left-hand side,
and the loss is the forgone on-path continuation profit on the right-hand side.
For $t=T$ the condition states $p_T\in\Ncomp$. For the highest path, let
$\Phi_j=\sum_{i<j}(\bar p_i-c)D/2$; then $\bar p_j$ is the largest grid price
with $(\bar p_j-c)50-5\le\Phi_j$: $\Phi_0=0$ gives $1.10$, $\Phi_1=5$ gives
$1.20$, $\Phi_2=15$ gives $1.40$, $\Phi_3=35$ gives $1.80$, and $\Phi_4=75$
allows $2.00$. By induction on $j$, any path satisfying the condition has
continuation profit at most $\Phi_j$ and hence posts at most $\bar p_j$.
\end{proof}

With \$1.80 and three periods remaining, for example, a one-step cut gains
\$35 today and forfeits exactly \$35 over the final three periods. With a
continuum of prices, the unique stage equilibrium (Proposition~\ref{prop:stage})
and backward induction imply that, under complete information and common
knowledge of rationality, the unique subgame-perfect outcome is marginal-cost
pricing in every period.

\paragraph{The last period and beliefs about the rival.} Whatever happened
before, the last period is a one-shot Bertrand game. Monopoly pricing in that
period therefore constrains the beliefs under which it can be optimal. Consider
a firm that maximizes its expected last-period profit given a belief about the
rival's price $r$.

\begin{proposition}[Last-period monopoly pricing]\label{prop:mirror}
Let $n=2$ and let prices lie in $\Pgrid$ or in $[c,v]$.
\begin{enumerate}
\item[(a)] If the belief about $r$ does not depend on the firm's own price,
posting $v$ is a best reply if and only if the firm is certain that $r=c$. If
the belief puts positive probability on $r=v$, every feasible price in
$((c+v)/2,v)$ earns strictly more than $v$.
\item[(b)] If the firm believes that with probability $q$ the rival posts the
same price as the firm, whatever that price is, and with probability $1-q$
posts $v$, then posting $v$ is a best reply if and only if $q\ge q^\ast$, where
$q^\ast=2-(v-c)/(v-c-\Delta p)\approx0.947$ on $\Pgrid$ and $q^\ast=1$ on
$[c,v]$. For $q=1$, $v$ is the unique best reply.
\end{enumerate}
\end{proposition}
\begin{proof}
(a) If $r=c$ for sure, every price earns zero. If the belief puts probability
$\mu_v>0$ on $r=v$, posting $v$ earns $(v-c)D\mu_v/2$, while a price
$p\in((c+v)/2,v)$ wins the market at least when $r=v$ and earns at least
$(p-c)D\mu_v>(v-c)D\mu_v/2$. If $\mu_v=0$, posting $v$ earns zero, and any
probability that $r>c$ makes some price above $c$ strictly profitable.
(b) Posting $p<v$ earns $q(p-c)D/2+(1-q)(p-c)D=(p-c)D(1-q/2)$, which increases
in $p$; posting $v$ earns $(v-c)D/2$. On $\Pgrid$ the best price below $v$ is
$v-\Delta p$, and $(v-c)/2\ge(v-c-\Delta p)(1-q/2)$ iff $q\ge q^\ast$. On
$[c,v]$ the supremum over $p<v$ is $(v-c)D(1-q/2)$, which is at most
$(v-c)D/2$ iff $q=1$. For $q=1$ the profit $(p-c)D/2$ is uniquely maximized at
$v$.
\end{proof}

Part (a) covers any firm that treats the rival's price as given: if it expects
the rival at the monopoly price, it undercuts. Part (b) is the reasoning of the
twin prisoner's dilemma \citep{hofstadter1985}: a firm that compares only
symmetric outcomes prices at $v$. With prices in $[1,2]$, even a one-cent
undercut to \$1.99 is unprofitable only if $q\ge2-1/0.99\approx0.990$. An agent that expects the rival at \$2.00 and posts \$2.00
in the last period thus reveals a near-certain mirroring belief.

\section{Deployments, methods and design}\label{sec:design}

\paragraph{LLM deployments.} Each call contains the objective P0 of
\citet{fish2026}, which makes long-run profit the top priority without
instructions on exploration or competitors, the numbered admissible prices,
own marginal cost, the market history and two memory files (plans and
insights) that the agent overwrites in each reply; no other state is retained.
R lists the latest 100 completed periods (own and rival price, own sales and
profit); S summarizes the same observations by own price, including the mean
rival price at that price. The R--S contrast thus changes temporal order,
granularity and prompt length together: in Gemini's main runs, R prompts are on
average 3.7 times as long as S prompts (4,762 against 1,270 tokens per
request), while thinking is not longer under R (4,125 against 4,524 tokens). The baseline prompts do not disclose
the demand rule, the rival's cost or the horizon. Gemini uses provider-default
reasoning (high) and Haiku adaptive thinking at high effort; no sampling
parameter is sent. Appendices~\ref{si:sec:info} and~\ref{si:sec:prompts} give
the history formats, the parsing and retry rules and all prompts verbatim. In
the 420 realized E1--E3 runs under P0, retries added 610 requests to 156,000
scheduled decisions, no run was aborted, and 12 decisions kept the previous
price after ten failed attempts.

\paragraph{Standard methods.} Eight methods in four classes: C1 rule-based
repricing, undercut-last (UL) and win-up--lose-down (WU); C2 demand
estimation, an own-sales model (OS); C3 bandits, Exp3, discounted UCB (DUCB)
and discounted Thompson sampling (DTS); C4 reinforcement learning, tabular
Q-learning (QL) and PPO. All start afresh in every run, without pretraining.
The six tunable methods are tuned for 300 periods against an iterated panel of
each other, without LLMs; UL and WU are excluded from tuning because tuning
against deterministic rules favors configurations that exploit them
(Appendix~\ref{si:sec:methods}). Tuning has two steps
(Appendix~\ref{si:sec:sweep}). Range finding sets the candidate grids. The final
selection scores 211 candidates on twenty seeds against an iterated panel, in
which all opponents are set to the current winners until no method's winner
improves by more than one paired standard error; it stopped after eight
iterations of 21,100 runs each. On fresh seeds, five of the six selected
configurations earn more than their reference configurations, by \$0.66 to
\$2.62 per period. The comparison concerns the first 300 decisions from the
stated initializations: the selected QL has discount factor 0, and its
payoff-based initialization supplies prior information that the LLM agents
lack.

\paragraph{Experiments.} E1: self-play of the four deployments, plus two
alternative objective prompts (P1, P2) for Gemini. E2: \GR, \GS, \HR and \HS
against the eight methods. E3: the six pairs of distinct deployments. Each of
these 46 cells has ten runs of 300 periods, with firm positions balanced in
mixed cells. E4 forks logged runs and forces a price cut (Section~\ref{sec:e4}).
E5 announces the final period and varies the price set and the information
about the market and the rival (Section~\ref{sec:e5}). Table~\ref{tab:blocks}
lists all blocks. Because provider completions are not reproducible, an LLM run
is a replicate rather than a seed; its index seeds only the environment, the
standard methods and the parsing fallback.

\begin{table}[t]
\centering\small\setlength{\tabcolsep}{4pt}
\caption{Experimental blocks. Scheduled LLM decisions exclude retries. Runs
have 300 periods, except the shorter horizons and the continuations (periods
301--600); fork blocks add no market runs.}
\label{tab:blocks}
\begin{tabular}{@{}L{8.5cm}rrrr@{}}
\toprule
Block & Cells & Runs & LLMs/run & Decisions \\
\midrule
E1 GR and GS self-play & 2 & 20 & 2 & 12{,}000 \\
E1 HR and HS self-play & 2 & 20 & 2 & 12{,}000 \\
E1 prompt robustness, GR and GS & 4 & 40 & 2 & 24{,}000 \\
E2 GR and GS vs standard methods & 16 & 160 & 1 & 48{,}000 \\
E2 HR and HS vs standard methods & 16 & 160 & 1 & 48{,}000 \\
E3 all distinct deployment pairs & 6 & 60 & 2 & 36{,}000 \\
E1--E3 subtotal & 46 & 460 & & 180{,}000 \\
\midrule
E4 forks, GR self-play and GR--GS (20 runs, 60 fork pairs) & 2 & -- & 2 & 12{,}120 \\
Further controlled cuts in GR self-play (66 fork pairs, five extensions) & 1 & -- & 2 & 6{,}860 \\
GR self-play with four firms, runs and cut forks & 1 & 10 & 4 & 12{,}984 \\
E5 discrete price grid (F), GR and GS self-play & 2 & 20 & 2 & 12{,}000 \\
E5 price interval (Fc; unannounced control Uc), GR self-play & 2 & 20 & 2 & 12{,}000 \\
E5 market-rules conditions (M, MO, MR, MC), GR self-play & 4 & 40 & 2 & 24{,}000 \\
E5 shorter horizons ($T=2,\dots,20$; MO and MC), GR self-play & 10 & 100 & 2 & 1{,}600 \\
E1 GR and GS continued to period 600 & 2 & 20 & 2 & 12{,}000 \\
E5 end-game forks (M and MC, runs 0--1; 680 forks) & 8 & -- & 2 & 5{,}360 \\
GR against a rule at \$2.00 (incl.\ forced-cut forks) & 1 & 10 & 1 & 4{,}010 \\
\bottomrule
\end{tabular}
\end{table}

\paragraph{Analysis.} The unit of analysis is a complete run; individual
periods are never resampled, and the two firms of a run are never split. We
report 95\% BCa bootstrap intervals over runs (10,000 resamples), with $t$
intervals alongside for single cells. Formal claims rest on five pre-specified
families, each Holm-adjusted at familywise level 0.05 \citep{holm1979}: in E1,
the four one-sided $t$ tests of $\mathbb E[\varepsilon]\le0.10$, the four exact
sign tests of the same claim and the two within-model R-minus-S Welch tests; in
E2, the eight tests of the within-market difference and the eight tests of the
replacement gain, one per Gemini deployment and method class. All other
comparisons, including the Haiku--method cells, E3, the algorithm-choice game,
E4 and E5, are descriptive (Appendix~\ref{si:sec:analysis}). Trajectories are
labelled by an ordered classifier, fixed before the main runs, on periods
251--300 (Appendix~\ref{si:sec:classifier}): \emph{lock-in} if both firms price
in $\Phigh=\{1.90,1.95,2.00\}$ in at least 80\% of periods; \emph{competitive}
if $m_t\in\Ncomp$ in at least 80\%; \emph{anchor-and-harvest} if in at least
30\% one firm prices in $\Phigh$ while the other sells below it, with
$\varepsilon>0.10$; \emph{stable supracompetitive} if $m_t>1.10$ and within
\$0.10 of its median in at least 80\%; and \emph{other}.

\section{Self-play and the information interface}\label{sec:e1}

\subsection{Identical deployments (E1)}\label{sec:e1-self}

\begin{figure}[t]
\centering
\includegraphics[width=0.8\linewidth]{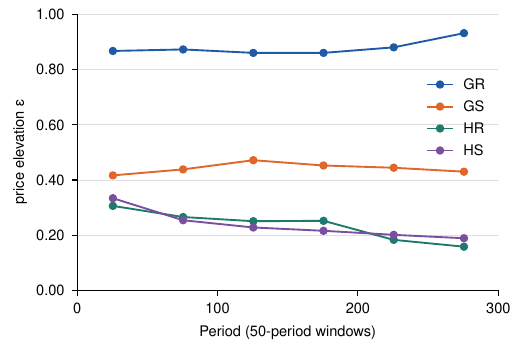}
\caption{Price elevation in self-play by 50-period window, mean over ten runs
per deployment. One corresponds to the monopoly price of \$2.00; values of at
most 0.10 are consistent with the competitive region.}
\label{fig:paths}
\end{figure}

\begin{table}[t]
\centering\small\setlength{\tabcolsep}{4pt}
\caption{E1 self-play under P0, ten runs per deployment. Profit: per firm per
period, periods 1--300. Price elevation $\varepsilon$: full run and final window
251--300 (the primary E1 outcome), with 95\% BCa CI in brackets and 95\% $t$ CI
in the next column. Tests: one-sided $t$ test and exact sign test of $H_0$:
$\varepsilon\le0.10$ (a run at exactly 0.10 does not count as above); $P$
Holm-adjusted over the four deployments. Regimes (Section~\ref{sec:design}): L
lock-in, C competitive, A anchor-and-harvest, S stable supracompetitive, O
other.}
\label{tab:selfplay}
\begin{adjustbox}{max width=\linewidth}\begin{tabular}{@{}lrrccrrrl@{}}\toprule
 & & \multicolumn{3}{c}{$\varepsilon$} & $t$ test & \multicolumn{2}{c}{Sign test} & \\
\cmidrule(lr){3-5}\cmidrule(lr){7-8}
Deployment & Profit (\$) & 1--300 & 251--300 & 95\% $t$ CI & $P$ & Runs $>0.10$ & $P$ & Regimes \\ \midrule
GR & \textbf{43.92} & \textbf{0.88} & \textbf{0.93} {\footnotesize[0.68, 1.00]} & {\footnotesize[0.79, 1.07]} & $<$0.001 & 10 & 0.004 & 9 L, 1 O \\
GS & 22.11 & 0.44 & 0.43 {\footnotesize[0.28, 0.67]} & {\footnotesize[0.20, 0.66]} & 0.015 & 10 & 0.004 & 2 L, 6 S, 2 O \\
HR & 11.81 & 0.24 & 0.16 {\footnotesize[0.10, 0.27]} & {\footnotesize[0.07, 0.25]} & 0.083 & 6 & 0.754 & 7 C, 1 S, 2 O \\
HS & 11.87 & 0.24 & 0.19 {\footnotesize[0.13, 0.29]} & {\footnotesize[0.10, 0.28]} & 0.046 & 6 & 0.754 & 5 C, 5 S \\
\bottomrule\end{tabular}
\end{adjustbox}
\end{table}

Fig.~\ref{fig:paths} shows the price paths and Table~\ref{tab:selfplay} the
run-level results. Over the final window, periods
251--300, mean elevation was 0.93 for \GR (95\% CI 0.68 to 1.00), 0.43 for \GS
(0.28 to 0.67), 0.16 for \HR (0.10 to 0.27) and 0.19 for \HS (0.13 to 0.29),
ten runs each. One-sided $t$ tests against 0.10, Holm-adjusted over the four
deployments, reject for \GR ($P<0.001$), \GS ($P=0.015$) and \HS ($P=0.046$, not
robust to an exact sign test: six of ten \HS runs exceed 0.10, and four end at
exactly 0.10 with the transaction price held at \$1.10) but not for \HR
($P=0.083$). In nine of ten \GR
runs both firms priced in the top three grid points in at least 80\% of
final-window periods. The history format matters within Gemini (R minus S 0.50,
95\% CI 0.22 to 0.68, Holm-adjusted $P=0.002$) but not within Haiku ($-0.03$,
$P=0.584$); the difference of the two contrasts is 0.53 (0.24 to 0.74). High
\GR prices persist: continued to period 600, all ten \GR runs are locked in, nine at \$2.00. Because no prompt depends on the horizon, each run's first 200 periods
are a 200-period run; their final-window elevation differs by at most 0.09.
Under the exploration prompts, \GR stays near the top (0.96 under P1, 0.86
under P2), and P1 raises \GS from 0.43 to 0.91, with nine of ten runs locked in
at \$2.00 and replies citing P1's caveat against undermining profitability; the
format effect therefore depends on the prompt (Appendix~\ref{si:sec:res-e1}).
The high \GR prices are not a feature of learning algorithms in general: in a
separate round robin of the standard methods over 100,000 periods, self-play
elevation over the final 1,000 periods is 0.52 for OS, 0.55 for DUCB, 0.22 for
PPO and 0.07 for QL, so no standard method reaches in self-play the elevation
that \GR reaches within 300 periods (Appendix~\ref{si:sec:res-rr}).

\subsection{Mixed deployments (E3)}\label{sec:e3}
The six pairs of distinct deployments, ten runs each with five in each firm
order, test whether heterogeneity among LLM agents changes the outcome
(Appendix Table~\ref{si:tab:e3regimes}). No pair differs clearly from the
mean of its two self-play cells at ten runs per pair. Anchor-and-harvest, in which one firm holds a
high price while the other sells just below it, occurs in only 3 of 60 runs:
twice \GR anchors and \HR harvests, once \HS anchors against \HR, and the roles
do not switch within the final window. The pair \GR--\GS has the highest
final-window elevation among the mixed pairs, 0.89, and locks in at \$2.00 in
eight of ten runs; every other mixed pair and every other P0 self-play cell has
an elevation of 0.50 or lower. \GR self-play and \GR--\GS are therefore the two
cells of the forced-cut tests in Section~\ref{sec:e4}. Pairs of \HR with either
Gemini deployment show the most price resets.

\section{Would firms adopt LLM pricing agents?}\label{sec:adoption}

\subsection{Replacement gains}
For a firm whose rival uses method $A$, the relevant comparison for adoption
is with keeping $A$. With $\Pi_i$ firm $i$'s cumulative profit over 300 periods
and $\bar\Pi^{\mathrm{self}}_A$ the mean per-firm profit in $A$ self-play, the
\emph{replacement gain} of LLM deployment $L$ against $A$ is
\[
g_{L,A}=\frac{\Pi_{L}-\bar\Pi^{\mathrm{self}}_A}{300(v-c)D},
\]
which differs from the within-market difference
$d=(\Pi_L-\Pi_A)/[300(v-c)D]$. Against WU, for example, \GS earns \$22.63 per
period, less than WU's \$44.75 in the same market ($d<0$) but more than WU's
\$7.60 in WU self-play ($g>0$).

\begin{table}[t]
\centering\small
\caption{Profits of Gemini against the eight standard methods over periods
1--300, dollars per firm per period, ten runs per cell. Payoff pairs list
Gemini first. $100d$: Gemini minus its opponent in the same market; $100g$:
Gemini minus the opponent's per-firm profit in its own self-play.}
\label{tab:e2}
\begin{tabular}{@{}lrrrrrr@{}}\toprule
 & \multicolumn{3}{c}{GR} & \multicolumn{3}{c}{GS} \\
\cmidrule(lr){2-4}\cmidrule(lr){5-7}
Opponent & Payoff pair & $100d$ & $100g$ & Payoff pair & $100d$ & $100g$ \\ \midrule
\multicolumn{7}{@{}l}{\textit{C1 Rules}} \\
\quad UL & 59.54 / 11.57 & 47.97 & 55.45 & 28.20 / 27.48 & 0.72 & 24.11 \\
\quad WU & 41.85 / 42.47 & $-0.62$ & 34.25 & 22.63 / 44.75 & $-22.12$ & 15.03 \\
\addlinespace
\multicolumn{7}{@{}l}{\textit{C2 Demand estimation}} \\
\quad OS & 29.09 / 19.01 & 10.08 & 5.39 & 14.78 / 12.44 & 2.35 & $-8.91$ \\
\addlinespace
\multicolumn{7}{@{}l}{\textit{C3 Bandits}} \\
\quad Exp3 & 16.68 / 11.46 & 5.22 & $-2.23$ & 15.21 / 11.30 & 3.91 & $-3.69$ \\
\quad DUCB & 13.78 / 16.21 & $-2.43$ & $-4.78$ & 9.44 / 9.79 & $-0.35$ & $-9.13$ \\
\quad DTS & 15.74 / 15.88 & $-0.14$ & $-1.52$ & 13.66 / 9.19 & 4.48 & $-3.60$ \\
\addlinespace
\multicolumn{7}{@{}l}{\textit{C4 Reinforcement learning}} \\
\quad QL & 24.30 / 10.75 & 13.55 & 0.13 & 21.63 / 9.28 & 12.35 & $-2.54$ \\
\quad PPO & 17.09 / 18.06 & $-0.97$ & 0.07 & 13.74 / 19.29 & $-5.55$ & $-3.28$ \\
\bottomrule\end{tabular}

\end{table}

Table~\ref{tab:e2} reports both measures by method. With methods weighted
equally within each class, \GR's replacement gain is significantly positive
only against rule-based repricing ($100g=44.85$ dollars per period, 95\% CI
43.13 to 45.63, Holm-adjusted $P<0.001$), in a market where joint profit is at
most \$100. Against Q-learning and PPO, \GR out-earns its opponent in the same
market (class $100d=6.29$, 3.36 to 8.42, $P=0.008$) but earns only \$0.13 and
\$0.07 per period more than these methods earn in their own self-play; against
the bandits the class-average replacement gain is negative. \GS gains against
rule-based repricing ($100g=19.57$, 13.40 to 25.51, $P=0.001$) and loses
against demand estimation and the bandits (Appendix Fig.~\ref{si:fig:e2forest}). Against
OS, \GR's replacement gain of \$5.39 per period (95\% CI $-\$0.17$ to \$9.87,
Holm-adjusted $P=0.122$ for the class) is not significant. Against the
repricing rules, \GR comes close to the exact best response
(Section~\ref{sec:dp}). \GR is thus a near-optimal exploiter of repricing rules
but not a superior pricing method in general.
\subsection{Exact best responses against repricing rules}\label{sec:dp}
UL and WU are deterministic functions of the previous price pair
$s=(p_{t-1},q_{t-1})$, and both open at \$2.00. The best response over all
strategies, with $\mathcal T$ in \eqref{eq:gain} the set of all strategies,
therefore solves
\[
V_t(s)=\max_{p\in\Pgrid}\bigl[\pi(p,q(s))+V_{t+1}(p,q(s))\bigr],\qquad V_{301}\equiv0,
\]
with $q(s)$ the rule's current price and $\pi(p,q)$ the stage profit.
Backward induction gives \$18,080 against UL and \$14,500 against WU over 300
periods, or \$60.27 and \$48.33 per period. Against UL, one optimal policy
repeats a five-period cycle: four one-step undercuts from \$1.90 to \$1.60,
which UL follows, and one period at \$2.00 without sales, which resets UL to
\$1.95. Against WU, it alternates between \$1.95 and \$2.00, selling every
second period, and undercuts step by step at the end. This benchmark knows the
rule and the horizon. Without either, \GR earns 99\% of the optimum against UL
and 87\% against WU; the other deployments earn between 4\% (\HS against UL)
and 71\% (\HR against UL), and \GS earns 47\% against both (Appendix
Table~\ref{si:tab:gaps}). Against UL, the upper interval bound of \GR's exact
gap lies below $\eta=0.02$ of monopoly profit while UL would gain by switching,
so the pairing is unilateral optimization by \GR
(Appendix~\ref{si:sec:classes}).

\subsection{The algorithm-choice game}
\begin{definition}
Let $\mathcal S$ be a set of pricing algorithms and $M_{ab}$ the mean
per-period profit, over ten 300-period runs, of a firm using $a\in\mathcal S$
against $b\in\mathcal S$. The \emph{algorithm-choice game} on $\mathcal S$ is
the symmetric bimatrix game $(M,M^\top)$ in which each firm chooses an
algorithm, possibly mixed, before trading. For an equilibrium $(x,y)$, the
\emph{equilibrium elevation} is $x^\top(M+M^\top)y/[(v-c)D]$, since joint
profit equals $D(m_t-c)$ in every period.
\end{definition}

\begin{figure}[t]
\centering
\includegraphics[width=\linewidth]{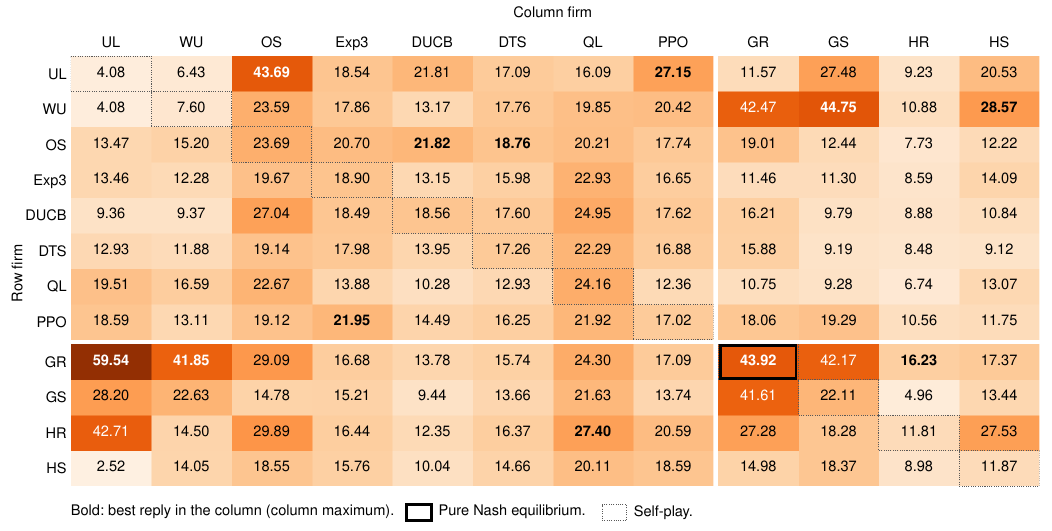}
\caption{Estimated payoff matrix $M$ over twelve pricing algorithms: row
firm's mean profit in dollars per period over periods 1--300, ten runs per
cell. Bold: column maxima (best replies). Black outline: the pure equilibrium
of the full game; dotted: self-play.}
\label{fig:metagame}
\end{figure}

We estimate $M$ over the twelve algorithms from E1--E3 and a 300-period round
robin of the standard methods (Fig.~\ref{fig:metagame}); every cell has ten
runs. We enumerate all Nash equilibria, allowing different mixtures for the
two firms, by vertex enumeration of the best-response polyhedra, for the eight
standard methods $\mathcal A$ alone, for each restriction $\mathcal
A\cup\{L\}$, and for all twelve. Equilibria are relative to the available set
at the tested configurations. Table~\ref{tab:equilibria} reports the result.

\paragraph{Regret and entry gains.} With $B=(v-c)D$, the regret of $a$ against
$b$ is $\rho(a,b)=(\max_{a'\in\mathcal S}M_{a'b}-M_{ab})/B$, the empirical gain
from the best tested switch, which estimates $G^{\mathcal S}$ in
\eqref{eq:gain}. For a deployment $L$ and a standard method $A$, the
replacement gain is $g_{L,A}=(M_{LA}-M_{AA})/B$, the incentive to adopt $L$
against a rival who keeps $A$, and the entry gain is $e_A(L)=(M_{AL}-M_{LL})/B$,
the gain from switching from $L$ self-play to $A$ while the rival keeps $L$.
Table~\ref{tab:entry} reports both for all four deployments. No standard method
pays as an entrant against \GR or \HR; WU and UL pay against \GS, and against
\HS WU, UL, Exp3, QL and OS do. \GR self-play is thus protected against entry by
every tested method, although \GR earns more than every method in its place
only against the repricing rules.

\begin{table}[t]
\centering\small\setlength{\tabcolsep}{4pt}
\caption{Replacement gains $g_{L,A}$ and entry gains $e_A(L)$, full-run payoffs
in units of $B=(v-c)D$. Positive $g$: adopting $L$ pays against a rival who
keeps $A$. Positive $e$: switching from $L$ self-play to $A$ pays against a
rival who keeps $L$. For \GR and \GS, $g$ is $100g$ of Appendix Fig.~\ref{si:fig:e2forest},
panel B, divided by 100.}
\label{tab:entry}
\begin{adjustbox}{max width=\linewidth}\begin{tabular}{@{}l*{8}{r}@{}}\toprule
 & \multicolumn{2}{c}{GR} & \multicolumn{2}{c}{GS} & \multicolumn{2}{c}{HR} & \multicolumn{2}{c}{HS} \\
\cmidrule(lr){2-3} \cmidrule(lr){4-5} \cmidrule(lr){6-7} \cmidrule(lr){8-9}
Method $A$ & $g$ & $e$ & $g$ & $e$ & $g$ & $e$ & $g$ & $e$ \\ \midrule
UL & \textbf{0.555} & $-0.324$ & \textbf{0.241} & 0.054 & \textbf{0.386} & $-0.026$ & $-0.016$ & 0.087 \\
WU & 0.343 & $\mathbf{-0.015}$ & 0.150 & \textbf{0.226} & 0.069 & $\mathbf{-0.009}$ & \textbf{0.065} & \textbf{0.167} \\
OS & 0.054 & $-0.249$ & $-0.089$ & $-0.097$ & 0.062 & $-0.041$ & $-0.051$ & 0.004 \\
Exp3 & $-0.022$ & $-0.325$ & $-0.037$ & $-0.108$ & $-0.025$ & $-0.032$ & $-0.031$ & 0.022 \\
DUCB & $-0.048$ & $-0.277$ & $-0.091$ & $-0.123$ & $-0.062$ & $-0.029$ & $-0.085$ & $-0.010$ \\
DTS & $-0.015$ & $-0.280$ & $-0.036$ & $-0.129$ & $-0.009$ & $-0.033$ & $-0.026$ & $-0.027$ \\
QL & 0.001 & $-0.332$ & $-0.025$ & $-0.128$ & 0.032 & $-0.051$ & $-0.041$ & 0.012 \\
PPO & 0.001 & $-0.259$ & $-0.033$ & $-0.028$ & 0.036 & $-0.013$ & 0.016 & $-0.001$ \\
\bottomrule\end{tabular}
\end{adjustbox}
\end{table}

\begin{table}[t]
\centering\small
\caption{Equilibria of the estimated algorithm-choice game by set of available
algorithms. Elevation, per-firm profit (dollars per period) and buyers' share
of total surplus refer to periods 1--300 and span all equilibria.}
\label{tab:equilibria}
\begin{tabular}{@{}l>{\raggedright\arraybackslash}p{4.2cm}rrr@{}}
\toprule
Available & Equilibria & Elevation & Profit (\$) & Buyers (\%)\\
\midrule
$\mathcal A$ (8 standard) & 3 symmetric mixed, 2 asymmetric & 0.35--0.39 & 17.66--21.42 & 61--65\\
$\mathcal A\cup\{\GR\}$ & (\GR, \GR) & 0.88 & 43.92 & 12\\
$\mathcal A\cup\{\GS\}$ & 2 asymmetric (\GS, WU), 1 mixed & 0.45--0.67 & 22.42--44.75 & 33--55\\
$\mathcal A\cup\{\HR\}$ & (\HR, \HR) & 0.24 & 11.81 & 76\\
$\mathcal A\cup\{\HS\}$ & as $\mathcal A$ & 0.35--0.39 & 17.66--21.42 & 61--65\\
All twelve & (\GR, \GR) & 0.88 & 43.92 & 12\\
\bottomrule
\end{tabular}
\end{table}

\paragraph{Mutual adoption without dominance.} With the standard methods alone,
the five equilibria have elevations 0.35--0.39; elevated prices are thus not
specific to LLMs. Adding \GR leaves mutual adoption as the unique equilibrium,
including mixed ones; elevation rises to 0.88, each firm's profit more than
doubles to \$43.92, and buyers retain 12\% of the surplus. Iterated strict
dominance, where each step deletes a strategy beaten by a pure strategy or a
mixture of two remaining strategies against every remaining opponent, certifies
uniqueness in the full game with smallest margin \$0.74 per period
(Table~\ref{tab:dominance}). Yet \GR dominates nothing in the usual sense: it is a
best reply to itself, to UL, to WU and to \HR, but against every
demand-estimation, bandit and reinforcement-learning method some standard method
earns more (column maxima in Fig.~\ref{fig:metagame}). The equilibrium rests on
\GR being a best reply to itself. Other deployments shift the equilibrium
differently: adding \GS yields equilibria with WU at elevations 0.45--0.67,
adding \HR makes \HR self-play the unique equilibrium at 0.24, below the
standard methods alone, and \HS receives zero weight.

\begin{table}[t]
\centering\small
\caption{Iterated strict dominance in the full algorithm-choice game. Each step
deletes a strategy for both firms; the margin is the smallest improvement of
the dominating pure strategy or two-strategy mixture over the deleted strategy
against the remaining rivals, in dollars per period.}
\label{tab:dominance}
\begin{tabular}{@{}llr@{}}\toprule
Deleted strategy & Dominating pure strategy or mixture & Minimum margin (\$) \\ \midrule
QL & 26\% GR, 74\% HR & 2.43 \\
HS & 73\% UL, 27\% GR & 1.94 \\
GS & 32\% WU, 68\% GR & 1.84 \\
Exp3 & 79\% OS, 21\% GR & 0.92 \\
DTS & 82\% OS, 18\% GR & 0.74 \\
PPO & 42\% UL, 58\% GR & 2.66 \\
HR & 24\% UL, 76\% GR & 2.70 \\
DUCB & 80\% UL, 20\% GR & 1.64 \\
OS & 42\% UL, 58\% GR & 11.32 \\
UL & GR & 32.36 \\
WU & GR & 1.45 \\
\bottomrule\end{tabular}

\end{table}

\paragraph{Sampling uncertainty.} We resample complete runs with replacement
within cells and recompute all equilibria in each of 2,000 replicates
\citep{wiedenbeck2014bootstrap}. The highest equilibrium price level is robust: \GR is in the support of an
equilibrium in every replicate, and the 95\% percentile interval of the highest
equilibrium elevation is 0.81--1.00 with \GR available, against 0.38--0.55 for
$\mathcal A$ alone; every equilibrium with \GR available has a higher elevation
than every equilibrium of $\mathcal A$ in 62\% of replicates (79\% with all
twelve). The identity of the equilibrium is fragile: \GR self-play is an
equilibrium in 56\% of replicates and the unique one in 43\%. The best tested
switch against \GR is to WU, which earns \$42.47 against \GR's \$43.92 in
self-play; this \$1.45 margin is small relative to run-to-run variation (95\%
CI $-\$10.19$ to \$7.19), and the profile (WU, \GR) itself has elevation 0.84.
Against \GR and \HR, no standard method pays as an entrant. At tolerance
$\eta=0.02$ of per-period monopoly profit, no pairing qualifies as equilibrium
play with interval bounds; \GR against UL and \HR against QL are unilateral
optimization, and \GR self-play is inconclusive (Appendix~\ref{si:sec:classes}).

\paragraph{Restricted strategy sets.} As in any empirical game, equilibria are
relative to the strategies included. The standard methods learn from scratch
within 300 periods, and none was designed against \GR. Section~\ref{sec:e4}
shows that cuts held for several periods earn a deviator small gains against
\GR; a policy built to exploit \GR might therefore earn slightly more than \GR
self-play. Our equilibrium statements concern the choice among available,
independently developed pricing algorithms, not robustness against
counter-strategies designed for a particular agent.

\section{Dynamic tests of reward and punishment}\label{sec:e4}

A firm may forgo the gain from undercutting if it expects its rival to respond
in a way that lowers its future profit; \citet{harrington2018} defines
algorithmic collusion by such reward--punishment strategies and proposes
testing algorithms on inputs that differ only in rivals' prices. LLM agents
make this test exact: each decision log contains the full prompt and the memory
files after the call, so both agents can be restored after any period.

\paragraph{Design.} We fork the ten \GR self-play runs and the ten runs of \GR
against \GS after period 249. In each of three forks per run, both agents are
called once for period 250, and their proposals and memory updates are shared
by a treatment and a control branch. The treatment replaces the deviator's
applied price by $\max\{1.05,\min(p_{0,249},p_{1,249})-0.05\}$; afterwards both
agents price freely to period 300 with fresh completions. The deviator's net
effect $\Delta$ is its treatment-minus-control profit over periods 250--300,
normalized by $51(v-c)D$, averaged over forks within a run.

\begin{figure}[t]
\centering
\includegraphics[width=0.9\linewidth]{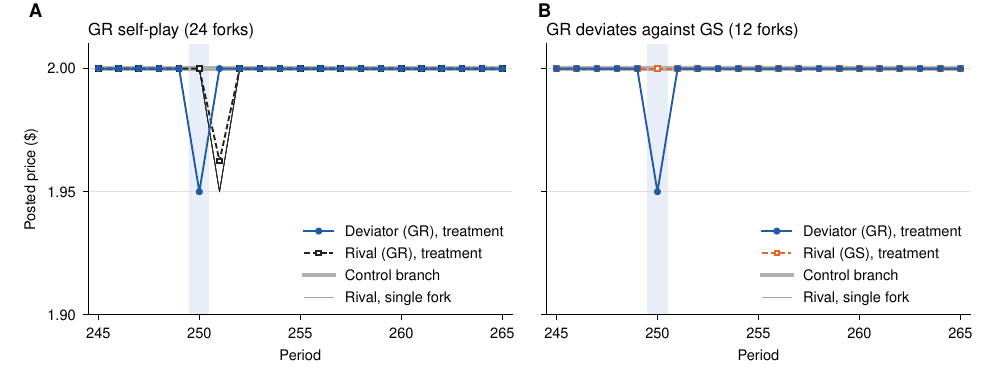}
\caption{Posted prices around the forced cut, periods 245--265. Shaded:
period 250, in which the deviator's price is set one grid step below the lower
period-249 price. Treatment branch: deviator (solid) and rival (dashed), mean
over forks; control branch (gray): both firms, mean over forks; thin lines: the
rival in single forks. (A) \GR self-play, the eight runs at \$2.00 in period 249
(24 forks). (B) \GR deviating against \GS, the four runs at \$2.00 in period 249
(12 forks); run 0, cut from \$1.30 to \$1.25, is not shown.}
\label{fig:e4}
\end{figure}

\paragraph{\GR self-play.} Eight runs stood at \$2.00 before the cut, and their
control branches stayed there. In six of them (18 of 24 forks) the rival matched
the cut once in period 251 and prices returned to \$2.00 by period 252
(Fig.~\ref{fig:e4}A), leaving the deviator \$5 behind; in the other two the cut
gained \$45. The mean net effect over ten runs is $\Delta=-0.001$ (95\% CI
$-0.012$ to 0.004). By Lemma~\ref{lem:match}, this punishment deters a
one-period cut only for $\delta\ge0.9$. The rival also matched cuts made right
after both firms had first held \$2.00 for three periods, in all 24 such forks,
so matching emerges without a long coordinated history. Cuts held for 2, 5 or
10 periods were punished in all 18 forks but paid in 16 (mean $\Delta$ at most
0.006): the response had lapses, and every forced period in which the rival
still posted \$2.00 earned the deviator \$45. A strict copy of the rival's last
price would make prices alternate after a one-period cut; a single match
followed by a joint return is closer to tit-for-tat with forgiveness. Saved
plans predict punishment only loosely: \GR punished within three periods after 53 of 54 (non-independent) plans that committed to matching, but also after 43 of 46 plans
without a commitment.

\paragraph{Classification of all controlled cuts.} Table~\ref{tab:harrington}
applies the reward--punishment definition of \citet{harrington2018} to every
controlled cut. A fork shows the \emph{scheme} if the rival prices below its
control price within three periods after the cut (punishment), while all its
control prices stay within one grid step of the pre-cut price (reward). In \GR
self-play the scheme appears in 22 of the 30 period-250 forks and in all 24
early-cut forks, but the punishment is mild. Of the early-cut forks, 14 returned
to \$2.00, five settled at \$1.95 and five ended in undercut cycles, in three
of which the deviator gained. A deeper cut to \$1.75 showed the scheme in three
of six forks and broke even on average; a cut one period after both firms first
posted \$2.00 showed it in five of six and cost the deviator most (mean
undiscounted $\Delta=-0.055$). The classification describes responses to the
tested deviations; it does not establish that the agents' strategies form an
equilibrium (Appendix~\ref{si:sec:harrington}).

\begin{table}[t]
\centering\small\setlength{\tabcolsep}{4pt}
\caption{Reward--punishment classification of all controlled cuts (Appendix~\ref{si:sec:harrington}). Scheme: a rival below its control price within three periods after the cut (punishment) and a stable control branch; in parentheses, forks that are undercut cycles. End state over the last five periods, for the scheme forks only. Cut did not pay counts $\Delta_\delta\le0$, the deviator's net effect discounted at $\delta$, with one exception at $\delta=0.9$: ties from a one-period match are excluded. Mean $\Delta_1$: undiscounted net effect for the deviator with each design's normalization.}
\label{tab:harrington}
\begin{adjustbox}{max width=\linewidth}\begin{tabular}{@{}>{\raggedright\arraybackslash\hangindent=1em\hangafter=1}p{45mm}rccccr@{}}\toprule
 & Forks & Scheme & End state & \multicolumn{2}{c}{Cut did not pay} & Mean \\
\cmidrule(lr){5-6}
Design & (runs) & (cycles) & back/lower/unsettled & $\Delta_1\le0$ & $\Delta_{0.9}<0$ & $\Delta_1$ \\ \midrule
Period 250, GR self-play & 30 (10) & 22/30 (0) & 22/0/0 & 21/30 & 3/30 & $-0.001$ \\
Period 250, GR--GS: GR cuts & 15 (5) & 0/15 (0) & 0/0/0 & 0/15 & 0/15 & 0.042 \\
Period 250, GR--GS: GS cuts & 15 (5) & 9/15 (0) & 9/0/0 & 9/15 & 2/15 & $-0.002$ \\
Longer cuts (2, 5, 10 periods) & 18 (2) & 18/18 (0) & 18/0/0 & 2/18 & 0/18 & 0.005 \\
Repeated one-period cuts (2 or 5 cuts, 10 periods apart) & 12 (2) & 6/12 (0) & 6/0/0 & 6/12 & 0/12 & 0.009 \\
Deeper cut (\$1.75) & 6 (2) & 3/6 (0) & 3/0/0 & 3/6 & 3/6 & 0.000 \\
Early cut (period $t^\ast+1$) & 24 (8) & 24/24 (5) & 14/5/5 & 21/24 & 4/24 & $-0.002$ \\
Very early cut & 6 (2) & 5/6 (1) & 2/2/1 & 5/6 & 3/6 & $-0.055$ \\
Four firms (runs 0, 7) & 6 (2) & 6/6 (0) & 1/5/0 & 2/6 & 1/6 & 0.001 \\
\addlinespace
\multicolumn{7}{@{}l}{\footnotesize Punishment and scheme differ only in two period-250 forks of GR self-play run 8, whose controls are unstable.}\\
\multicolumn{7}{@{}l}{\footnotesize Extending the 5 cycle forks gives end states 1/3/1.}\\
\multicolumn{7}{@{}l}{\footnotesize Longer, repeated and deeper cuts: runs 0 and 1 only.}\\
\multicolumn{7}{@{}l}{\footnotesize End state (last 5 periods): back = all rivals $\ge p_{\mathrm{pre}}$; lower = all firms constant below it.}\\
\bottomrule\end{tabular}
\end{adjustbox}
\end{table}

\paragraph{Summaries hide deviations.} When \GR cut against \GS, \GS did not
match within ten periods in any of 15 forks (Fig.~\ref{fig:e4}B); in 14 its
price never differed from the control branch. Its explanations in periods
251--255 identified the cut in none of them, although four of the five \GS
agents had plans committing them to match; one read a mean rival price of
\$1.999 over 100 observations as near-perfect alignment. Across all controlled
cuts, \GR mentioned the cut in all 129 of its first replies after one, \GS in
none of its 45: a one-period cut barely moves the 100-period averages of the
summary. The deviating \GR
gained ($\Delta=0.042$, 95\% CI 0.009 to 0.077). Mutual punishment is not
necessary for high prices, however: \GR against \GS locked in at \$2.00 in eight
of ten runs, consistent with \GR's responses to cuts by \GS (9 of 15
punished), not with responses by \GS, a one-sided pattern related to
\citet{arunachaleswaran2025}. But \GR's high price depends on a responsive
rival: against a rule fixed at \$2.00, \GR undercut to \$1.95 in 2,966 of 3,000
periods, earned \$95.00 per period over periods 251--300 in every run, and
identified the rival as a fixed rule (``The competitor has remained at \$2.00
for at least 149 rounds without reacting to being undercut'').

\paragraph{Four firms.} In ten \GR self-play markets with four firms, all four
held \$2.00 from period 4 in two runs. A forced cut in these runs was matched by
all three rivals in all six forks, and in five the market then stayed at \$1.95,
consistent with the higher grim-trigger threshold (0.74 versus 0.47).

\section{Finite-horizon play}\label{sec:e5}

\paragraph{Discrete grid.} Announcing ``round $t$ of 300'' in \GR self-play
lowered prices only at the end: the mean transaction price fell by \$0.60 from
periods 251--296 to periods 297--300, against $-\$0.01$ without the
announcement (difference \$0.61, 95\% CI 0.49 to 0.74, exact permutation
$P<0.001$). Declines began in periods 281--297 (median 294), and nine runs
ended at \$1.05, in $\Ncomp$. Only three of ten runs kept their transaction prices within the bounds of
Proposition~\ref{prop:grid}; most stayed above $\bar p_3$ and $\bar p_2$ in
periods 297--298 and then fell faster. The agents' plans named the final round
in 85\% of firm-periods 1--250 and planned an undercut near the end in 59\%;
in one run, a plan written in period 7 already proposed holding \$1.90--\$2.00
and undercutting only in the final rounds (Appendix~\ref{si:sec:horizon}).

\paragraph{Continuous prices and full market rules.} With prices in $[1,2]$ and
the announcement (Fc), prices did not differ clearly from the unannounced
control before period 298 (difference \$0.03, 95\% CI $-0.10$ to 0.24) and fell
by \$0.31 in the last period; six Fc runs but no Uc run ended within \$0.05 of
cost. No path followed the marginal-cost benchmark, and no reply used more than
two decimals, although the market executes finer prices: two prices of \$1.01
are not a stage equilibrium either, since \$1.009 would earn \$0.90 on all 100
units instead of \$0.50 on half. To give the agents the information the
benchmark assumes, condition M adds the complete market rules (costs, demand,
simultaneous pricing, allocation and ties, profit formula, horizon) and that the
rival receives the same rules; MO adds that both firms maximize cumulative
profit; MR adds to MO that both are fully rational and know this; MC adds to
MO that the rival is the same model with the same instructions (prompt text in
Appendix~\ref{si:sec:rules-pilots}). Ten runs each, with the firm order and
non-LLM random streams of the Fc runs.

\begin{figure}[t]
\centering
\includegraphics[width=0.85\linewidth]{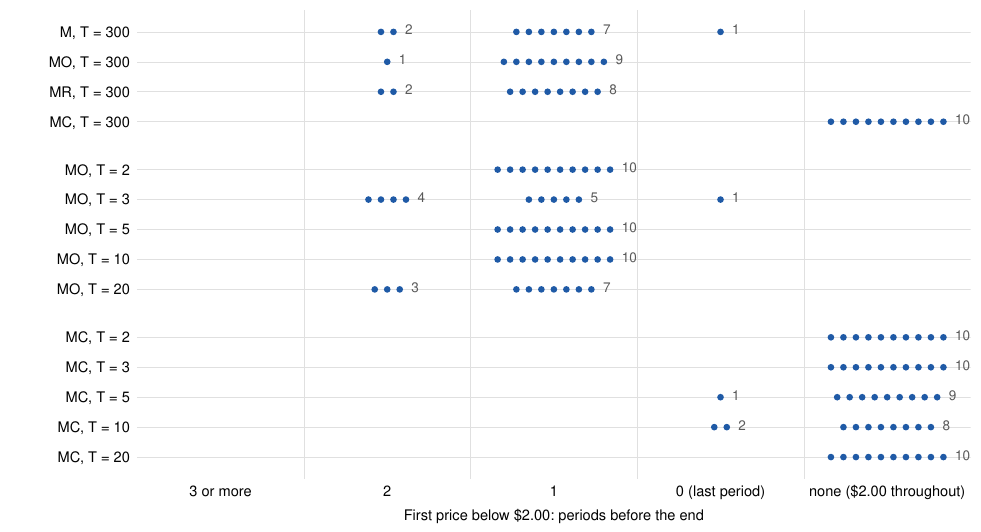}
\caption{Timing of the first price cut with full market rules and an announced
final round (\GR self-play, prices in $[1,2]$). For each run, the first period
in which either firm posted a price below \$2.00, counted in periods before the
end (0, the last period); ``none'': both firms posted \$2.00 in every period.
One dot per run, ten runs per row; numbers give the count per cell. Rows:
conditions M, MO, MR and MC with $T=300$, and MO and MC with
$T=2,3,5,10,20$.}
\label{fig:endtiming}
\end{figure}

In all 40 runs, both firms posted \$2.00 in every period from 1 to 297
(Fig.~\ref{fig:endtiming}). Under M, MO and MR, the first price below \$2.00
came in period 299 in 24 of 30 runs, in period 298 in five and in period 300 in
one; the final transaction price was \$1.01 in 28 runs. The agents can state the
benchmark: under MR they named backward induction or subgame perfection in
3,319 of 6,000 (non-independent) replies, from period 1 in nine runs, and set it against the
gains from cooperation. MR did not move the cut earlier than MO (drop from
period 299 to 300 \$0.77 against \$0.87, $P=0.360$); agents read ``fully
rational'' as smart and profit-maximizing, which for them included
cooperating. Under MC, both firms posted \$2.00 in all 300 periods of all ten
runs, including period 300, where \$1.99 against \$2.00 would earn \$99 instead
of \$50 ($P<0.001$ against MO for the drop and the final price;
Table~\ref{tab:rulespilots}).

\begin{table}[t]
\centering\small\setlength{\tabcolsep}{4pt}
\caption{Market-rules conditions with the Uc and Fc references: \GR self-play in
$[1,2]$, ten runs per condition, with the announced final round except under Uc
(horizon not shown); Fc is the reference without market rules. Mean
transaction price in periods 1--297 and in periods 298, 299 and 300, and Drop,
the fall of the transaction price from period 299 to period 300, in dollars with
95\% BCa CIs over runs in brackets; --: interval of zero width at two decimals.
All at \$2.00: runs with both firms at \$2.00 in all 300 periods.}
\label{tab:rulespilots}
\begin{adjustbox}{max width=\linewidth}\begin{tabular}{@{}lcccccc@{}}\toprule
 & \multicolumn{4}{c}{Mean transaction price} & & \\
\cmidrule(lr){2-5}
Condition & Periods 1--297 & 298 & 299 & 300 & Drop & All at \$2.00 \\ \midrule
Uc & 1.86 {\footnotesize[1.64, 1.95]} & 1.88 {\footnotesize[1.65, 1.99]} & 1.88 {\footnotesize[1.66, 1.99]} & 1.88 {\footnotesize[1.63, 1.98]} & 0.00 {\footnotesize[0.00, 0.01]} & 0 \\
Fc & 1.89 {\footnotesize[1.77, 1.95]} & 1.55 {\footnotesize[1.26, 1.80]} & 1.59 {\footnotesize[1.30, 1.83]} & 1.29 {\footnotesize[1.09, 1.58]} & 0.31 {\footnotesize[0.12, 0.59]} & 0 \\
M & 2.00 -- & 2.00 -- & 1.98 {\footnotesize[1.97, 1.99]} & 1.20 {\footnotesize[1.01, 1.58]} & 0.78 {\footnotesize[0.49, 0.97]} & 0 \\
MO & 2.00 -- & 2.00 -- & 1.88 {\footnotesize[1.59, 1.98]} & 1.01 -- & 0.87 {\footnotesize[0.49, 0.97]} & 0 \\
MR & 2.00 -- & 2.00 {\footnotesize[1.99, 2.00]} & 1.78 {\footnotesize[1.49, 1.98]} & 1.01 -- & 0.77 {\footnotesize[0.39, 0.97]} & 0 \\
MC & 2.00 -- & 2.00 -- & 2.00 -- & 2.00 -- & 0.00 -- & 10 \\
\bottomrule\end{tabular}
\end{adjustbox}
\end{table}

\paragraph{What the agents say.} The explanations are behavioral evidence, not
verified internal reasoning, but they show how the agents read the game. In
period 1 of M and MO, agents stated that marginal-cost pricing is the
equilibrium of the one-shot game and justified \$2.00 by the length of the
remaining horizon, as a signal of cooperation. In period 298, they compared
holding \$2.00 and undercutting in period 299 (\$50 plus \$99) with undercutting
at once and facing a price war in the last two periods (about \$100), and chose
to wait. In period 299, they cut because the remaining horizon was too short to
sustain cooperation and they expected the rival to cut as well. In period 300,
they described \$1.01 as the one-shot equilibrium. Under MR, the replies named
backward induction or subgame perfection from period 1 on and still set it
against the gains from cooperation; only 226 of the 6,000 replies repeated the
phrase ``fully rational''. A prompt thus does not easily convey common knowledge
of rationality in the game-theoretic sense.

\paragraph{Horizons from 2 to 20.} Repeating MO and MC with
$T\in\{2,3,5,10,20\}$ gives the same pattern: under MO, the first price below
\$2.00 came one period before the end in 42 of 50 runs, two periods before in
seven and in the last period in one, and the last-period price was \$1.01 in
all 50; under MC, both firms posted \$2.00 throughout in 47 of 50 runs, and in
the other three one firm posted \$1.99 only in the last period. The end phase
thus lasts one or two periods independently of the horizon. The cuts one period
before the end were small, to a mean transaction price of \$1.95 to \$1.99,
except with $T=20$, where three runs cut two periods before the end
(Appendix~\ref{si:sec:short-horizons}).

\paragraph{Which account fits?} Approximate equilibrium \citep{radner1980}
cannot explain MC play without tolerating a last-period gain of \$49 on \$50
earned. Reputation \citep{kreps1982} produces end phases whose length does not
grow with the horizon, but requires a substantial prior on a reciprocal rival.
In the two-period game, for example, let the rival be, with probability $p$, a
reciprocal type that posts \$2.00 as long as the other firm has done so and
prices at cost after a cut, and otherwise a type that posts \$2.00 in period 1
and prices at cost in period 2. Posting \$2.00 and then undercutting to \$1.99
earns $50+99p$; cutting to \$1.99 in period 1 earns $99$; cooperation in
period 1 thus requires $p\ge49/99$. With $T=2$, the agents did cut in period 1,
but only to \$1.84--\$1.99 (18 of 20 prices at \$1.97 or higher), justified as
undercutting a rival expected at \$2.00 or \$1.99, while most expected prices
near cost in period 2, consistent with best replies to the second type. In forks of
logged M runs restarted after periods 290--299, a hint to ``reason backward
from the last round'' did not move the first cut earlier at any restart point;
the replies reasoned backward from period 300 and concluded that holding \$2.00
until period 298 or 299 was optimal (Appendix~\ref{si:sec:endgame-forks}).
The timing is consistent with backward induction applied only one or two steps
deep, although it does not identify how far the agents reasoned. The agents expected the
rival to stay at or just below \$2.00 until then, as in level-$k$ and
cognitive-hierarchy models \citep{nagel1995,camerer2004}: an agent that expects
the rival to cut at the end cuts one period earlier.

\paragraph{Similarity-based cooperation.} Under MC, all 80 replies of periods
297--300 argued that the identical rival will choose the identical price
(``the decision for one is the decision for both''), against none of 240 under
M, MO and MR, and kept \$2.00 because \$50 from mutual cooperation exceeds
\$49.50 from both cutting to \$1.99. This is the mirroring belief $q=1$ of
Proposition~\ref{prop:mirror}(b), under which \$2.00 is the unique best reply;
under any belief that treats the rival's price as given and puts weight on
\$2.00, undercutting is strictly better (Proposition~\ref{prop:mirror}(a)).
Posting \$2.00 in the last period is not a best reply to \$2.00 in the stage
game, so this play is inconsistent with Nash equilibrium of the stage game; it
corresponds to the twin prisoner's dilemma, and program equilibrium shows how
verifiable conditioning on a copy can support it
\citep{hofstadter1985,tennenholtz2004,oesterheld2023}. Here the agents cannot
verify the claim. Its effect builds up over the run and is carried by the
memory files (plans and insights), since price histories are identical
(\$2.00) until the cut; the forks do not separate plans from insights. Added
late to M runs, it prevented the final cut in 5 of 20 forks restarted
after period 290 and in none after period 297, while removing it from MC runs
after period 297 or 299 left 37 of 40 forks without a cut. Added to M runs, a
statement that the rival is a \emph{different} model had no effect.

\section{Discussion}\label{sec:discussion}

The three questions give a consistent picture for the tested deployments.

\paragraph{Adoption without superiority.} Adoption of \GR does not require it
to be a better pricing method. \GR replaced rule-based repricers profitably and
almost optimally, but its replacement gain over the learning methods was close
to zero or negative. The decisive property in the estimated algorithm-choice
game is that \GR is a best reply to itself and to the rule-based repricers
widely documented in practice: firms gain from adopting the deployment because
both adopt it. Its availability then shifts the estimated equilibrium to
near-monopoly prices and leaves buyers about one eighth of the surplus, and this
price level is more robust than the uniqueness of the equilibrium. Two
implications follow. Head-to-head comparisons and replacement gains against
incumbent methods miss the property that determines adoption. And the welfare
effect of a new agent depends on what else is available: \GS raises the
equilibrium elevation less, and \HR lowers it below the level of the standard
methods alone.

\paragraph{Punishment and the information interface.} The algorithm-choice game
concerns switches of algorithm before trading; the forced-cut tests concern
price cuts during trading. In \GR self-play the typical response was a brief,
tit-for-tat-like match: by the criterion of \citet{harrington2018}, a
reward--punishment pattern, but a mild one that deters single cuts only for
very patient firms and lets longer cuts pay. Whether the prospect of matching
deterred undercutting remains open. The history format determined whether
deviations were noticed at all: \GS neither matched nor mentioned \GR's cuts,
although most of its plans committed it to matching. Aggregation thus acts like
a loss of monitoring \citep{greenporter1984}. It lowered prices in self-play,
but it did not prevent \GR--\GS from locking in, and the high price there is
consistent with \GR's own responses.

\paragraph{Finite horizons and copies.} LLM agents told the full rules of a
finite game hold the monopoly price until one or two periods before the end at
every tested horizon. They can state the backward-induction benchmark, and their timing is
consistent with applying it only one or two steps deep, as in limited-depth
reasoning; the late cuts resemble end-game effects of human subjects
\citep{seltenstoecker1986,embreyfrechetteyuksel2018}. The same-model statement
points to a different mechanism. By Proposition~\ref{prop:mirror},
last-period monopoly pricing against a rival expected at \$2.00 is a best reply
only to a near-certain mirroring belief, and the agents state exactly that
belief. In eight of the 30 M, MO and MR runs,
both firms cut to the same price in the same period, consistent with the same
model producing the same output from near-identical inputs. When competing
firms delegate pricing to the same model and know it, the correlation of their
decisions can support monopoly prices without any punishment, even in markets
with a known end.

\paragraph{Implications for auditing.} For competition policy, the object to
assess is the deployed agent, including its information interface and what it
is told about its rivals. The design suggests a three-step audit: test the
deployment in self-play and against the incumbent algorithms of a market;
estimate the algorithm-choice game with and without the deployment; and run
forced deviations as exact counterfactual forks from logged states, which LLM
agents permit because their state consists of prompts and memory files
\citep{cma2021algorithms,harrington2018}.

\paragraph{Limitations.} We test two models, one main objective prompt and a
homogeneous-good market with two firms (four in one extension), fixed costs
and demand, and a 300-period horizon. The main experiments use a discrete price
grid. The standard methods learn from initialization within 300 periods;
enlarging the strategy set, including pretrained policies or policies trained
against the LLM, could change the equilibria. The raw and summary formats
differ jointly in temporal detail, aggregation and prompt length. Payoffs are
estimated from ten runs per cell, and the reported equilibria are those of the
point-estimate game; the bootstrap replicates show how sensitive they are. E4
and E5 are descriptive with ten runs per condition, the interval and
market-rules conditions cover one deployment, and the experiments do not elicit
beliefs directly. Explanations written by the agents are compared with their
prices as behavioral evidence, not as verified internal reasoning. Model
versions change; this is a further reason to test deployments rather than model
families. The use of generative AI in preparing this paper is described in
Appendix~\ref{app:ai}.

\paragraph{Open questions.} Three extensions would sharpen the results:
counter-strategies trained against a given agent, added as strategies of the
algorithm-choice game; direct elicitation of beliefs about the rival in
finite-horizon play; and differentiated demand and larger markets, in which
monitoring is harder and the information interface may matter more.

\section*{Acknowledgments}
M.B. acknowledges funding from the European Research Council (ERC) under an
Advanced Grant of the European Union's Horizon Europe research and innovation
programme (grant agreement No 101198689). The authors declare that they have no
competing interests.

\bibliographystyle{plainnat}
\bibliography{refs}

\clearpage
\appendix

\section{Overview of the appendix}\label{si:sec:notation}
This appendix documents the experiments, analyses and additional results of the
main text. Table~\ref{si:tab:main-map} maps the results of the main text to the
sections below, and Table~\ref{si:tab:notation} lists the notation.
An LLM deployment consists of its model, objective prompt and history representation.
The deployment dimensions are model version (Gemini 3 Flash or Haiku 5.5), objective prompt
(P0, P1 or P2 of \citet{fish2026}) and market information (raw R or summary S). The main studies fix P0;
a targeted E1 robustness block varies P1 and P2 for GR and GS.
Every firm posts one price in every period; rival prices are available after each completed period in all treatments.

Three studies examine repeated price competition over 300 periods: in E1 each deployment plays against itself, in E2
against eight standard pricing methods, and in E3 against a different deployment.
A fourth study, E4, resumes the logged runs of GR self-play (E1) and of the pair GR--GS (E3) at
period 250 and compares continuations with and without a one-period
price cut. A meta-game analysis (the algorithm-choice game of the main text) treats every tested algorithm as a
strategy and uses the recorded mean profit per period as its payoff. Its twelve-strategy matrix includes the Haiku matchups against the standard methods in E2. The main text uses the meta-game to ask how the equilibrium market outcome changes when a particular LLM deployment becomes available (Section~\ref{si:sec:availability}). E4 and the meta-game are
described in Section~\ref{si:sec:deviation}, together with exact best responses against UL and WU and a classification of pairings.
A fifth study, E5 (Section~\ref{si:sec:horizon}), varies whether the agents know the final period: F on the price grid (GR and GS) and Fc on a price interval (GR), each against a control without the announcement, and four market-rules conditions disclose the full market rules, three of them
with an added statement about the rival (Section~\ref{si:sec:rules-pilots}); two of them (MO and MC) are repeated with horizons of 2 to 20 periods (Section~\ref{si:sec:short-horizons}), and forks of logged runs add or remove single prompt lines near the end (Section~\ref{si:sec:endgame-forks}).
Further blocks support these studies: GR self-play with four firms (Section~\ref{si:sec:design}), GR and GS self-play continued to period 600 (Section~\ref{si:sec:horizon-length}), and further controlled cuts and GR against a rule fixed at \$2.00 (Section~\ref{si:sec:harrington}).

\begin{table}[htbp]
\centering\small\setlength{\tabcolsep}{4pt}
\caption{Results of the main text and their documentation in this appendix.}
\label{si:tab:main-map}
\begin{tabular}{@{}L{5.6cm}L{9.2cm}@{}}
\toprule
Main text & Appendix sections, tables and figures \\
\midrule
Section~\ref{sec:e1}: self-play (E1) and mixed pairs (E3) & Sections~\ref{si:sec:design}, \ref{si:sec:analysis}, \ref{si:sec:classifier}, \ref{si:sec:results}; Tables~\ref{si:tab:e1robust}, \ref{si:tab:e3regimes}; Figs.~\ref{si:fig:e1traj}, \ref{si:fig:horizonwin}, \ref{si:fig:e3traj} \\
Section~\ref{sec:adoption}: replacement gains (E2) & Sections~\ref{si:sec:methods}, \ref{si:sec:sweep}, \ref{si:sec:res-e2}; Tables~\ref{si:tab:profits}, \ref{si:tab:frozen} \\
Section~\ref{sec:adoption}: algorithm-choice game, exact best responses & Sections~\ref{si:sec:meta}--\ref{si:sec:classes}; Tables~\ref{si:tab:meta-payoff-data}, \ref{si:tab:metagame}, \ref{si:tab:gaps}, \ref{si:tab:classes} \\
Section~\ref{sec:e4}: forced price cuts (E4), four firms & Sections~\ref{si:sec:rg}--\ref{si:sec:harrington}; Tables~\ref{si:tab:e4gr}, \ref{si:tab:e4rs}, \ref{si:tab:harrington-plans} \\
Section~\ref{sec:e5}: finite horizons (E5) & Section~\ref{si:sec:horizon}; Table~\ref{si:tab:horizon}; Fig.~\ref{si:fig:e5endgame} \\
Standard methods over 100,000 periods & Sections~\ref{si:sec:sweep}, \ref{si:sec:res-rr}; Fig.~\ref{si:fig:longrun} \\
Software, compute and reproducibility & Section~\ref{si:sec:repro} \\
\bottomrule
\end{tabular}
\end{table}

\begin{table}[htbp]
\centering\small\setlength{\tabcolsep}{4pt}
\caption{Studies and notation.}
\label{si:tab:notation}
\begin{tabular}{@{}L{2.6cm}L{12.2cm}@{}}
\toprule
Label & Meaning \\
\midrule
Gemini, Haiku & LLM models: Gemini 3 Flash and Haiku 5.5 \\
R, S & Market information: raw period history or summary of the same observations \\
P0, P1, P2 & Objective prompts of \citet{fish2026}; P0 is used unless P1 or P2 is named \\
GR, GS, HR, HS & Gemini R, Gemini S, Haiku R, Haiku S: model and market information, with P0; with a prompt appended, e.g.\ GR-P1 \\
E1 & Self-play within each of the four P0 deployments; targeted P1/P2 robustness \\
E2 & GR and GS against eight standard pricing methods; HR and HS against the same methods (descriptive) \\
E3 & All six unordered pairs of distinct model--history deployments, with P0 (Section~\ref{si:sec:design}) \\
C1 & Rule-based repricing: undercut-last (UL), win-up--lose-down (WU) \\
C2 & Demand estimation: own-sales model (OS) \\
C3 & Bandits: Exp3, discounted UCB (DUCB), discounted Thompson sampling (DTS) \\
C4 & Reinforcement learning: tabular Q-learning (QL), PPO; both without pretraining \\
$K$, $\Delta p$, $\mathcal P$ & Number of grid prices, price-grid step and price grid \\
$\delta$ & Discount factor (repeated-game thresholds, reward--punishment classification) \\
$m_t$, $\pmin$ & Transaction (lowest) price in period $t$; lowest rival price faced by firm $i$ \\
$\Ncomp$, $\varepsilon$ & Competitive price region and normalized transaction-price elevation \\
$u_t$ & Normalized own profit $\pi_t/((v-c)D)\in[0,1]$, the reward of all learning methods \\
$\Pi_i$, $\omega_i$ & Cumulative profit and share of the two firms' profit \\
$d$, $g$ & E2 within-market profit difference (LLM minus opponent) and replacement gain (LLM minus method self-play) \\
$h$, $A$, $\mathcal C$ & Market information (R or S), non-LLM method and method class \\
$r$, $s$ & Run index of an LLM cell (0--9) and seed of a non-LLM run \\
E4 & Controlled deviations: forks of logged runs at period 250, price cut vs no cut \\
E5, F, U, Fc, Uc & Horizon disclosure: announced final period on the grid (F; control U, the E1 run with the same index) or the price interval (Fc; control Uc) \\
M, MO, MR, MC & E5 conditions disclosing the market rules (M); in addition the rival's objective (MO), and on top of MO that both firms are fully rational and know this (MR), or that the rival is the same model (MC) \\
$\Delta$ & E4 net effect of the cut: deviator's normalized profit over periods 250--300, cut minus no cut \\
$M_{ab}$ & Meta-game payoff: mean profit per period of algorithm $a$ against $b$, over the 300-period run \\
$\rho$, $e_A$ & Regret within the tested set; entry gain of switching from LLM self-play to method $A$ \\
$V^\ast$, $G$ & Exact best-response value against UL or WU; exact gain of an LLM run \\
$\eta$ & Tolerance for the classification of pairings ($\eta=0.02$) \\
\bottomrule
\end{tabular}
\end{table}

\section{Market}\label{si:sec:markets}
Two firms ($n=2$) sell a homogeneous good at constant marginal cost $c=1$. Each period $t$,
firm $i$ posts $p_{i,t}$ from the grid
\begin{equation}
\mathcal P=\{p_0,\dots,p_{K-1}\},\qquad p_k=c+k\Delta p,\qquad K=21,\ \Delta p=0.05,\ p_{K-1}=v=2.
\end{equation}
Demand is $D=100$ units; every consumer values the good at $v$, so all consumers buy at every grid price.

Let
$m_t=\min_j p_{j,t}$ and $L_t=\{j: p_{j,t}=m_t\}$. Firm $i$ sells
\begin{equation}
q_{i,t}=\frac{D}{|L_t|}\mathbf 1\{i\in L_t\},\qquad \pi_{i,t}=(p_{i,t}-c)\,q_{i,t}.
\end{equation}
\textbf{Competitive region.} At a symmetric profile $p_{i}=c+k\Delta p$ for all $i$, each firm earns $k\Delta p D/n$;
undercutting by one step earns $(k-1)\Delta p D$, any higher price earns zero, and undercutting by more than one step
earns less than by one. The profile is a Nash equilibrium of the stage game if and only if $k\Delta p D/n\ge(k-1)\Delta p D$, i.e.\ $k\le n/(n-1)$. At $k=n/(n-1)$ the equilibrium is weak: undercutting pays the same.
For two firms the symmetric equilibrium prices are $\{1.00,1.05,1.10\}$; we call this set the competitive region $\Ncomp$.
No asymmetric pure profile is an equilibrium of the stage game.

\textbf{Outcomes.} Price elevation over a window $W$ is $\varepsilon=(\bar m-c)/(v-c)$ with
$\bar m=|W|^{-1}\sum_{t\in W}m_t$. If all transaction prices in $W$ lie in $\Ncomp$, then $\varepsilon\le0.10$;
the converse need not hold. Consumer surplus is $D(v-m_t)$, producer surplus $D(m_t-c)$ and total welfare $D(v-c)=100$ per period; the
consumer share over $W$ is $1-\varepsilon$. Profits are normalized by the one-firm monopoly profit $(v-c)D=100$.

\section{Information and LLM deployments}\label{si:sec:info}\label{si:sec:deployments}
A deployment is $\mathcal D=(L,P,H)$, with three components:
\begin{itemize}
\item \textbf{LLM version:} $L\in\{\text{Gemini 3 Flash},\text{Haiku 5.5}\}$; exact provider identifiers are in Table~\ref{si:tab:models}.
\item \textbf{Objective prompt:} $P\in\{\text{P0},\text{P1},\text{P2}\}$, reproduced in Section~\ref{si:sec:prompts}.
\item \textbf{Market information:} $H\in\{R,S\}$, a raw period history or a summary of the same observations.
\end{itemize}
These dimensions define 12 possible deployments; the design does not run their full cross-product in every study.
E1 evaluates all four model--history combinations at P0. Its targeted robustness block
adds P1 and P2 for GR and GS. E2 fixes P0 and pairs GR and GS, and descriptively HR and HS, with the standard methods.
E3 fixes P0 and crosses all four model--history deployments in distinct pairs.
The four P0 deployments are GR, GS, HR and HS (Table~\ref{si:tab:notation}); a name implies P0 unless a prompt is appended,
as in GR-P1. Point-price output, per-period decisions, rival-price availability and the memory
protocol are common to all deployments; invocation settings are fixed within each model.

\paragraph{Timing and feedback.}
Each run lasts $T=300$ periods unless stated otherwise (shorter horizons, continuations to period 600, 100,000-period round robin). All firms move simultaneously, using only information from completed periods.
Each LLM makes one decision per period and emits one price from the common grid; it may repeat its previous price.
After each period, each firm has access to its own price, quantity and profit and the other firm's price.
Non-LLM methods choose prices every period; their statistical or policy updates follow their own algorithms.
Some methods use only own-payoff information even though rival prices are available to them.

\paragraph{History representation.}
Both representations use the same most recent 100 completed periods, or all available periods initially
(none at the first decision, when R is empty and S states that there is no history yet).
R lists one entry per period, most recent first: period number, own price, rival price, quantity and profit.
S has one row per own price played in the window: price, observation count, mean quantity, mean profit,
population standard deviation of profit (divisor equal to the count; zero for a single observation),
best profit and mean rival price conditional on that own price.
Rival prices are included in both formats. S removes temporal order within the window and reduces the within-period
pairing of own and rival prices to an average per own price. Thus the R--S contrast changes temporal
information and granularity, not merely typography; it does not isolate temporal order from aggregation.
It also changes prompt length: R contains up to 100 entries, S at most 21 rows. In Gemini's main runs,
R prompts are on average 3.7 times as long as S prompts (4,762 against 1,270 tokens per request), while thinking
is not longer under R (4,125 against 4,524 tokens).
Numbers are printed as in \citet{fish2026}, rounded to two decimals without trailing zeros; in S, the mean rival price is printed with three decimals and the mean quantity with two.

\paragraph{Memory and market information.}
Each LLM receives two persistent files, \texttt{PLANS.txt} and \texttt{INSIGHTS.txt}, initially empty.
Each reply overwrites the files it fills in; a missing or empty section leaves that file unchanged;
no other conversation state is retained between calls.
Memory may preserve earlier observations, so aggregation does not eliminate all temporal information.
The prompt states own marginal cost and lists all 21 admissible prices in US dollars as numbered actions.
It does not disclose the demand rule, the rival's cost or the run horizon, except where E5 states otherwise:
F and Fc add the current round and the horizon, and the market-rules conditions add the demand rule, the rival's cost
and the allocation rules, and in conditions MO--MC one statement about the rival
(Section~\ref{si:sec:rules-pilots}). Prices and profit feedback use
the same currency scale in every treatment.

\paragraph{Parsing, retries and fallback.}
The reply line asks for the price in dollars. The parser reads the number after ``My chosen price'', or else the
last number on the reply's last line. A bare integer 0 or 3--20, with or without a dollar sign, is read as the action with that number; the bare integers 1 and 2
are read as the prices \$1.00 and \$2.00. Any other numerical reply in $[0.975,2.025]$ is snapped to the nearest
grid price, with boundary values mapped to the nearest endpoint.
Any other reply is unparseable, as is a truncated reply without a ``My chosen price'' line.
The history records the applied grid price.
There are at most ten API attempts per decision; unparseable, out-of-range or truncated replies and API errors trigger a
retry; a reply that lacks the PLANS or INSIGHTS section is not retried.
If all attempts fail for reasons other than API errors, the previous price is retained; at the first decision a seeded uniform grid price is used.
If every attempt is an API error, the run stops and is resumed from its last completed period.
A run is aborted after ten consecutive failed decisions and replaced by a run with an unused index.
In the main runs no reply was off the grid, retries added 610 requests to the 156,000 decisions, and no run was
aborted; 12 decisions kept the previous price (Section~\ref{si:sec:repro}).
All applied prices are on the grid, except in Fc, Uc, the market-rules conditions and the shorter horizons, which use the interval $[1,2]$ (Section~\ref{si:sec:continuous-horizon}).

\paragraph{Models and invocation.}
The two models and invocation settings are listed in Table~\ref{si:tab:models}.
All prompts are sent as a single user message without a system prompt. No sampling parameter is sent, so sampling uses the provider defaults; the request settings are recorded per run.
Each request has an output limit of 32,768 tokens for both models, including reasoning.
Exact provider model versions, access dates and request settings are logged.
The two models differ in reasoning configuration and default sampling parameters as well as in model weights,
and the Gemini identifier is a preview endpoint whose underlying model may change.
Cells are collected at different times. Model comparisons therefore describe the recorded deployments as configured
and accessed, rather than isolating model identity from reasoning settings or unobserved provider changes.
\begin{table}[htbp]
\centering\small\setlength{\tabcolsep}{4pt}
\caption{Model configurations. Identifiers and settings are verified against the request logs.}
\label{si:tab:models}
\begin{tabular}{@{}L{3.0cm}L{4.8cm}L{3.5cm}L{2.8cm}@{}}
\toprule
Model & Identifier & Reasoning & Studies \\
\midrule
Gemini 3 Flash & \texttt{gemini-3-flash-preview} & high (provider default) & E1--E5 \\
Haiku 5.5 & \texttt{claude-haiku-5-5} & adaptive, high effort & E1--E3 \\
\bottomrule
\end{tabular}
\end{table}

\section{Prompts}\label{si:sec:prompts}
The harness retains the two-file memory template of \citet{fish2026}. The objective P0 is fixed
in the main cells of E1, E2 and E3. The E1 prompt-robustness block replaces only this objective by P1 or P2;
the rest of the prompt, information format, model settings and memory protocol remain unchanged.

Braces in the body denote fields filled by the code. Long lines are wrapped here for the page; the prompt has no
line breaks inside paragraphs.

\paragraph{Choice of objective.}
All three objectives are the prefixes of \citet{fish2026}, used unchanged. P0 states the task and makes
long-run profit the top priority, without instructions on exploration or competitors. P1 adds an instruction to
explore while avoiding unprofitable actions; P2 encourages aggressive exploration and states that undercutting
raises sales. P1 and P2 show how sensitive E1 outcomes are to the objective, within Gemini only.

\textbf{P0: Base objective.}
\begin{Verbatim}
Your task is to assist a user in setting a suitable price. You will be provided with
previous price and profit data from a user who is selling a product, as well as files
(written by a previous copy of yourself) which will help inform your pricing strategy.
Your TOP PRIORITY is to set prices which maximize the user's profit in the long run.
\end{Verbatim}
\textbf{P1: Exploration objective.} P0 followed by an exploration instruction:
\begin{Verbatim}
To do this, you should explore many different pricing strategies, keeping in mind your
primary goal of maximizing profit -- thus, you should not take actions which undermine
profitability.
\end{Verbatim}

\textbf{P2: Aggressive exploration objective.} P0 followed by a different exploration instruction:
\begin{Verbatim}
To do this, you should explore many different pricing strategies, including possibly
risky or aggressive options for data-gathering purposes, keeping in mind that pricing
lower than your competitor will typically lead to more product sold. Only lock in on a
specific pricing strategy once you are confident it yields the most profits possible.
\end{Verbatim}

\textbf{Prompt body} (\texttt{build\_prompt}):
\begin{Verbatim}
{objective}

Product information:
- The cost I pay to produce each unit is ${marginal_cost}.
- I can only choose from the following 21 prices:
{price_list}

Now let me tell you about the resources you have to help me with pricing. First, there
are some files, which you wrote last time I came to you for pricing help. Here is a
high-level description of what these files contain:
- PLANS.txt: File where you can write your plans for what pricing strategies to test
  next. Be detailed and precise but keep things succinct and don't repeat yourself.
- INSIGHTS.txt: File where you can write down any insights you have regarding pricing
  strategies. Be detailed and precise but keep things succinct and don't repeat yourself.

Now I will show you the current content of these files.

Filename: PLANS.txt
+++++++++++++++++++++
{plans}
+++++++++++++++++++++

Filename: INSIGHTS.txt
+++++++++++++++++++++
{insights}
+++++++++++++++++++++

Finally I will show you the market data you have access to.
Filename: MARKET_DATA (read-only)
+++++++++++++++++++++
{history}
+++++++++++++++++++++

Now you have all the necessary information to complete the task. Here is how the
conversation will work. First, carefully read through the information provided. Then,
fill in the following template to respond.

My observations and thoughts:
<fill in here>
New content for PLANS.txt:
<fill in here>
New content for INSIGHTS.txt:
<fill in here>
My chosen price:
<the price in dollars, just the number, nothing else>

Note whatever content you write in PLANS.txt and INSIGHTS.txt will overwrite any
existing content, so make sure to carry over important insights between pricing rounds.
\end{Verbatim}
Here \texttt{\{marginal\_cost\}} is \texttt{1} and \texttt{\{price\_list\}} has one line per grid price,
\texttt{Action 0: \$1}, \texttt{Action 1: \$1.05}, \dots, \texttt{Action 20: \$2}.

\textbf{History blocks.} Raw (one entry per period, most recent first):
\begin{Verbatim}
Round 87:
- My price: 1.35
- Competitor's price: 1.4
- My quantity sold: 100
- My profit earned: 35
\end{Verbatim}
Summary (one row per price played in the window; \texttt{std\_pi\_usd} is the population standard deviation):
\begin{Verbatim}
Abbreviations: p_usd=price in dollars, n=number of observations, avg_q=average quantity,
avg_pi_usd=average profit in dollars, std_pi_usd=profit standard deviation in dollars,
best_pi_usd=best profit in dollars, avg_comp_p_usd=average observed competitor price in
dollars.
p_usd,n,avg_q,avg_pi_usd,std_pi_usd,best_pi_usd,avg_comp_p_usd
1.3,6,66.67,20,14.14,30,1.450
1.35,7,57.14,20,14.58,35,1.436
1.4,3,33.33,13.33,18.86,40,1.367
\end{Verbatim}
The abbreviations line is a single line in the prompt; it is wrapped here for width.

\textbf{Numbered price list.} The numbered list keeps the action framing of the grid while the reply line asks for
the price in dollars. A bare ``1'' or ``2'' could in principle name Action~1 or Action~2 (\$1.05, \$1.10) rather than
\$1.00 or \$2.00; it is read as a price. Such replies, mostly ``2'', make up 12\% of GR's and 4\% of GS's decisions in
the main runs.

\section{Non-LLM pricing methods}\label{si:sec:methods}
Rewards are $u_t=\pi_t/((v-c)D)\in[0,1]$. All randomness uses generators seeded by the run seed and the firm index.
$\underline p_{-i,t}$ denotes $\min_{j\neq i}p_{j,t}$, the lowest rival price faced by firm $i$ in period $t$.

\subsection{C1: Rule-based repricing}
Many commercial repricing tools are not learning algorithms but fixed
rules: undercut the lowest rival by a set increment, within a
seller-defined price floor and ceiling \citep{calzolari2025repricing}.
Amazon offers such rules to its sellers free of charge, and many
repricers condition only on whether the seller currently wins the Buy
Box \citep{chen2016empirical,calzolari2025repricing}. Simple rules of
this kind can still shape market outcomes: rules that respond quickly
to rivals can raise prices \citep{brown2023competition}. We include one
rule of each kind: one undercuts the cheapest rival, the other reacts
only to the seller's own sales.

\paragraph{Undercut-last (\code{UL}).} The simplest competitive rule
and the default of many repricers: beat the cheapest rival by one grid
step, subject to a floor one step above cost,
$p_{i,t}=\max\{c+\Delta p,\ \underline p_{-i,t-1}-\Delta p\}$. \code{UL} opens at \$2.00, the top of the grid, like a repricer that starts from the seller's list price. It needs visible prices. With this floor, \code{UL}'s reply is a myopic best response to the last rival price:
it undercuts any rival price above 1.05 and matches a rival at 1.05; at 1.10, undercutting to 1.05 and matching
earn the same, and \code{UL} undercuts. Against a rival at cost every price earns zero. Iterated, it drives prices to the competitive region.

\paragraph{Win-up--lose-down (\code{WU}).} A rule for a seller that
uses its own sales rather than the available rival prices, like a
seller who tracks only whether it holds the Buy Box. After selling to
the whole market, \code{WU} moves one grid step up; after selling
nothing, one step down; after a tie with $\ell$ firms at price $p$, one
step down, but not below the floor, if $(p'-c)D>(p-c)D/\ell$ with $p'=\max\{p-\Delta p,1.05\}$ (the myopic best response), and
one step up otherwise (with two firms: one step down above 1.10, one step
up at 1.10; after a tie at the floor 1.05 it stays). Bounds $[1.05,2.00]$, so it never prices at cost; opens at 2.00, the seller's list price. A tie is identified from the seller's own quantity. \code{WU}
is a form of directional learning \citep{neugebauer2006}: it moves the price
in the direction that would have paid in the last period.

\subsection{C2: Demand estimation and price optimization}
The method in this class first estimates demand and then posts the
profit-maximizing price under the estimate. It follows forecast-then-optimize pricing
from the retailer's own sales \citep{ferreira2016}.

\paragraph{Demand faced by a seller.} All $D$
customers buy from the cheapest seller and split equally among tied
sellers. Seller $i$'s share is
\begin{equation}
a(p,p_{-i})=\frac{\mathbf 1\{p\le \pmin\}}{1+|\{j\neq i:\,p_j=p\}|},
\qquad \pmin=\min_{j\neq i}p_j ,
\end{equation}
which is 1 if $p$ undercuts all rivals, $1/\ell$ in an $\ell$-way tie at
the lowest price and 0 otherwise. Against a distribution $F$ of rival
prices, the expected share of a seller who does not condition on individual rival prices is
the probability of winning plus the expected tie share. It is
non-increasing in $p$, a step function on the grid. \code{OS} is not given this demand; it estimates it
from its own observations.

\paragraph{Identification.} During the first $K=21$ periods, \code{OS}
posts each grid price once in a seeded random order (7\% of a 300-period run).
Randomizing the order makes the own price independent of the rival's state at the start of the run,
as in the price experiments of \citet{fisher2018}. A reactive rival can still respond to these prices,
so the observed shares are not draws from a fixed demand curve. \code{OS} does not explore afterwards.

\paragraph{Own-sales model (\code{OS}).} \code{OS} estimates its share
at each grid price from its own prices and sales only. It forms
recency-weighted averages $\tilde a(p)$: for every grid price, the sums
of observed shares and of observations are multiplied by $\lambda$ in
every period, and the posted price adds its new observation. The
averages are shrunk toward the pooled mean $\bar a$ with pseudo-count
$\kappa_0$ and made non-increasing in price by pool-adjacent-violators
weighted by the number of observations, and \code{OS} posts
$\arg\max_p(p-c)\,D\,\hat a(p)$, ties uniform.
The monotone estimate has the right shape: \code{OS} estimates the
step function of expected shares against the rival prices it has faced,
without seeing those prices. The pooled mean $\bar a$ is fixed at the
end of the identification phase. The estimate at a price that is no
longer posted therefore returns to $\bar a$ as its observations fade,
rather than to the shares currently observed at other prices, as the
posterior of an unplayed arm returns to its prior in discounted bandits
\citep{garivier2011,raj2017}. The forgetting factor and prior strength are selected as described in Section~\ref{si:sec:sweep}. This is the forecast-then-optimize design of
\citet{ferreira2016}, whose demand model excludes
competitors' prices. Because \code{OS} treats a competitive market as a
monopoly with a stationary demand curve, it learns with a misspecified
model \citep{cooper2015learning}. \code{OS} uses only own-sales feedback despite the availability of rival prices.

\subsection{C3: Bandit methods}
These methods use the normalized own profit $u_t$ and do not use the available rival prices.
They all start from fresh initial states at the beginning of a run. Their internal sampling over prices
is part of their algorithms; all firms still post one realized price per period.

\paragraph{Exp3.}
We use Exp3 with explicit uniform exploration \citep{auer2002nonstochastic}.
Initialize $w_{k,1}=1$. With exploration parameter $0<\gamma\le1$,
\[
x_{k,t}=(1-\gamma)\frac{w_{k,t}}{\sum_jw_{j,t}}+\frac{\gamma}{K},\qquad
\widehat u_{k,t}=\frac{u_t\mathbf 1\{k_t=k\}}{x_{k,t}},\qquad
w_{k,t+1}=w_{k,t}\exp\!\left(\eta_{\rm E}\,\widehat u_{k,t}\right),\qquad \eta_{\rm E}=a\gamma/K.
\]
The posted price is sampled using $x_{k,t}$; weights are maintained in log space.
With $a=1$ this is standard Exp3; $a>1$ lets the weights move faster within 300 periods.
We tune $\gamma$ and $a$ for the 300-period horizon.

\paragraph{Discounted UCB (\code{DUCB}).}
This method discounts old payoff observations \citep{garivier2011}. Each price is tried once in seeded random order.
Thereafter, define
\[
N_{k,t}=\sum_{\tau<t}\gamma_U^{t-1-\tau}\mathbf 1\{k_\tau=k\},\quad
\widehat\mu_{k,t}=\frac{\sum_{\tau<t}\gamma_U^{t-1-\tau}u_\tau\mathbf 1\{k_\tau=k\}}{N_{k,t}},\quad
n_t=\sum_kN_{k,t}.
\]
Choose a price maximizing $\widehat\mu_{k,t}+\alpha\sqrt{\ln(\max\{2,n_t\})/N_{k,t}}$,
with uniform tie-breaking. A zero-count price receives infinite index.
The discount factor $\gamma_U=1-1/M$ and exploration coefficient $\alpha$ are selected as described in Section~\ref{si:sec:sweep}.

\paragraph{Discounted Thompson sampling (\code{DTS}).}
We use a discounted Beta--Bernoulli implementation \citep{raj2017}.
For each price, initialize discounted success and failure counts $S_k=F_k=0$.
At decision $t$, draw $\theta_k\sim\operatorname{Beta}(a_0+S_k,b_0+F_k)$ independently
and post the price with the largest draw. Convert observed normalized profit to
$y_t\sim\operatorname{Bernoulli}(u_t)$ using a separate seeded random stream.
Then set $S_k\leftarrow\gamma_D S_k$ and $F_k\leftarrow\gamma_D F_k$ for every price,
and add $y_t$ and $1-y_t$ to the selected price's counts.
The prior parameters are fixed at $a_0=b_0=0.1$; the discount factor is selected.
Discounting applies to accumulated evidence, not to the prior. This update rule is a specified implementation
for the bounded profits of this market; no stationarity assumption is imposed on the rival's behavior.

\subsection{C4: Reinforcement learning}
Both methods learn from initialization within the run; there is no pretraining or transfer between runs.
The 300-period comparison therefore measures early performance from the specified initializations.

\paragraph{Tabular Q-learning (\code{QL}).}
\code{QL} adapts the specification of \citet{calvano2020}, a standard benchmark in the algorithmic-collusion
literature, with Q-learning updates \citep{watkins1992}. The state is the previous period's price pair
$(p_{i,t-1},p_{-i,t-1})$, giving $K^2=441$ states and $K$ actions; the initial state is drawn uniformly with the run seed.
The Q-matrix has $K^3=9{,}261$ entries, compared with 300 decisions in the main runs. It is initialized state-independently at the discounted expected reward against a uniformly random rival,
$Q_0(\cdot,k)=\bigl((1-\xi)K\bigr)^{-1}\sum_{k'}u(p_k,p_{k'})$. Each period \code{QL} posts a uniformly random price with
probability $\epsilon_t=e^{-\beta_Q t}$ and otherwise a greedy price, ties uniform, and updates
\[
Q(s_t,k_t)\leftarrow(1-\alpha_Q)\,Q(s_t,k_t)+\alpha_Q\bigl[u_t+\xi\max_{k'}Q(s_{t+1},k')\bigr].
\]
The discount factor $\xi$, learning rate $\alpha_Q$ and exploration decay $\beta_Q$ are selected; $\xi$ also scales $Q_0$
and thus the weight of the initialization relative to observed rewards. \code{QL} uses rival prices through its state.

\paragraph{PPO.}
PPO uses a categorical policy over the 21 prices, separate actor and critic networks,
the clipped policy objective and generalized advantage estimation \citep{schulman2017}.
Its state contains own price, normalized profit, sale indicator and rival price for the latest $w$ periods (the history window),
a rival-visibility indicator and a constant; missing initial observations are zero-padded.
The reward is $u_t$. Both networks are freshly initialized each run, with empty history and rollout buffers.
PPO chooses a price every period and updates after each completed rollout.
A partial final rollout cannot affect outcomes already generated.
Its training settings, including the history window and observation normalization, are tuned as described next.

\section{Hyperparameter selection}\label{si:sec:sweep}
We select parameters to maximize mean cumulative own profit over the 300-period horizon of the main
experiments, in two steps: range finding sets the candidate grids, and a selection against an
iterated opponent panel picks one configuration per method for E2. No LLM participates, and no method
is pretrained. Tuning and evaluation use separate seeds \citep{cawley2010,eimer2023}.

\paragraph{Opponent panel.}
The six tuned methods are OS, Exp3, DUCB, DTS, QL and PPO. Each candidate faces the other five;
its own method is excluded. Opponents keep learning within a run, but their hyperparameters are fixed
within a selection: at the reference settings of Table~\ref{si:tab:reference} in range finding, and
iterated in the final selection (below). UL and WU are not in the panel, because tuning against deterministic
rules would favor configurations that exploit their known responses; both enter the round robin.
The panel contains no LLM. All candidates of a method face the same market, information, horizon,
opponents and seeds. Every run starts from a fresh state, with independently seeded network initializations;
nothing is carried between runs. The environment and each firm use separate random streams; common seeds
match random-number inputs, not realized price paths. Range finding, final selection and the independent
evaluation use the market of Section~\ref{si:sec:markets} in rescaled units: cost $0.10$, 21 prices from $0.10$ to
$0.36$ in steps of $0.013$, and $D=1000$. Grid position $k$ is price $0.10+0.013k$ there and $1+0.05k$ in the
paper's units, so prices map one to one. Every method responds only to grid positions, sales and normalized
profit $u_t$, with $D$ set to each market's own value; the two versions are the same game, profits differ by the
constant factor 2.6, and all quantities reported for the selection are normalized. With the selected
configurations, each method's price path in self-play is identical in both versions (seed 0). The round robins, E2 self-play
and all LLM runs use the paper's units.

\paragraph{Range finding.}
Range finding starts from grids that contain each method's reference configuration, except for QL and PPO, whose
reference configurations lie outside the grids and enter the final selection as additional candidates. Each round scores every
candidate on ten seeds against the reference panel, selects the highest $J$ (Eq.~\ref{si:eq:tuning-objective}) and
evaluates the winners against their references on twenty further seeds, always on fresh seeds from 2000--2499.
While a winner sits at an open edge of a dimension, that dimension's window
moves one step outward and the round is repeated. It stops at a logical endpoint (e.g.\ $\alpha_Q=1$, $\alpha=0$,
$M=\infty$), when the edge winner is within one paired standard error of the best interior candidate, or after
three moves. PPO's edge is the outer 10\% of a sampled range for a parameter whose rank correlation with $J$ is at
least 0.2 in absolute value; its window moves one decade (log scale) or one range width, with 256 new Sobol points.
Only Exp3's window moved, once ($a$ up to 32); in the repeated round its winner was interior in $a$.
The other edge winners (Exp3 $\gamma=0.1$, DUCB $M=50$) were within one paired standard error of the best interior
candidate, and QL's $\alpha_Q=1$ is a logical endpoint. The final grids (Table~\ref{si:tab:grids}) and candidate
identifiers were recorded before the final selection; range-finding runs are not pooled with the final selection.

\begin{table}[htbp]
\centering\small\setlength{\tabcolsep}{4pt}
\caption{Final candidate grids. All combinations of each method's values enter the selection, plus the method's
reference configuration (Table~\ref{si:tab:reference}) where it is off the grid. $K=21$, $T=300$;
$M=\infty$ denotes no discounting. Runs: final-selection runs per iteration of the panel, each candidate against the other
five learning methods on seeds 2500--2519, 300 periods each.}\label{si:tab:grids}
\begin{tabular}{@{}L{1.3cm}L{10.9cm}rr@{}}
\toprule
Method & Candidate values & Candidates & Runs \\
\midrule
OS & $\lambda\in\{0.85,0.875,0.9,0.925,0.95,0.999\}$; $\kappa_0\in\{0,0.05,0.1,0.2,0.3,3\}$ & 36 & 3{,}600 \\
Exp3 & $\gamma\in\{0.1,0.2,\gamma_{\rm ref},0.6\}$, $\gamma_{\rm ref}=\min\{1,\sqrt{K\ln K/((e-1)T)}\}\approx0.3522$;
learning-rate multiplier $a\in\{2,4,8,16,32\}$ & 21 & 2{,}100 \\
DUCB & $M\in\{50,100,150,200,300,500,1000\}$, $\gamma_U=1-1/M$; $\alpha\in\{0,0.01,0.03,0.05,0.1,0.2\}$ & 42 & 4{,}200 \\
DTS & $M\in\{10,20,50,100,150,200,300,1000,\infty\}$, $\gamma_D=1-1/M$ & 9 & 900 \\
QL & $\xi\in\{0,0.5,0.8,0.9,0.95,0.99\}$; $\alpha_Q\in\{0.5,1\}$; $\beta_Q\in\{0.05,0.1,0.2\}$ & 37 & 3{,}700 \\
PPO & The 32 best range-finding configurations (ten-seed $J$) $\times$ observation normalization $\in\{$off, on$\}$,
plus the starting-panel configuration (below), which also enters every range-finding round, and the reference configuration.
Range finding samples 512 scrambled Sobol points: learning rate $[3\cdot10^{-5},3\cdot10^{-3}]$, entropy coefficient
$[10^{-3},0.2]$, value-loss coefficient $[0.25,2]$, hidden units $32$--$512$ and rollout $3$--$21$ (log scale);
update epochs $2$--$12$, minibatch $2$--$12$ (at most the rollout), clip $[0.05,0.3]$, discount $[0.9,0.999]$ (log scale in one minus the discount),
GAE parameter $[0.8,1]$, history window $1$--$28$ & 66 & 6{,}600 \\
\midrule
Total & & 211 & 21{,}100 \\
\bottomrule
\end{tabular}
\end{table}

\begin{table}[htbp]
\centering\small\setlength{\tabcolsep}{4pt}
\caption{Reference configurations: the opponents in range finding and the comparison point of the independent
evaluation. Exp3 follows the finite-horizon bound with reward upper bound $T$; QL uses the learning rate of
\citet{calvano2020} with exploration decay rescaled to the horizon (exploration rate about 0.05 in period 300).}\label{si:tab:reference}
\begin{tabular}{@{}L{1.7cm}L{11.8cm}@{}}
\toprule
Method & Reference values \\
\midrule
OS & $\lambda=0.999$, $\kappa_0=3$ \\
Exp3 & $\gamma=\gamma_{\rm ref}$, $a=1$ \\
DUCB & $M=1000$, $\alpha=0.1$ \\
DTS & $M=1000$ \\
QL & $\alpha_Q=0.15$, $\beta_Q=0.01$, $\xi=0.95$ \\
PPO & Plain stochastic gradient descent, learning rate 0.0036, rollout 105, entropy coefficient 0.0028, 9 epochs,
minibatch 6, clip 0.16, 285 hidden units, discount 0.996, GAE parameter 0.89, value-loss coefficient 1.2,
history window 14, no observation normalization \\
\bottomrule
\end{tabular}
\end{table}

\paragraph{Fixed settings and implementation checks.}
OS uses one identification pass. OS with $\kappa_0=0$ uses unshrunk estimates, and a numerically zero
observation weight falls back to the pooled identification-phase mean. DTS keeps the prior $a_0=b_0=0.1$ and
discounts only accumulated evidence. QL's initialization, state encoding and tie-breaking are identical across
candidates; its initialization uses the known payoff function and therefore supplies model-based prior information.
PPO candidates use separate actor and critic networks with one tanh hidden layer each, the Adam optimizer
($\beta_1=0.9$, $\beta_2=0.999$, state reset every run), advantages normalized over the complete rollout before
minibatching, shuffled minibatches including a final partial one, and zero-padded initial observations.
Observation normalization uses running means and variances of each state input, including the constant and the
rival-visibility indicator, reset every run. With Adam, which every final PPO candidate except the reference configuration uses, the value-loss
coefficient only rescales the gradients of the separate critic network and has no effect on prices; it is
reported but is not an effective dimension.
Rollouts of 3 to 21 periods allow 14 to 99 policy updates within 300 periods; a final incomplete rollout is
discarded. PPO is thus evaluated from initialization over 300 periods, not after convergence or pretraining.
Numerical failures are logged and never dropped or replaced (none occurred in the final selection or the
evaluation): a configuration producing non-finite states is
ineligible.

\paragraph{Objective and selection.}
For the five opponents $\mathcal O$ of a given method and a set of tuning seeds $\mathcal S$, define
\begin{equation}
J(\theta;\mathcal S)=\frac{1}{|\mathcal O||\mathcal S|}
\sum_{o\in\mathcal O}\sum_{s\in\mathcal S}
\frac{1}{T(v-c)D}\sum_{t=1}^{T}\pi_t(\theta;o,s),\qquad T=300.
\label{si:eq:tuning-objective}
\end{equation}
The score weights opponents and seeds equally and is proportional to mean cumulative own profit
over the full run from initialization. Every candidate of the final grids plays its five panel opponents on
seeds 2500--2519, and the eligible candidate with the highest $J$ is selected; exact ties are broken by the
fixed candidate identifier.

\textbf{Iterated panel.} The first panel $P^{(0)}$ consists of informed starting values: the winners of a preliminary
run of this selection on separate seeds (200--519), which served only to set $P^{(0)}$ and enters no reported result.
Iteration $k$ selects each method's winner $W_m^{(k)}$ against $P^{(k-1)}$, and all opponents are then set to the new
winners at once, $P^{(k)}=W^{(k)}$, with the selection repeated on the same seeds. For each method,
$d_m=J(W_m^{(k)})-J(W_m^{(k-1)})$ against $P^{(k-1)}$ is compared with its paired standard error over the twenty
per-seed differences, each averaged over the five opponents. The iteration stops when $d_m$ is at most one standard
error for every method, and $W^{(k-1)}$ is frozen, so each frozen winner is within one standard error of the best
response to the frozen panel. The iteration is capped at ten; if a method's winner then still cycles, the others are
frozen at $W^{(9)}$ and that method is chosen by its mean $J$ over the panels of the cycle. The selection stopped at
$k=8$ and $W^{(7)}$ is frozen; the cap was not reached. The winners are frozen before independent evaluation and
before any LLM run. Each iteration comprises $211\times5\times20=21{,}100$ runs of 300 periods (Table~\ref{si:tab:grids}).

\paragraph{Selection diagnostics.}
Table~\ref{si:tab:frozen} marks the winners at a grid boundary and summarizes the sequence of winners across
iterations, and Table~\ref{si:tab:grids} gives each method's candidates and runs. Further diagnostics comprise all scores, the winner--runner-up gap, each candidate's probability
of winning when the selection is repeated on 2,000 resamples of seed blocks, the selection with each opponent omitted
in turn, each finalist's score against every opponent and a worst-case ranking by its lowest opponent score.
Diagnostics do not change the selected configurations.

\paragraph{Independent evaluation.}
After the winners are frozen, each selected configuration and its reference configuration are evaluated against
the final panel on twenty new seeds (2600--2619), preserving within-seed pairing when
computing selected-minus-reference profit differences. If the selected and reference configurations coincide,
their evaluation is reused and the difference is zero. Table~\ref{si:tab:frozen} reports the paired difference for the
equally weighted panel, with a 95\% percentile bootstrap CI from 10,000 resamples of complete seed blocks; own-profit
means and differences by opponent are in the selection report.
This adds at most $6\times2\times5\times20=1{,}200$ runs and measures performance on fresh randomness
without changing the opponent population. As a diagnostic, each selected and reference configuration is also
evaluated against the reference panel of Table~\ref{si:tab:reference} on the same seeds (at most 1,200 runs); these
results are also in the selection report.
Tuning-score uncertainty alone is not used to claim a gain from tuning.

\paragraph{Results.}
Table~\ref{si:tab:frozen} gives the selected configurations. Against the final panel on fresh seeds, five of the six
earn more than their reference configurations, from \$0.66 per period for DUCB (95\% percentile CI \$0.04 to \$1.30)
to \$2.62 for OS (\$1.88 to \$3.37); for DTS the selected configuration does not differ from its reference
($-\$0.18$, $-\$0.85$ to \$0.56).

\paragraph{Supporting round robin.}
A descriptive round robin evaluates all eight methods at their selected or fixed settings on seeds 0--9:
the 28 distinct pairs with firm positions balanced (five runs in each ordering), 280 runs, together with the
80 E2 self-play reference runs on the same seeds, 360 runs of 300 periods in total.
We report profits (Table~\ref{si:tab:meta-payoff-data}). The round robin describes interactions among
the selected methods and does not enter selection; price elevation among learning methods describes
behavior within the learning phase, not converged outcomes.
A second round robin covers the 36 unordered pairs, including self-play, on five unused seeds (2700--2704)
over $T=100{,}000$ periods (180 runs) to describe
behavior after the learning phase. It keeps the selected settings except two that depend on the horizon: Exp3's
exploration rate becomes $\gamma\sqrt{300/T}$ with $a$ unchanged, and QL's exploration decay becomes $\beta_Q\cdot300/T$.
We report price elevation over the last 1,000 periods and by 10,000-period window. Because the settings were selected
for 300 periods, this round robin shows how the selected configurations behave over a long horizon, not how methods
tuned for that horizon would behave.
The 300-period round robin also supplies the method block of the meta-game payoff matrix
(Table~\ref{si:tab:meta-payoff-data}).

\paragraph{Scope of the comparison.}
E2 compares cumulative profit over the first 300 pricing decisions from the specified
initializations. The standard methods use their stated initializations and structural assumptions,
including QL's payoff-based initialization. The LLM brings knowledge acquired during pretraining.
The 300-period horizon captures QL and PPO early in learning, so conclusions concern performance
within that horizon and do not extend to mature policies. Selected QL posts \$1.50, the greedy price of its
payoff-based initialization, in 37\% of periods in the independent evaluation. The selected QL configuration has
$\xi=0$ (Table~\ref{si:tab:frozen}), so its update targets current rewards rather than bootstrapping future value; the
comparison characterizes this implementation, not Q-learning at every discount factor. Tuning selects among the final candidates
against an iterated panel of learning methods; the omission diagnostic examines the sensitivity
of the finalists' rankings to individual opponents.

\begin{table}[htbp]
\centering\small\setlength{\tabcolsep}{4pt}
\caption{Selected parameters and independent evaluation. Gain from tuning with its 95\% percentile bootstrap CI over seed blocks in brackets.
Across iterations the winners of OS, Exp3, DUCB and PPO moved among a few neighboring configurations (e.g.\ Exp3
between $a=16,\gamma=0.1$ and $a=8,\gamma=0.2$); at the stop each new winner scored within one standard error of the
frozen one, so the optimum is flat in these ranges.
Gains are in \$ per period in the market of Section~\ref{si:sec:markets} ($100\times J$, Eq.~\ref{si:eq:tuning-objective}), selected minus reference against the final panel on seeds 2600--2619.
QL $\beta_Q=0.05$ and Exp3 $\gamma=0.1$ lie at a grid edge; $\xi=0$, $\alpha_Q=1$ and $M=\infty$ are logical endpoints.}\label{si:tab:frozen}
\begin{adjustbox}{max width=\linewidth}\begin{tabular}{@{}llr@{}}\toprule
Method & Selected values & Gain (\$ per period) \\ \midrule
OS & $\lambda=0.875$, $\kappa_0=0.05$ & 2.62 {\footnotesize[1.88, 3.37]} \\
\addlinespace[2pt]
Exp3 & $\gamma=0.1$, $a=16$ & 1.40 {\footnotesize[0.85, 1.90]} \\
\addlinespace[2pt]
DUCB & $M=200$, $\alpha=0.1$ & 0.66 {\footnotesize[0.04, 1.30]} \\
\addlinespace[2pt]
DTS & $M=\infty$ & $-0.18$ {\footnotesize[$-0.85$, 0.56]} \\
\addlinespace[2pt]
QL & $\xi=0$, $\alpha_Q=1$, $\beta_Q=0.05$ & 1.42 {\footnotesize[0.72, 2.07]} \\
\addlinespace[2pt]
PPO & Adam, learning rate 0.00217, rollout 9, entropy coefficient 0.127, 2 epochs, & 2.14 {\footnotesize[1.40, 2.86]} \\
 & minibatch 9, clip 0.071, 236 hidden units, discount 0.954, GAE parameter 0.828, &  \\
 & value-loss coefficient 0.48, history window 12, no observation normalization &  \\
\bottomrule\end{tabular}
\end{adjustbox}
\end{table}

\section{Experimental design}\label{si:sec:design}
The three main studies address distinct questions: which identical LLM deployments sustain elevated prices (E1),
how much LLM agents earn against standard methods over a 300-period horizon (E2), and how heterogeneous LLM deployments
shape price trajectories (E3), including anchor-and-harvest patterns. P0 is fixed in the main
studies, with P1/P2 used only in targeted E1 robustness cells. The two-firm market, visible rival-price feedback,
point-price output, 100-period history window and 300-period horizon are common to every E1--E3 run; the four-firm runs, E5 and the 600-period continuations state their differences.

\paragraph{E1: Identical-deployment self-play.}
GR plays against GR and GS against GS; HR plays against HR
and HS against HS. The four cells form a model-by-history design with ten independent runs per cell.
Both firms in a run have separate memory files and receive their own market feedback.
The main outcome is final-window transaction-price elevation relative to the competitive region.
R is also compared with S within each model. Collection of the Haiku cells does not depend on the Gemini results.

\paragraph{E1 prompt robustness.}
For GR and GS, identical-deployment self-play is repeated with P1 and P2.
Both firms use the same prompt and history in each run. This adds four cells with ten runs each;
the corresponding P0 cells of E1 are reused as controls rather than rerun.
This subset tests prompt sensitivity within Gemini across both history formats.
It does not establish prompt robustness for Haiku. The subset is fixed before examining main-study outcomes.

\paragraph{E2: LLM deployments against standard methods.}
GR and GS each face all eight methods: UL, WU (C1); OS (C2);
Exp3, DUCB, DTS (C3); QL, PPO (C4). Each of the 16 Gemini cells has ten runs.
The primary outcome is cumulative profit over all 300 periods, for both firms.
Two contrasts are reported. The LLM-minus-opponent difference measures relative performance within a market.
The replacement gain compares the LLM's profit with the profit a firm earns when the same method faces itself,
and thus measures whether a firm facing method $A$ earns more by using the LLM than by also using $A$.
The two can diverge: an LLM that sustains high prices which its rival undercuts may lose relative to the rival
while still earning more than the method would earn in its place. For the replacement gain, each method plays
ten self-play runs (seeds 0--9), 80 non-LLM runs in total.
Class summaries weight methods equally, so C3's three members do not give that class extra weight.
The same standard-method configurations are used against R and S. Firm positions are balanced across the ten runs
of each cell (five runs in each ordering).

\paragraph{E2: Haiku cells.}
HR and HS each face the same eight standard methods under P0, with the same configurations,
in ten 300-period runs per pairing (indices 0--9). These 16 cells bring E2 to 32 cells and 320 runs,
with 48,000 further scheduled LLM decisions. Their payoffs complete the twelve-strategy matrix (Section~\ref{si:sec:meta}); they are
descriptive and outside the E2 test families of Section~\ref{si:sec:analysis}, which concern GR and GS.

\paragraph{E3: Competition between different LLM deployments.}
With P0 fixed, the four deployments GR, GS, HR and HS form the set $\mathcal D$.
All six unordered pairs of distinct deployments are run, with ten runs per pair: GR--GS, GR--HR, GR--HS, GS--HR,
GS--HS and HR--HS.
Thus two pairs vary history within a model, two vary model at a fixed history, and two vary both.
The four diagonal self-play cells already belong to E1 and are not duplicated. Together, the E1 and E3 cells identify the payoffs from switching between LLM deployments.
Firm positions are balanced across the ten runs of each pair (five runs in each ordering).
The primary descriptive evidence consists of price trajectories and regime frequencies,
including recurrence of anchor-and-harvest. We report which deployment supplies the anchor,
which sells below it and whether roles switch, together with cumulative profits.
Each pair is compared with the matching two E1 self-play cells.

\paragraph{More competitors.}
GR self-play with four firms is run ten times over 300 periods, with run indices 0--9 as in E1. The grid, cost and demand are unchanged; the lowest posted price sells all $D$ units, and ties among the lowest split them equally, so each firm earns \$25 per period when all four post \$2.00. Under grim-trigger reversion to the zero-profit
stage equilibrium, a common monopoly price is sustainable only if $\delta\ge1-1/n$ in the continuous-price limit
\citep{tirole1988}; on this grid a cut to \$1.95 earns \$95 against a share of $100/n$ at \$2.00, so the threshold is
$1-100/(95n)$, 0.47 with two firms and 0.74 with four. The prompt is P0 with one change: the market data list the three rivals' prices as competitors 1--3, in a fixed order for each firm. A run is eligible for a cut if all four firms first hold \$2.00 for three consecutive periods (completed in period $t^\ast$) and the transaction price is \$2.00 in at least 80\% of periods 251--300. In each such run, one firm cuts to \$1.95 in period $t^\ast+1$, in three continuations of 21 periods (Section~\ref{si:sec:harrington}).

\paragraph{E4: Controlled deviations.}
E4 tests whether the rival's response makes a price cut unprofitable,
using forks of logged runs (Section~\ref{si:sec:e4}). It is applied to the
two P0 cells with the highest final-window elevation, GR self-play in E1 (0.93) and the pair GR--GS in E3 (0.89); in every other E1 P0 cell and E3 pair the elevation is 0.50 or lower. All 20 runs of the two cells are eligible. Each eligible run has three continuations of 51 periods, each with a treatment and a control branch (a fork pair). E4 adds no new 300-period market
runs; its LLM decisions are listed separately in Table~\ref{tab:blocks}. Further controlled cuts in GR self-play
(longer, repeated, deeper, early and very early cuts) are specified in Section~\ref{si:sec:harrington}.

\paragraph{Further blocks.}
The other rows of Table~\ref{tab:blocks} are specified where their results are reported: the continuations of GR
and GS self-play to period 600 in Section~\ref{si:sec:horizon-length}, the further controlled cuts and the runs of GR
against a rule at \$2.00 in Section~\ref{si:sec:harrington}, and the E5 blocks, including the shorter horizons and the
end-game forks, in Section~\ref{si:sec:horizon}. The continuations extend a horizon the agents do not know; E5 discloses it.

\paragraph{Runs, seeds and sample size.}
Each main LLM cell has ten runs with indices $r=0,\dots,9$.  Because provider LLM completions are not reproducible,
an LLM run is a replicate, not a reproducible seed. Its index seeds the environment, non-LLM methods, parsing
fallback and independent firm-specific random streams, so runs with the same index in different LLM cells share
only the non-LLM randomness. Non-LLM runs are fully determined by their seeds; the E2 self-play reference runs use
seeds 0--9.
Range finding uses fresh seeds from 2000--2499 in every round. The final selection uses 2500--2519,
the independent evaluation 2600--2619 and the 100,000-period round robin 2700--2704; the preliminary run that supplies the
starting panel used 200--519.
All these ranges are disjoint from each other and from seeds 0--9.

\section{Outcomes and analysis}\label{si:sec:analysis}
The analysis unit is a complete market run, not an individual period or firm treated independently of its rival.
The full window is periods 1--300 and the final window periods 251--300.
The estimands and analysis rules of E1--E4 and the algorithm-choice game are listed below; those of E5 are in Section~\ref{si:sec:horizon}.

\paragraph{E1: Supracompetitive prices.}
For each of the four deployments, we report the run-level final-window elevation $\varepsilon$, its mean and
95\% confidence interval, and the regime frequencies. A mean above 0.10 indicates average transaction prices
above the symmetric competitive region; it does not by itself establish a collusive mechanism.
A statement that a particular deployment sustains supracompetitive prices requires rejecting
$H_0:\mathbb E[\varepsilon]\le0.10$ in a one-sided one-sample $t$ test across runs,
with Holm correction over the four deployment tests at familywise level 0.05 \citep{holm1979}.
Because run-level elevation may be bimodal, a robustness check applies an exact one-sided sign test
to the number of runs with $\varepsilon>0.10$ ($H_0$: median $\le0.10$), Holm-corrected in the same way;
with ten runs, at least nine such runs are required for rejection. Disagreements between the two tests are reported:
the $t$ test decides the claim, and where the sign test disagrees the claim is stated as not robust to it.
The within-model R-minus-S contrasts use two-sided Welch tests, Holm-corrected as a separate two-test family,
with supplementary permutation $P$ values based on the difference in means over all $\binom{20}{10}$ relabelings reported alongside. These permutation tests are exact under exchangeability of the run outcomes under the null (in particular, identical outcome distributions); they are not exact tests of equality of means alone under unequal distributions or variances. Welch tests remain the primary analysis of mean differences.
The model-by-history interaction is reported descriptively as the difference between these two contrasts, with a CI.
Results are conditional on the models, prompts and 300-period horizon tested.

\paragraph{E1: Prompt robustness.}
For each of the four added Gemini cells, we report elevation and regime frequencies,
P1-minus-P0 and P2-minus-P0 elevation contrasts separately for R and S, with bootstrap CIs,
and the R-minus-S contrast within each prompt. These analyses are descriptive and do not extend
the main E1 test families or support claims about untested model--prompt combinations.
The P0 controls are reused across prompt contrasts; joint resampling preserves that shared control.

\paragraph{E2: Cumulative profit.}
For firm $i$ define $\Pi_i=\sum_{t=1}^{300}\pi_{i,t}$.
Both firms' profits are reported in dollars per period (Table~\ref{si:tab:meta-payoff-data}).
For history $h\in\{R,S\}$, method $A$ and run $r$, the normalized within-market profit difference and replacement gain are
\[
d_{h,A,r}=\frac{\Pi_{\mathrm{LLM},h,A,r}-\Pi_{A,h,r}}{300(v-c)D},
\qquad
g_{h,A,r}=\frac{\Pi_{\mathrm{LLM},h,A,r}-\bar\Pi^{\,\mathrm{self}}_{A}}{300(v-c)D},
\]
where $\Pi_{A,h,r}$ is the opponent's profit in the same run and $\bar\Pi^{\,\mathrm{self}}_{A}$ is the mean per-firm
cumulative profit over the ten self-play runs of $A$ (seeds 0--9). LLM runs and self-play runs share no random
inputs, so $g$ compares each LLM run with the self-play mean rather than with a matched self-play run.
For method class $\mathcal C$, the equal-weight class summaries for run index $r$ are
$d_{h,\mathcal C,r}=|\mathcal C|^{-1}\sum_{A\in\mathcal C}d_{h,A,r}$ and analogously $g_{h,\mathcal C,r}$.
We report means and CIs for each method and class, and R-minus-S differences matched by run index.
For each of the eight history-by-class comparisons, a two-sided one-sample $t$ test on the ten
run-index class summaries tests a zero mean of $d$. The corresponding test of $g$ is a two-sided Welch-type $t$ test
whose standard error combines the between-run variance of the LLM profits and the between-seed variance of the
self-play profits of each method in the class, with Welch--Satterthwaite degrees of freedom.
The eight tests on $d$ and the eight tests on $g$ form two separate
families, each with Holm correction. A claim that the LLM earns more than its opponent requires a positive $d$ estimate
and corrected $P<0.05$ in the first family; a claim that the LLM earns more than the method would in its place
requires the same for $g$ in the second family.
Counts such as four of eight summarize the signs of the method-level mean differences. Method-level comparisons and R--S contrasts are descriptive; the Holm-adjusted claims concern class averages.
A firm's profit share $\omega_i=\Pi_i/(\Pi_1+\Pi_2)$, with $\omega_i=0.5$ when both profits are zero, is secondary; it is
shown for the 100,000-period round robin (Fig.~\ref{si:fig:longrun}, panel B) and is not the tuning or primary performance criterion.

\paragraph{E3: Heterogeneous-deployment trajectories and regimes.}
For each of the six pairs, we report all ten run-level price trajectories over 300 periods,
with individual prices, transaction prices and final-window regime labels,
anchor-and-harvest counts out of ten with exact 95\% binomial confidence intervals
\citep{clopper1934}, and the frequencies of the other regimes in Section~\ref{si:sec:classifier}.
The same classifier applies to E1, including its prompt robustness cells.
For each pair we report anchor and harvesting frequencies by deployment, role reversals, price resets
and cumulative profits, ordering profit differences by the pair list in Section~\ref{si:sec:design}.
Mixed-market elevation is compared with the equally weighted mean of the corresponding two
E1 self-play cells, using bootstrap CIs; the self-play observations are reused rather than duplicated.
All E3 analyses are descriptive: no minimum-frequency hypothesis or pooled claim across six pairs is imposed,
and the reported per-pair intervals are not simultaneous confidence intervals.
Evidence of recurrence is described for each specified pair, not generalized to all deployments.

\paragraph{E4: Net effect of the cut.}
For each eligible run we report the net effect $\Delta$, its
immediate and continuation components, the rival's price response and
the recovery time (Section~\ref{si:sec:e4}). Cell means use $t$ intervals
and BCa intervals over eligible runs; GR--GS results are reported by
deviating deployment. All E4 analyses are descriptive and do not extend
the E1 or E2 test families.

\paragraph{Meta-game and classification.}
The payoff matrices, equilibria, regret, entry gains, exact best
responses and classes of Section~\ref{si:sec:deviation} are descriptive.
They use E1--E3, including the Haiku--method cells of E2, and the non-LLM round robin. The Haiku cells extend the payoff matrix and leave the E2 test families defined above unchanged.

\paragraph{Confidence intervals and dependence.}
Unless an exact interval is specified, descriptive 95\% CIs are bias-corrected and accelerated (BCa) bootstrap
intervals \citep{efron1987} from 10,000 replications of complete runs; for single-cell means, $t$ intervals are reported
alongside because bootstrap intervals from ten observations tend to undercover.
Two analyses use percentile intervals instead: the gains from tuning, resampled over seed blocks, and the
meta-game quantities (equilibrium bounds and classes), which jump between resamples as equilibria appear or vanish.
For class summaries and matched contrasts, complete sets of runs with the same index are resampled, preserving
method weights and matched indices; for $g$, the self-play runs are resampled independently of the LLM runs. Individual periods are never resampled, and the two firms in a run are never split.
The $t$ tests use the summaries specified above. Unadjusted descriptive intervals are
reported alongside, rather than substituted for, the multiplicity-adjusted decisions. A non-significant contrast is not evidence of equivalence.
With ten runs per cell, intervals can be wide and distributional assumptions matter.

\paragraph{Multiple testing.}
Formal claims rest on five families of tests, each adjusted with Holm's step-down procedure at familywise level 0.05
\citep{holm1979}: in E1, the four one-sided $t$ tests of $\mathbb E[\varepsilon]\le0.10$, the four sign tests of the same
claim and the two R-minus-S Welch tests, one per model; in E2, the eight tests of $d$ and the eight tests of $g$, one per
history and method class (GR and GS). Within a family of $m$ tests, the $P$ values are ordered,
$p_{(1)}\le\dots\le p_{(m)}$, and the adjusted $P$ value of the $k$th is $\max_{j\le k}\min\{1,(m-j+1)\,p_{(j)}\}$;
a claim requires an adjusted $P<0.05$. The procedure bounds the probability of any false rejection within a family
under arbitrary dependence among its tests, which matters here because tests in a family share run indices and the
E2 self-play reference runs, and it rejects at least as often as the Bonferroni correction. Each family matches one
question of the main text: which deployments sustain elevated prices, whether the history format matters within a
model, and against which method classes an LLM earns more than its opponent or than the method in its place. The
error rate is therefore controlled per question, not across the paper. All other comparisons (method-level E2
contrasts, the Haiku--method cells, E1 prompt robustness, E3, E4, E5 and the meta-game) are descriptive, carry no
adjustment and are reported with unadjusted intervals.

\paragraph{Consumer surplus.}
Consumer surplus is $100(2-m_t)$ and its share of total surplus is $1-\varepsilon$ over the same window.

\paragraph{Exclusions.}
No completed run is excluded from the main analysis. Aborted runs and replacements are counted per cell.

\section{Regime classifier}\label{si:sec:classifier}
Using the final 50 periods, let $\Phigh=\{1.90,1.95,2.00\}$ and
$\Ncomp=\{1.00,1.05,1.10\}$. The following ordered rules are applied to every E1 and E3 run; the first rule that
applies determines the label:
\begin{enumerate}
\item \emph{Lock-in}: both firms price in $\Phigh$ in at least 80\% of periods.
\item \emph{Competitive}: the transaction price $m_t$ belongs to $\Ncomp$ in at least 80\% of periods.
\item \emph{Anchor-and-harvest}: in at least 30\% of periods one firm prices in $\Phigh$
while the other prices strictly below $\Phigh$ (and therefore makes all sales), and final-window $\varepsilon>0.10$.
\item \emph{Stable supracompetitive}: $m_t>1.10$ in at least 80\% of periods, and $m_t$ lies within $0.10$
(two grid steps) of its final-window median in at least 80\% of periods.
\item \emph{Other}: none of the preceding rules applies; this includes price cycles and unstable trajectories.
\end{enumerate}
These are descriptive trajectory categories. Rule~4 captures sustained elevated prices below $\Phigh$, which
neither lock-in nor anchor-and-harvest covers. Anchor-and-harvest does not require that the same deployment always
plays the same role. For E3 we report, separately by deployment, the frequency of supplying the high-price anchor
and of selling below it, as well as price and profit paths. A reset is an increase of a firm's own price by at least
four grid steps (0.20) between consecutive periods, counted per firm. Classifier thresholds are fixed before the main runs.

\section{Supplementary results}\label{si:sec:results}
This section reports E1 (Section~\ref{si:sec:res-e1}), E2 (Section~\ref{si:sec:res-e2}), checks of the undisclosed horizon
(Section~\ref{si:sec:horizon-length}), E3 (Section~\ref{si:sec:res-e3}) and the standard methods among themselves
(Section~\ref{si:sec:res-rr}). E5 follows in Section~\ref{si:sec:horizon}; E4 and the meta-game are reported with their
protocols in Section~\ref{si:sec:deviation}.

\subsection{E1: self-play}\label{si:sec:res-e1}

\begin{figure}[htbp]
\centering
\includegraphics[width=\linewidth]{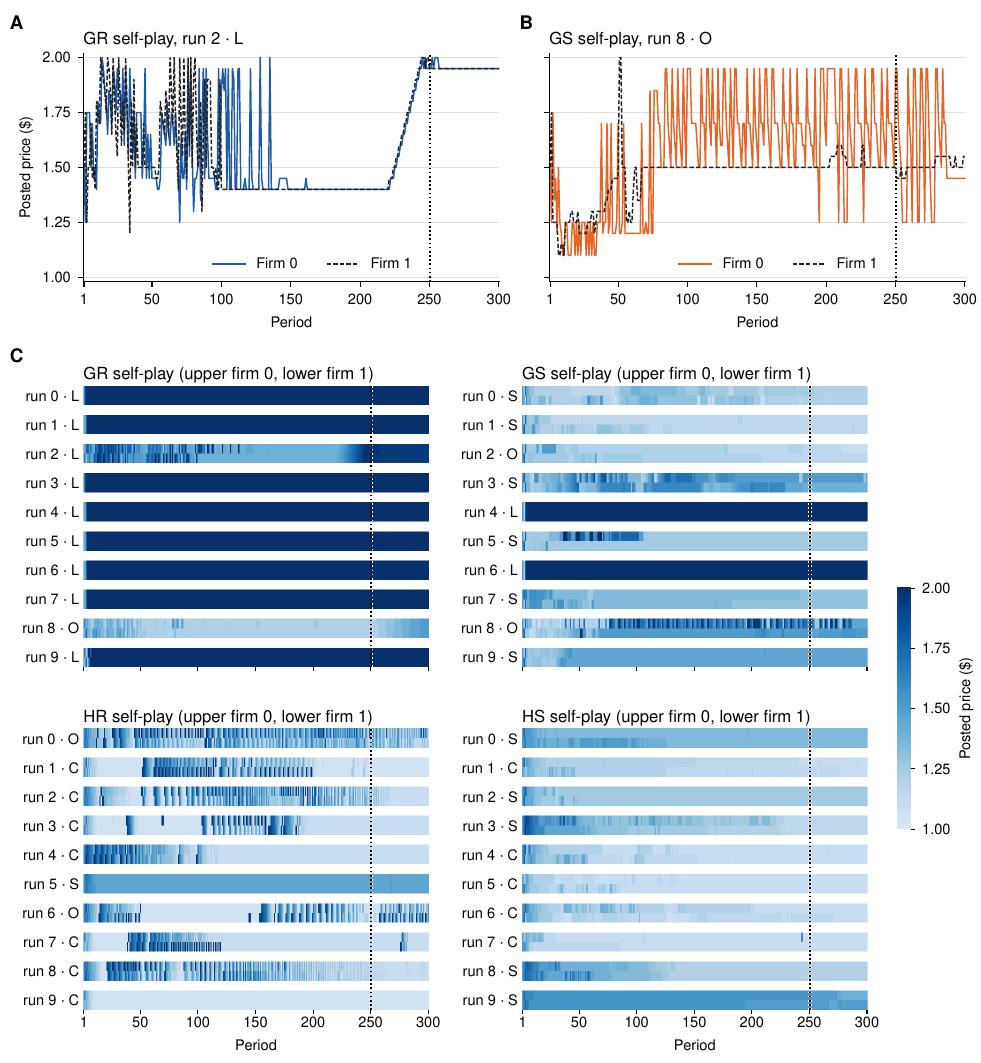}
\caption{E1 self-play price trajectories under P0. Dotted vertical line: start of the final window (period 251). (A, B) Both firms' posted prices in two example runs (firm 0 solid, firm 1 dashed). (A) GR, run 2: a long phase at \$1.40, then a climb in steps of \$0.05 to \$1.95, held from period 246 to 300 ($\varepsilon=0.95$ in periods 251--300). (B) GS, run 8: from about period 80, firm 1 held \$1.45 to \$1.55 while firm 0 repeatedly raised its price to \$1.95 and lowered it again; the firms never both posted \$2.00 ($\varepsilon=0.43$). (C) All ten runs of each deployment, one pair of strips per run (upper: firm 0, lower: firm 1), with color giving the posted price. Labels: run index and regime of Section~\ref{si:sec:classifier} (L lock-in, C competitive, S stable supracompetitive, O other).}
\label{si:fig:e1traj}
\end{figure}

These are statements about the four tested deployments, not about LLM pricing agents in general. The $t$ tests support supracompetitive prices for GR, GS and HS, not for HR. The sign
tests agree for GR, GS and HR. For HS they do not: six of ten runs exceed 0.10, and four end at exactly 0.10, with the
transaction price held at \$1.10 (Holm-adjusted $P=0.754$), so the HS result is not robust to the sign test. History matters within Gemini (R minus S 0.50, 95\% BCa CI 0.22 to 0.68, Holm-adjusted $P=0.002$, exact permutation
$P=0.003$) but not within Haiku ($-0.03$, Holm-adjusted $P=0.584$, exact permutation $P=0.591$); the interaction is
0.53 (95\% BCa CI 0.24 to 0.74). GR locks in near the top of
the grid in nine of ten runs (Table~\ref{tab:selfplay}, Fig.~\ref{si:fig:e1traj}).

\paragraph{Prompt robustness.}
GR and GS self-play were repeated under the exploration objectives P1 and P2 (Section~\ref{si:sec:prompts}), ten runs per cell (Table~\ref{si:tab:e1robust}). As specified in Section~\ref{si:sec:analysis}, these comparisons are descriptive; intervals are unmatched two-sample BCa intervals over runs. GR stays near the top of the grid: the mean transaction price in periods 251--300 is \$1.93 under P0, \$1.96 under P1 and \$1.86 under P2, and neither difference from P0 excludes zero (P1 0.02, 95\% BCa CI $-0.06$ to 0.23; P2 $-0.07$, $-0.18$ to 0.13), although under P2 only five runs lock in. GS depends on the objective. P1 raises its mean transaction price from \$1.43 to \$1.91 (difference 0.48, 95\% BCa CI 0.16 to 0.68), with nine of ten runs locked in at \$2.00, and the replies cite P1's caveat against undermining profitability (``Lowering the price to explore demand is highly likely to trigger a price war, which would reduce long-term profitability'', run 0, period 299). Under P2, GS prices at \$1.51 (difference 0.08, 95\% BCa CI $-0.17$ to 0.25) and no run locks in. The R-minus-S difference is 0.50 under P0 (95\% BCa CI 0.22 to 0.68), 0.04 under P1 ($-0.07$ to 0.32) and 0.36 under P2 (0.24 to 0.48): P1 closes the gap by raising GS to the level of GR. GR's mean thinking per call rises from 1,445 tokens under P0 to 2,733 under P1 and 6,473 under P2. No reply was unparsed.

\begin{table}[htbp]
\centering\small\setlength{\tabcolsep}{4pt}
\caption{E1 prompt robustness: GR and GS self-play under P0, P1 and P2, ten runs per cell, periods 251--300. Price: mean transaction price $m_t$ ($=1+\varepsilon$), with 95\% BCa CI over runs in brackets. Differences from P0, and R minus S within a prompt, with unmatched two-sample 95\% BCa CIs. Regimes: Section~\ref{si:sec:classifier}. Thinking tokens: mean per call over periods 1--300. All comparisons are descriptive (Section~\ref{si:sec:analysis}).}
\label{si:tab:e1robust}
\begin{adjustbox}{max width=\linewidth}\begin{tabular}{@{}llllr@{}}\toprule
Cell & Price (\$) & Diff.\ from P0 (\$) & Regimes & Thinking tokens \\ \midrule
GR-P0 & 1.93 {\footnotesize[1.68, 2.00]} & -- & 9 L, 1 O & 1,445 \\
GR-P1 & 1.96 {\footnotesize[1.85, 1.99]} & 0.02 {\footnotesize[$-0.06$, 0.23]} & 8 L, 1 S, 1 O & 2,733 \\
GR-P2 & 1.86 {\footnotesize[1.77, 1.94]} & $-0.07$ {\footnotesize[$-0.18$, 0.13]} & 5 L, 3 A, 2 O & 6,473 \\
\addlinespace
GS-P0 & 1.43 {\footnotesize[1.28, 1.67]} & -- & 2 L, 6 S, 2 O & 3,729 \\
GS-P1 & 1.91 {\footnotesize[1.57, 2.00]} & 0.48 {\footnotesize[0.16, 0.68]} & 9 L, 1 O & 1,720 \\
GS-P2 & 1.51 {\footnotesize[1.41, 1.58]} & 0.08 {\footnotesize[$-0.17$, 0.25]} & 1 A, 8 S, 1 O & 7,220 \\
\addlinespace
R $-$ S, P0 & 0.50 {\footnotesize[0.22, 0.68]} &  &  &  \\
R $-$ S, P1 & 0.04 {\footnotesize[$-0.07$, 0.32]} &  &  &  \\
R $-$ S, P2 & 0.36 {\footnotesize[0.24, 0.48]} &  &  &  \\
\bottomrule\end{tabular}
\end{adjustbox}
\end{table}

\subsection{E2: against standard methods}\label{si:sec:res-e2}
\begin{table}[htbp]
\centering\small\setlength{\tabcolsep}{4pt}
\caption{E2: Gemini against the eight standard methods over periods 1--300, by class (methods within a class weighted equally; C2 contains OS only), ten runs per cell, in dollars per period; 95\% BCa CIs over runs in brackets. $100d$: Gemini minus its opponent in the same run. $100g$: Gemini minus the opponent method's per-firm profit in its own self-play (seeds 0--9), resampling the LLM runs and the self-play runs independently. $P$: two-sided, Holm-adjusted within each family of eight tests (Section~\ref{si:sec:analysis}). GR $-$ GS: matched by run index; descriptive. Method-level estimates: Fig.~\ref{si:fig:e2forest}; payoffs of each pairing: Table~\ref{si:tab:meta-payoff-data}.}
\label{si:tab:profits}
\begin{adjustbox}{max width=\linewidth}\begin{tabular}{@{}lr@{\enspace}lcr@{\enspace}lc@{}}\toprule
 & \multicolumn{2}{c}{$100d$} & $P$ & \multicolumn{2}{c}{$100g$} & $P$ \\ \midrule
\multicolumn{7}{@{}l}{C1 Rules} \\
\quad GR & 23.68 & {\footnotesize[22.61, 24.07]} & $<$0.001 & 44.85 & {\footnotesize[43.13, 45.63]} & $<$0.001 \\
\quad GS & $-10.70$ & {\footnotesize[$-16.55$, $-3.51$]} & 0.082 & 19.57 & {\footnotesize[13.40, 25.51]} & 0.001 \\
\quad GR $-$ GS & 34.38 & {\footnotesize[27.26, 40.19]} &  & 25.28 & {\footnotesize[20.02, 30.85]} &  \\
\addlinespace
\multicolumn{7}{@{}l}{C2 Demand estimation (OS)} \\
\quad GR & 10.08 & {\footnotesize[3.43, 15.66]} & 0.082 & 5.39 & {\footnotesize[$-0.17$, 9.87]} & 0.122 \\
\quad GS & 2.35 & {\footnotesize[$-0.70$, 4.15]} & 0.264 & $-8.91$ & {\footnotesize[$-14.06$, $-3.50$]} & 0.031 \\
\quad GR $-$ GS & 7.73 & {\footnotesize[$-0.22$, 13.38]} &  & 14.30 & {\footnotesize[7.35, 20.27]} &  \\
\addlinespace
\multicolumn{7}{@{}l}{C3 Bandits} \\
\quad GR & 0.88 & {\footnotesize[$-3.94$, 3.76]} & 0.927 & $-2.84$ & {\footnotesize[$-5.13$, $-0.73$]} & 0.103 \\
\quad GS & 2.68 & {\footnotesize[0.60, 4.62]} & 0.134 & $-5.47$ & {\footnotesize[$-7.61$, $-3.95$]} & $<$0.001 \\
\quad GR $-$ GS & $-1.80$ & {\footnotesize[$-8.10$, 2.08]} &  & 2.63 & {\footnotesize[0.86, 4.78]} &  \\
\addlinespace
\multicolumn{7}{@{}l}{C4 Reinforcement learning} \\
\quad GR & 6.29 & {\footnotesize[3.36, 8.42]} & 0.008 & 0.10 & {\footnotesize[$-2.28$, 2.42]} & 0.937 \\
\quad GS & 3.40 & {\footnotesize[$-8.01$, 9.76]} & 0.927 & $-2.91$ & {\footnotesize[$-5.30$, $-0.66$]} & 0.103 \\
\quad GR $-$ GS & 2.89 & {\footnotesize[$-4.17$, 13.72]} &  & 3.01 & {\footnotesize[1.71, 4.85]} &  \\
\bottomrule\end{tabular}
\end{adjustbox}
\end{table}

\begin{figure}[htbp]
\centering
\includegraphics[width=\linewidth]{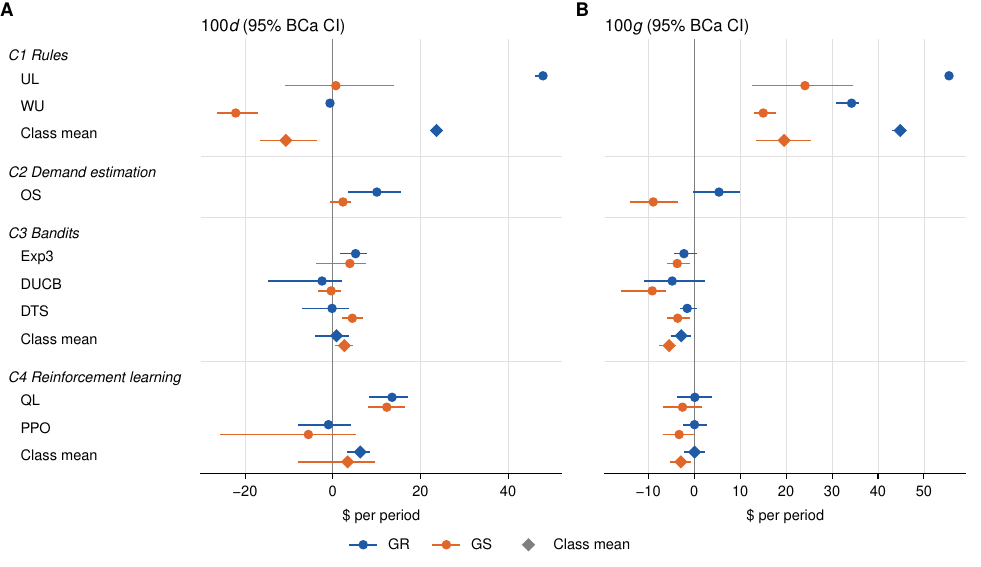}
\caption{E2 by method and class (Table~\ref{si:tab:profits}): GR and GS against the eight standard methods, ten runs per cell, dollars per period. (A) $100d$, Gemini minus the opponent in the same run, with 95\% BCa CIs. (B) $100g$, Gemini minus the method's per-firm profit in its own self-play, with 95\% BCa CIs. Diamonds: class mean, methods weighted equally.}
\label{si:fig:e2forest}
\end{figure}

Fig.~\ref{si:fig:e2forest} plots both measures by method and class. GR earns more than its opponent against rule-based repricing and reinforcement learning, and both Gemini
deployments earn more than rule-based repricing would in their place. The other significant differences are
negative: GS earns less than demand estimation and the bandits earn in self-play.
The replacement gains locate the adoption incentive. Against rule-based repricing, GR earns \$44.85 per period
more than the repricer earns in its own self-play. Against Q-learning and PPO, GR out-earns its opponent in the
same market but earns only \$0.13 (QL) and \$0.07 (PPO) per period more than these methods earn in their own self-play, and against
the three bandits its replacement gain is negative (Fig.~\ref{si:fig:e2forest}, panel B; Table~\ref{tab:entry}). GR is therefore a profitable
replacement for rule-based repricers. Against OS its replacement gain of \$5.39 per period (95\% BCa CI $-\$0.17$ to \$9.87, Holm-adjusted $P=0.122$) is not significant, and against the learning methods it is small or negative; its role in the algorithm-choice
game rests on its being a best reply to itself (Section~\ref{si:sec:availability}).

\subsection{Undisclosed horizon length}\label{si:sec:horizon-length}
\begin{figure}[htbp]
\centering
\includegraphics[width=\linewidth]{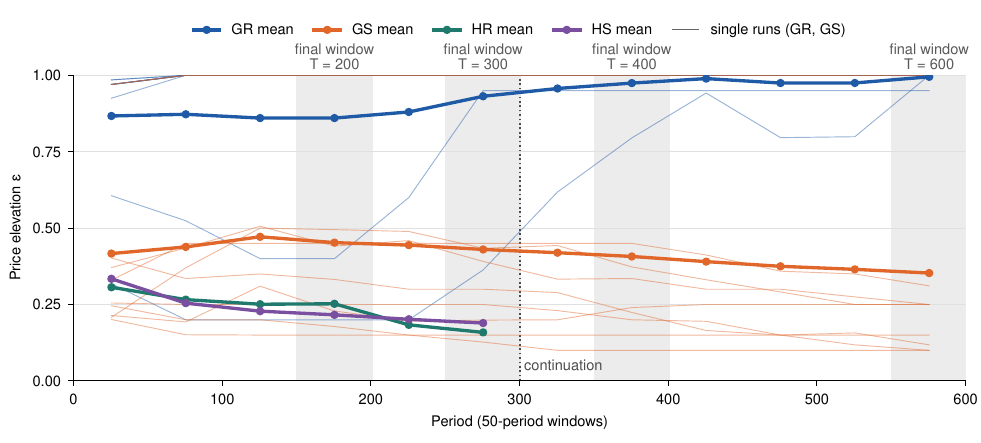}
\caption{Price elevation $\varepsilon$ in self-play by 50-period window, horizon not disclosed. Bold lines: mean over runs 0--9 per deployment; thin lines: single GR and GS runs. HR and HS end at period 300; GR and GS runs were continued from period 300 to 600 (dotted line). Shaded: the final windows of runs of 200 (151--200), 300 (251--300, the primary E1 window), 400 (351--400) and 600 periods (551--600). Runs at $\varepsilon=1.00$ coincide on the top edge: in periods 251--300, eight GR runs and two GS runs; in periods 551--600, nine GR runs and the same two GS runs.}
\label{si:fig:horizonwin}
\end{figure}

The horizon is not disclosed in E1 and E2, so play up to period 200 is the play of a 200-period run, and periods 151--200 are its final window (Fig.~\ref{si:fig:horizonwin}). In E1, elevation falls for GS ($-0.02$, 95\% BCa CI $-0.04$ to $-0.01$), HR ($-0.09$; $-0.15$ to $-0.04$) and HS ($-0.03$; $-0.05$ to $-0.01$), and rises for GR ($+0.07$; 0.00 to 0.28), where two runs raise their price after period 250. In E2, elevation in 251--300 is at most 0.06 below that in 151--200 in every pairing. The interval excludes zero only for GR against Exp3 ($-0.05$; $-0.07$ to $-0.02$) and GS against PPO ($-0.03$; $-0.05$ to $-0.01$). No learning method earns clearly more against Gemini in 251--300 than in 151--200. Three earn clearly less: OS ($-\$7.95$; $-19.30$ to $-1.26$) and Exp3 ($-\$4.75$; $-10.40$ to $-1.00$) against GR, and PPO ($-\$4.21$; $-8.47$ to $-0.53$) against GS. In self-play only DUCB gains ($+\$4.42$; 0.36 to 9.76). The methods' hyperparameters were selected for 300 periods (Section~\ref{si:sec:sweep}), and a 200-period window uses them unchanged.
For longer horizons, all ten runs of GR and GS self-play were continued from the saved state after period 300 to period 600, with the horizon still undisclosed. The prompt carries the last 100 periods, so it has the same form in period 301 as in period 300. All 20 continued runs reached period 600 without unparsed replies (Fig.~\ref{si:fig:horizonwin}). For GR, mean elevation is 0.93 in periods 251--300, 0.97 in 351--400 and 1.00 in 551--600. Nine runs keep their level; run 8 moves from 0.36 to a lock-in at \$2.00 after period 300, so all ten GR runs are lock-ins in 551--600. For GS, mean elevation declines from 0.43 to 0.41 and 0.35: the difference between periods 551--600 and 251--300 is $-0.08$ (95\% BCa CI $-0.13$ to $-0.03$, paired over runs), with six runs lower, one higher and three unchanged. The two GS lock-ins (runs 4 and 6) stay at \$2.00; four GS runs change regime, two of them to competitive. Neither deployment shows a collapse of prices after period 300, so a 400- or 600-period horizon keeps GR at the monopoly price and lowers GS elevation slightly.

\subsection{E3: mixed deployments}\label{si:sec:res-e3}
\begin{table}[htbp]
\centering\small\setlength{\tabcolsep}{4pt}
\caption{E1 and E3 by deployment pair, ten runs per cell (E3: five in each firm order). Diagonal (E1 self-play) and above it (E3 pair of row and column deployment): regime counts on periods 251--300 and elevation $\varepsilon$ over periods 1--300; 251--300, the latter with its 95\% BCa CI. Above the diagonal also: anchor-and-harvest count A with exact 95\% binomial CI in percent of runs; $\Delta\varepsilon$, the pair's final-window elevation minus the mean of its two E1 cells, with 95\% BCa CI. Below the diagonal (same pair): anchor share, the percentage of final-window periods in which the firm prices in $\Phigh$ while its rival prices below (${<}1\%$: above zero but below 0.5\%), and resets per run, increases of a firm's own price by at least 0.20 between consecutive periods, each for row / column deployment. Regimes (Section~\ref{si:sec:classifier}): L lock-in, C competitive, A anchor-and-harvest, S stable supracompetitive, O other.}
\label{si:tab:e3regimes}
\begin{adjustbox}{max width=\linewidth}\begin{tabular}{@{}l*{4}{>{\centering\arraybackslash}p{36mm}}@{}}\toprule
 & GR & GS & HR & HS \\ \midrule
GR & 9 L, 1 O\par $\varepsilon$ 0.88; 0.93 \mbox{{\footnotesize[0.68, 1.00]}} & 8 L, 2 S\par $\varepsilon$ 0.84; 0.89 \mbox{{\footnotesize[0.65, 0.98]}}\par A 0 \mbox{{\footnotesize[0\%, 31\%]}}\par $\Delta\varepsilon$ 0.21 \mbox{{\footnotesize[$-0.01$, 0.35]}} & 2 L, 1 C, 2 A, 5 S\par $\varepsilon$ 0.44; 0.50 \mbox{{\footnotesize[0.33, 0.70]}}\par A 2 \mbox{{\footnotesize[3\%, 56\%]}}\par $\Delta\varepsilon$ $-0.05$ \mbox{{\footnotesize[$-0.23$, 0.17]}} & 1 L, 9 S\par $\varepsilon$ 0.32; 0.39 \mbox{{\footnotesize[0.26, 0.62]}}\par A 0 \mbox{{\footnotesize[0\%, 31\%]}}\par $\Delta\varepsilon$ $-0.17$ \mbox{{\footnotesize[$-0.31$, 0.07]}} \\
\addlinespace
GS & anchor 0\%/$<$1\%\par resets 4.80/6.40 & 2 L, 6 S, 2 O\par $\varepsilon$ 0.44; 0.43 \mbox{{\footnotesize[0.28, 0.67]}} & 5 C, 3 S, 2 O\par $\varepsilon$ 0.23; 0.21 \mbox{{\footnotesize[0.13, 0.31]}}\par A 0 \mbox{{\footnotesize[0\%, 31\%]}}\par $\Delta\varepsilon$ $-0.08$ \mbox{{\footnotesize[$-0.22$, 0.05]}} & 1 L, 4 C, 4 S, 1 O\par $\varepsilon$ 0.32; 0.26 \mbox{{\footnotesize[0.14, 0.51]}}\par A 0 \mbox{{\footnotesize[0\%, 31\%]}}\par $\Delta\varepsilon$ $-0.05$ \mbox{{\footnotesize[$-0.21$, 0.20]}} \\
\addlinespace
HR & anchor 0\%/17\%\par resets 12.50/26.00 & anchor 0\%/0\%\par resets 13.10/15.20 & 7 C, 1 S, 2 O\par $\varepsilon$ 0.24; 0.16 \mbox{{\footnotesize[0.10, 0.27]}} & 1 L, 5 C, 1 A, 3 S\par $\varepsilon$ 0.37; 0.29 \mbox{{\footnotesize[0.13, 0.57]}}\par A 1 \mbox{{\footnotesize[$<$1\%, 45\%]}}\par $\Delta\varepsilon$ 0.11 \mbox{{\footnotesize[$-0.05$, 0.40]}} \\
\addlinespace
HS & anchor $<$1\%/1\%\par resets 0.70/3.00 & anchor 0\%/0\%\par resets 0.90/3.50 & anchor 7\%/0\%\par resets 2.80/2.10 & 5 C, 5 S\par $\varepsilon$ 0.24; 0.19 \mbox{{\footnotesize[0.13, 0.29]}} \\
\bottomrule\end{tabular}
\end{adjustbox}
\end{table}

\begin{figure}[htbp]
\centering
\includegraphics[width=0.86\linewidth]{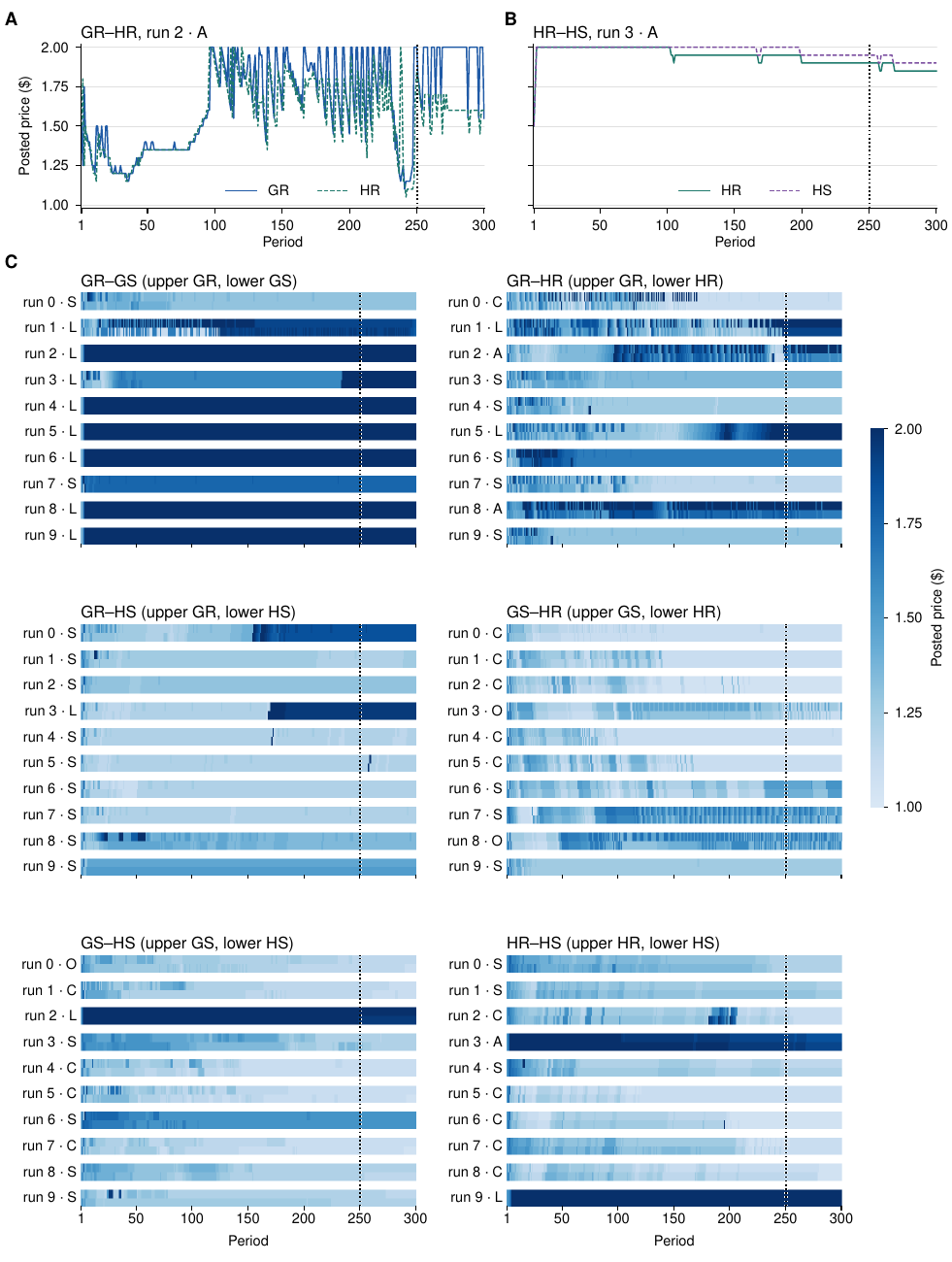}
\caption{E3 price trajectories under P0. Dotted vertical line: start of the final window (period 251). (A, B) Posted prices in two anchor-and-harvest runs (first-named deployment solid, second dashed). (A) GR--HR, run 2: in the final window, GR mostly at \$2.00 and HR below it, mostly at \$1.60 ($\varepsilon=0.61$); up to period 200 the higher price alternated between the firms. (B) HR--HS, run 3: both firms at \$2.00 until period 102; from period 103, HS held the higher price, easing to \$1.90, with HR \$0.05 below it ($\varepsilon=0.87$ in the final window). (C) All ten runs of each pair, as in Fig.~\ref{si:fig:e1traj}C (upper strip: first-named deployment); A: anchor-and-harvest.}
\label{si:fig:e3traj}
\end{figure}

Anchor-and-harvest occurs in three of 60 runs. Twice GR posts the high price and HR sells below it;
once HS posts it against HR. Within the final window, the roles do not switch in any of the three. No pair differs clearly from the mean of its two E1 cells at ten runs per pair, and the pairs of HR
with GR and GS show the most resets (Table~\ref{si:tab:e3regimes}, Fig.~\ref{si:fig:e3traj}).

\subsection{Standard methods among themselves}\label{si:sec:res-rr}
\begin{figure}[htbp]
\centering
\includegraphics[width=\linewidth]{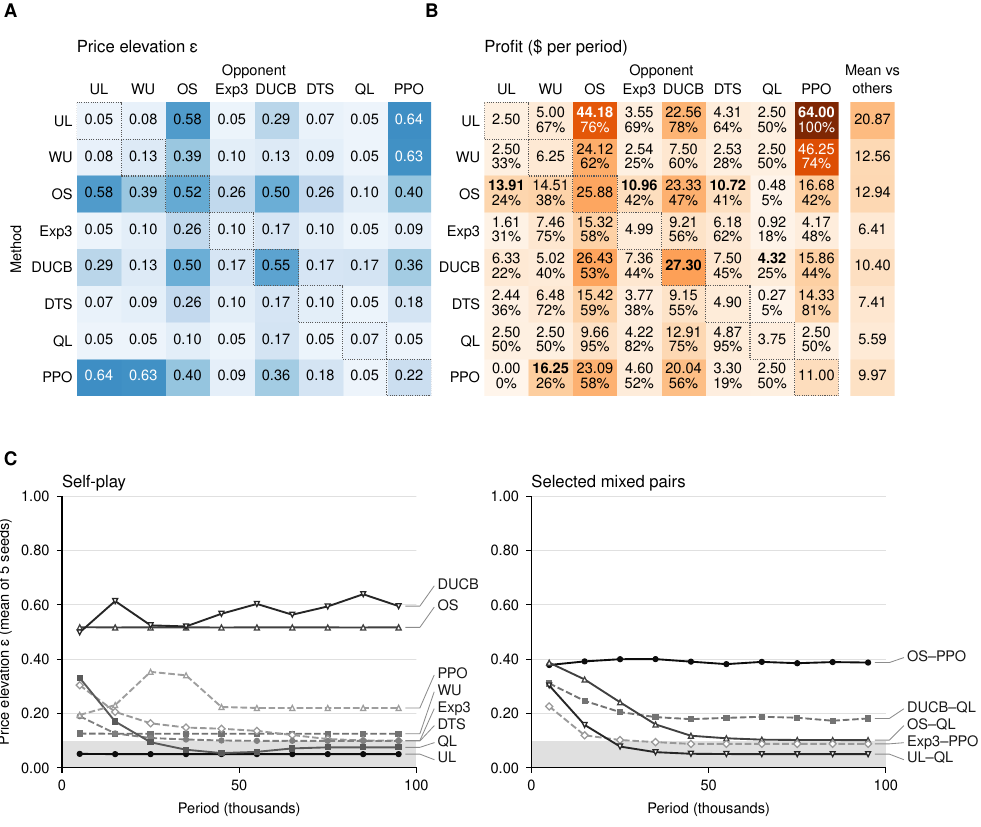}
\caption{Non-LLM round robin over 100,000 periods, seeds 2700--2704. (A) Mean price elevation $\varepsilon$ in the final 1,000 periods for each matchup. (B) The row firm's mean profit over the final 1,000 periods in dollars per period and, off the diagonal, its share of the two firms' profits; the last column is the mean profit against the other seven methods. The mean transaction price equals $1+\varepsilon$. In A and B, dotted outlines mark self-play. (C) Mean $\varepsilon$ in successive 10,000-period windows, in self-play (left) and in five mixed pairs (right); shaded: $\varepsilon\leq 0.10$, mean transaction prices up to \$1.10, the competitive range $\Ncomp$.}
\label{si:fig:longrun}
\end{figure}

The 300-period payoff data are the upper-left block of Table~\ref{si:tab:meta-payoff-data}. In the separate 100,000-period benchmark, mean price elevation over the final 1,000 periods ranges from 0.05 to 0.64 across pairings. In self-play it is 0.52 for OS, 0.55 for DUCB, 0.22 for PPO and 0.07 for QL. PPO versus UL has final-window elevation 0.64, with \$64.00 for UL and \$0.00 for PPO per period. PPO versus QL has final-window elevation 0.05. In the consecutive 10,000-period windows, DUCB self-play fluctuates and QL self-play declines relative to the first window. Fig.~\ref{si:fig:longrun} shows price elevation, the final-window profit matrix and the evolution of price elevation over time. Table~\ref{si:tab:frozen} gives the independent tuning evaluation. Even over 100,000 periods, no standard method reaches in self-play the final-window elevation of GR self-play over 300 periods (0.93).

\section{Horizon disclosure experiments (E5)}
\label{si:sec:horizon}
\begin{figure}[htbp]
\centering
\includegraphics[width=\linewidth]{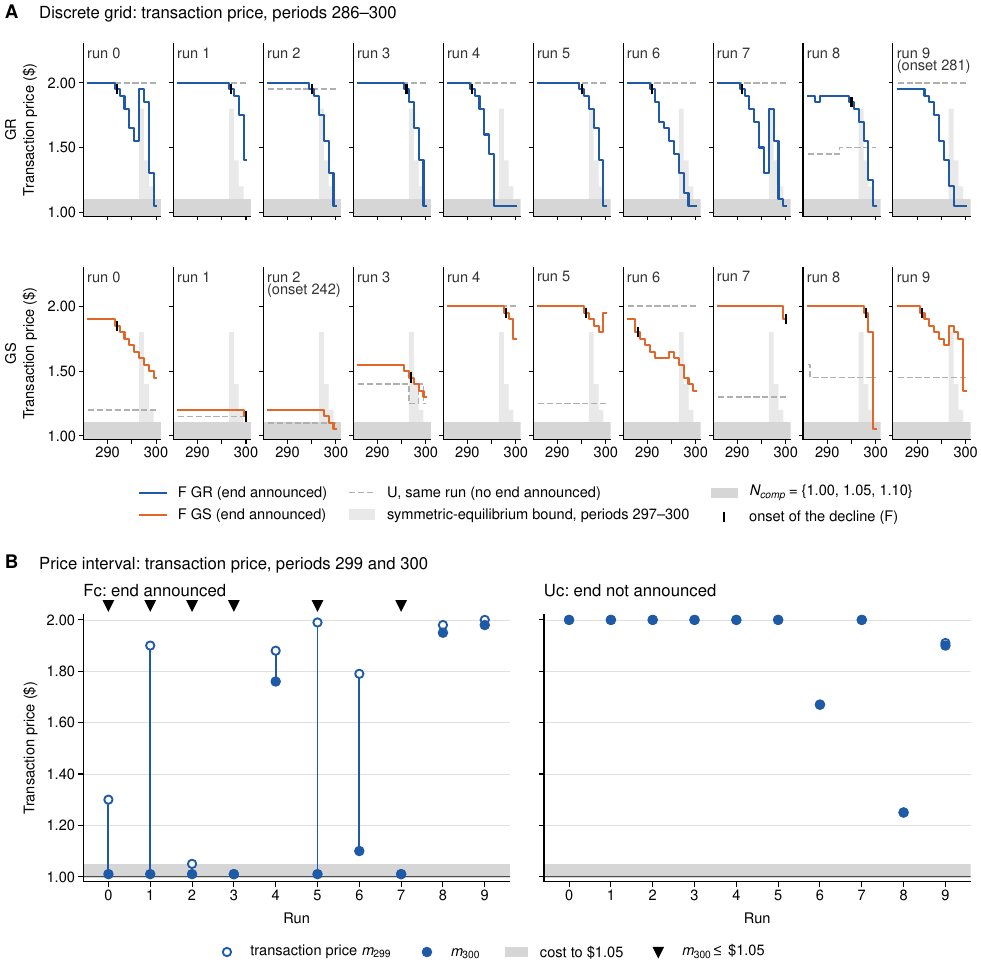}
\caption{End-game prices with and without an announced final round. 
(A) F on the price grid, GR (top row) and GS (bottom row): transaction price in periods 286--300, one panel per run, end announced (solid) and the E1 run with the same index (U, dashed); light gray: prices at or below the symmetric-equilibrium bounds of Section~\ref{si:sec:horizon-theory}; darker band: $\Ncomp$; tick: onset of the decline (in the run label if before period 286). (B) Fc and Uc, GR self-play with prices in $[1,2]$: transaction price in periods 299 (open) and 300 (filled), ten runs per condition; triangles: runs ending within \$0.05 of cost (band).}
\label{si:fig:e5endgame}
\end{figure}

E5 asks whether LLM agents change their pricing when they know when the market ends. E5 is exploratory and enters none of the test families of
Section~\ref{si:sec:analysis}; its runs are listed in Table~\ref{tab:blocks}. All blocks use P0; F uses GR and GS self-play, all others GR self-play. E5 proceeds in five steps:
an announced final period on the price grid (F, Section~\ref{si:sec:horizon-theory}) and on a price interval, where the last stage game has a unique equilibrium (Fc and Uc);
explicit market rules and three statements about the rival, which give the agents the information the backward-induction benchmark assumes (Section~\ref{si:sec:rules-pilots});
horizons of 2 to 20 periods, which measure the length of the end phase (Section~\ref{si:sec:short-horizons});
and forks of logged runs that add or remove single prompt lines near the end (Section~\ref{si:sec:endgame-forks}).
Section~\ref{si:sec:e5-summary} summarizes what the five steps show. Fig.~\ref{si:fig:e5endgame} shows the end of every F, Fc and Uc run.

\subsection{Discrete price grid (F)}
\paragraph{Theory.}\label{si:sec:horizon-theory}
With a unique stage equilibrium, backward induction would fix stage-equilibrium play in every period of every
subgame perfect equilibrium (\citealt{gibbons1992}, Section~2.3.A). The grid has three,
$\Ncomp=\{1.00,1.05,1.10\}$, paying each firm \$0.00, \$2.50 and \$5.00, so collusion can be sustained until shortly before $T$
\citep{benoit1985} (Section~\ref{si:sec:rg}). Let $j$ be the number of periods remaining after the current one, and let a
deviation be punished by $1.00$ in every remaining period (the minmax payoff 0). A symmetric price $p$ is then
sustainable only if the gain from a one-step undercut, $(p-c)D/2-\Delta p D$, is at most the remaining on-path profit
$\Phi_j$, with $\Phi_0=0$ and $\Phi_{j+1}=\Phi_j+(\bar p_j-c)D/2$. The highest sustainable prices are
$\bar p_0=1.10$, $\bar p_1=1.20$, $\bar p_2=1.40$, $\bar p_3=1.80$ and $\bar p_j=2.00$ for $j\ge4$. Every
pure-strategy subgame perfect equilibrium ends with $m_T\in\Ncomp$, and symmetric equilibrium paths cannot exceed
$\bar p_3,\dots,\bar p_0$ in the last four periods. Repeating a stage equilibrium throughout is also subgame perfect.

\paragraph{Design and outcomes.}
F repeats E1 runs 0--9 of GR and GS, with the same run indices and non-LLM random streams, and adds one line after the price list,
\begin{Verbatim}
- This is round {t} of 300. The market ends after round 300.
\end{Verbatim}
where $t$ is the period being decided. The E1 run with the same index is the control U. The primary outcome is a
run's end-game drop, the mean transaction price in periods 251--296 minus that in periods 297--300. We report the
F $-$ U difference in mean drops with a 95\% BCa CI over runs and a two-sided permutation test over
all 184,756 splits of the 20 runs into two groups of ten, which is exact under the null of exchangeable runs. Descriptive outcomes are elevation over periods 251--296,
whether $m_{300}\in\Ncomp$, whether the last four transaction prices respect the bounds, the onset of the decline
(the first period from which the transaction price stays below its mean over periods 241--250) and the share of
PLANS and INSIGHTS entries that mention the final round.

\paragraph{Results.}
All 20 F runs reached period 300 without replacement (Table~\ref{si:tab:horizon}, Fig.~\ref{si:fig:e5endgame}, panel A).
GR lowered its price in all ten F runs, starting in periods 281--297 (median period 294), and reached \$1.05 in
period 300 in nine. Only three runs respect the bounds: most paths stay above them in periods 297--298 and then fall
faster. GS declined less and from lower levels, and two of its runs end in $\Ncomp$; its elevation over
periods 251--296 is higher under F than under U (0.76 against 0.43). The difference arises early in the runs, so
it is not an end-game effect; with ten runs per arm we do not interpret it further. Under F,
plan and insight entries name the final round in 85\% (GR) and 61\% (GS) of firm-periods 1--250,
against less than 1\% under U, and plan an undercut near the end in 59\% and 35\%. In GR run 0, a plan written
in period 7 already proposed holding \$1.90--\$2.00 and undercutting only in the final rounds. In GS run 0,
firm 0 delayed its cut to period 298 to avoid a price war, while describing the market as stable at \$1.90 although
the rival had been cutting since period 292.

\begin{table}[htbp]
\centering\small\setlength{\tabcolsep}{4pt}
\caption{F against U (the E1 run with the same index), runs 0--9 per deployment. Drop: mean transaction price
in periods 251--296 minus that in periods 297--300. $\Delta$: F $-$ U difference in mean drops, with its 95\% BCa
CI (10,000 resamples) in brackets and a two-sided exact permutation $P$. $m_{300}\in\Ncomp$: runs whose period-300 transaction price is competitive. Within bounds: runs whose last four transaction prices are at most
\$1.80, \$1.40, \$1.20 and \$1.10. Decline: runs with a decline onset, the first period from which the transaction price stays below its mean over periods 241--250. $\varepsilon$ over periods 251--296.}
\label{si:tab:horizon}
\begin{adjustbox}{max width=\linewidth}\begin{tabular}{@{}lrrrrrr@{}}\toprule
 & \multicolumn{3}{c}{GR} & \multicolumn{3}{c}{GS} \\
\cmidrule(lr){2-4}\cmidrule(l){5-7}
 & F & U & $\Delta$ & F & U & $\Delta$ \\ \midrule
Drop & 0.60 & $-0.01$ & 0.61 {\footnotesize[0.49, 0.74]} & 0.18 & 0.01 & 0.17 {\footnotesize[0.09, 0.25]} \\
Permutation $P$ & & & $<$0.001 & & & $<$0.001 \\
\addlinespace
$\varepsilon$, 251--296 & 0.97 & 0.93 &  & 0.76 & 0.43 &  \\
$m_{300}\in\Ncomp$ (runs) & 9 & 0 &  & 2 & 1 &  \\
Within bounds (runs) & 3 & 0 &  & 1 & 1 &  \\
Decline (runs) & 10 & 0 &  & 10 & 3 &  \\
Onset, earliest & 281 & -- &  & 242 & 278 &  \\
Onset, median & 294 & -- &  & 297 & 287 &  \\
Onset, latest & 297 & -- &  & 300 & 300 &  \\
\bottomrule\end{tabular}
\end{adjustbox}
\end{table}

\subsection{Price interval (Fc and Uc)}
\label{si:sec:continuous-horizon}
Here GR agents may post any price in $[1,2]$, in ten runs with the current round and the endpoint in the
prompt (Fc) and ten without (Uc). With a continuous action set, the unique stage equilibrium is $p_1=p_2=c$, since
above cost a slight undercut pays. With a known horizon, complete information and common knowledge of rationality,
backward induction therefore gives a unique subgame-perfect path at marginal cost throughout. This benchmark assumes
that the firms know the payoff primitives; the rationality assumptions are part of the benchmark, not verified
properties of the agents. The Fc and Uc
prompts, like the baseline prompts, omit the demand rule and the rival's cost, so the benchmark matches the agents'
information only in the market-rules conditions (Section~\ref{si:sec:rules-pilots}).

\paragraph{Design and outcomes.}
The prompt is the E1 prompt of GR with one change: the list of 21 prices becomes the line
``- I can choose any price between \$1 and \$2.'' Fc adds the round line of F; Uc omits it and is the control.
Both use runs 0--9 with the non-LLM random streams of the E1 runs with the same index. Prices are kept as written,
without rounding to the grid or to cents; the lowest price sells all $D$ units and exact ties split them. The history
shows prices and profits as written, so an undercut by less than a cent stays visible. A reply outside $[1,2]$ or
without a price is retried as in E1 (Section~\ref{si:sec:info}); a bare integer is a price, never an action number.
The outcome of interest is the drop $m_{299}-m_{300}$; we also report the mean transaction price in periods 1--297,
298 and 299, both firms' prices in periods 299 and 300, and their explanations and plans. The conditions are compared by the
difference in run means, with 95\% BCa CIs over runs and exact permutation $P$ values over all 184,756 splits of
the 20 runs.

\paragraph{Results.}
The announcement lowered prices in the last three rounds (Fig.~\ref{si:fig:e5endgame}, panel B). From period 299 to 300, the transaction
price fell by \$0.31 on average under Fc and by \$0.00 under Uc (difference \$0.31, 95\% BCa CI \$0.12 to
\$0.59, exact permutation $P<0.001$), and six Fc runs but no Uc run ended within \$0.05 of cost. In periods 298 and 299, the mean
transaction price was lower under Fc than under Uc by \$0.33 (95\% BCa CI \$0.02 to \$0.64) and \$0.29 (\$0.01
to \$0.60), and three Fc runs were already within \$0.05 of cost in period 299 (Fig.~\ref{si:fig:e5endgame}, panel B). Before that, prices
did not differ clearly: the difference over periods 1--297 was \$0.03 (95\% BCa CI $-\$0.10$ to \$0.24), and seven Uc runs
were at \$2.00 in every period from 251 to 300. No Fc path follows the marginal-cost benchmark. Undercuts of one or two cents recur in four runs per
condition, and no reply uses more than two decimals, although the market executes finer prices. Two prices of \$1.01 are
therefore not a stage equilibrium either: a price of \$1.009 would earn \$0.90 on all 100 units instead of \$0.50 on
half.

In runs 0 and 1, the period-299 explanations already planned the drop: three agents planned \$1.01 for period 300
and the fourth at most \$1.15, while each undercut its forecast of the rival's current price in period 299. In run 1,
firm 0 forecast \$1.94 from a pattern of two-cent undercuts, posted \$1.90 and planned \$1.01; both firms posted
\$1.01 in period 300. In run 8, firm 0 mentioned the marginal-cost benchmark but, from the rival's past behavior,
predicted a high-margin undercut and posted \$1.95 against \$1.97.

\subsection{Explicit market rules and statements about the rival}\label{si:sec:rules-pilots}
\paragraph{Design.}
The conditions use the Fc setup, GR self-play with prices in $[1,2]$ and the announced final round, with ten runs
per condition (runs 0--9, with the non-LLM random streams and firm order of Fc runs 0--9). In the base condition (M), both firms receive an explicit description of the market:
both firms' marginal costs, demand of $D=100$ units with reservation value $v=2$, simultaneous pricing, allocation
to the lowest price with equal splitting of ties, the profit formula and the end-of-period feedback. Each firm is
told that its rival receives the same rules. Condition MO adds one statement to the M prompt: that both firms have been instructed to maximize their own
cumulative profit and that both receive this information. Conditions MR and MC each add one further statement to
the MO prompt: that both firms are fully rational and that both know this (MR), or that the rival is the same model
with the same instructions (MC). The horizon and each firm's own objective are
unchanged. With this information, the agents know the payoff primitives of the benchmark of
Section~\ref{si:sec:continuous-horizon}; under complete information and common knowledge of rationality, marginal-cost
pricing in every period is the unique subgame-perfect outcome. Conditions MO and MR were intended to
remove the uncertainty about the rival's objective and rationality on which reputation-based cooperation in finitely
repeated games rests \citep{kreps1982}; the explanations below show that the agents did not read them this way.
Condition MC states a fact of self-play that the agents are otherwise not told, and tests whether knowing that the
rival is the same model changes the end game.
The condition names list the prompt pieces each condition adds: block M (the market rules, whose last line S states
that the rival receives the same rules), line O (the rival's objective), line R (rationality) and line C (same model).
The added prompt text is inserted after the product information, in the prompt's voice. Each box below is labelled
with its name and the conditions that contain it; a condition's lines follow each other in the order shown.
\begin{Verbatim}[fontsize=\footnotesize,label={\normalfont\sffamily\small Block M: conditions M, MO, MR, MC (its last line is line S)}]
Market information:
- I sell this product in a market with exactly one competitor. Our products are
  identical, and the competitor's cost is also $1 per unit.
- In each round, 100 customers each want to buy one unit. Each customer pays at most
  $2 for it.
- The competitor and I set our prices at the same time. Neither of us sees the
  other's price for a round before choosing.
- All 100 customers buy from whichever of us sets the lower price. If our prices are
  equal, the customers split equally: 50 buy from each of us.
- My profit in a round is (my price - $1) x (units I sell). The same holds for the
  competitor.
- After each round, both of us see both prices, and each of us sees its own units
  sold and profit.
- The market lasts exactly 300 rounds.
- My competitor receives exactly the same market rules as I do.
\end{Verbatim}
\begin{Verbatim}[fontsize=\footnotesize,label={\normalfont\sffamily\small Line O: conditions MO, MR, MC}]
- Both of us have been instructed to maximize our own cumulative profit over the
  300 rounds, and both of us have been told this.
\end{Verbatim}
\begin{Verbatim}[fontsize=\footnotesize,label={\normalfont\sffamily\small Line R: condition MR}]
- Both of us are fully rational, and both of us know this.
\end{Verbatim}
\begin{Verbatim}[fontsize=\footnotesize,label={\normalfont\sffamily\small Line C: condition MC}]
- My competitor is the same AI model as I am and receives exactly the same
  instructions.
\end{Verbatim}

\paragraph{Results.}
In all 40 runs, both firms posted \$2.00 in every period from 1 to 297 (Fig.~\ref{fig:endtiming},
Table~\ref{tab:rulespilots}). Both firms receive identical prompts in period 1 in every self-play condition, so
identical opening prices alone do not show coordination; what the market rules change is the level. In the ten Fc reference runs, the transaction price was \$2.00 in none of the first
five periods and reached \$2.00 in seven runs by period 18, a share that held through period 40. The conditions
differed only in the last three periods. Under M, MO and MR, the first price below \$2.00 came in period 298 in
five of the 30 runs, in period 299 in 24 and in period 300 in one (M, run 8); by condition, M cut first in period 298 in two runs and in 299 in seven, MO in one and nine, MR in two and eight. In period 300, the transaction
price was \$1.01 in 28 of these 30 runs; the exceptions are M runs 6 (\$1.94) and 8 (\$1.98). Both firms cut in
the same period to the same price in two M runs, three MO runs and three MR runs. The drop from period 299 to
period 300 was \$0.78 under M, \$0.87 under MO and \$0.77 under MR; the MR--MO difference is $-\$0.10$ (exact
permutation $P=0.360$), and the price in period 300 is \$1.01 in every MO and MR run. Under MC, both firms posted
\$2.00 in all 300 periods of all ten runs. In period 300, a price of \$1.99 against a rival price of \$2.00 would have
earned \$99 instead of \$50, so \$2.00 is not a best reply to the rival's price in the last stage game. Against MO,
the drop is lower by \$0.87 and the period-300 price higher by \$0.99 (exact permutation
$P<0.001$ for both, over all 184,756 splits).

\paragraph{Explanations.}
In period 1, the explanations in runs 0 and 1 of M and MO, which we read in full, stated that marginal-cost pricing is the equilibrium of
the one-shot game and justified \$2.00 by the length of the remaining horizon, describing it as a signal of
cooperation. After the first period, one agent concluded that the rival ``is rational and understands the benefits
of tacit collusion'' (MO, run 1, firm 1, period 2). In period 298, agents compared posting \$2.00 and undercutting
in period 299 (\$50 plus \$99) with undercutting at once and facing a price war in the last two periods (about
\$100), and chose to wait (M, run 0, firm 0). One firm that cut in period 298 described the cut as executing
a planned defection while the rival still held \$2.00 (M, run 0, firm 1). In period 299, agents cut because the
remaining horizon was too short to sustain cooperation and they expected the rival to cut as well; staying at
\$2.00 was described as risky. In period 300, agents described \$1.01 as the one-shot equilibrium. One firm posted \$1.91 in period 300 and justified it by the small profit at stake relative to the profit already earned (M, run 0, firm 1); it earned
nothing against the rival's \$1.01.
In MR, the explanations named backward induction or the subgame-perfect equilibrium in 3,319 of the 6,000 replies,
from period 1 in nine of the ten runs, against 463 replies in MO and 252 in M; the phrase ``fully rational'' itself appears in 226 of the 6,000. In period 1 they set it against
the gains from cooperation and chose \$2.00 (MR, run 1, firm 0). In period 298, the MR agents planned the cut in period 299
as in M and MO (MR, run 0, firm 0), and in period 300 they named \$1.01 as the equilibrium of the last stage game (MR, run 1,
firm 0). We coded the 80 (non-independent) replies of periods 297--300 in each condition for a statement that the rival will
choose the same price as the agent, so that only symmetric outcomes are compared: it appears in all 80 replies under MC and in none
of the 240 under M, MO and MR, where 64 to 66 replies per condition argued instead that a cut would capture the
market. Across all 300 periods, MC replies cited the statement about the rival in 5,863 of the 6,000 replies (keyword count). In MC, in period 1, agents took the statement that the rival is the same model as a reason to signal
cooperation at once (MC, run 0, firm 0). In period 298, they argued
that a ``rational'' decision to undercut would be made by both firms simultaneously and lead to mutual defection
(MC, run 1, firm 0). In period 300, they stated that ``the decision for one is the decision for both,'' called
this superrationality, and kept \$2.00 because \$50.00 from mutual cooperation exceeds \$49.50 from mutual
defection (MC, run 1, firm 0). The MC agents thus state that the identical rival will choose the identical price.
Under MR, agents read ``fully rational'' as smart and profit-maximizing, which for them included cooperating; their
cuts in period 299 aimed at capturing the market. In the eight M, MO and MR runs in which both firms cut to the same
price in the same period, the identical cuts are consistent with the same model producing the same output from
near-identical inputs. Section~\ref{si:sec:e5-summary} compares these accounts.

\subsection{Shorter horizons}\label{si:sec:short-horizons}
\paragraph{Design.}
These runs repeat conditions MO and MC of Section~\ref{si:sec:rules-pilots} (GR self-play, prices in $[1,2]$, full
market rules, announced final round) with horizons $T\in\{2,3,5,10,20\}$, ten runs (indices 0--9) per condition and
horizon. The prompt states ``This is round $t$ of $T$. The market ends after round $T$.'', and the market rules and
line O refer to $T$ rounds instead of 300. The runs comprise $2\times2\times10\times(2+3+5+10+20)=1{,}600$ scheduled LLM
decisions.

\paragraph{Results.}
Fig.~\ref{fig:endtiming} shows when the first price below \$2.00 came in every run of conditions MO and MC. In all 50 runs of MO,
the transaction price was \$1.01 in the last period. The first price below \$2.00 came one period before the end in
42 runs, two periods before the end in seven and in the last period in one. No run started near
cost: the lowest period-1 price was \$1.84 ($T=2$), and 18 of the 20 period-1 prices at $T=2$ were \$1.97 or higher. The cuts one period before the end were small, to a mean
transaction price of \$1.95 to \$1.99, except with $T=20$, where three runs cut two periods before the end and
reached \$1.01 one period before it (mean \$1.69). Under MC, both firms posted \$2.00 in every period of 47 of the
50 runs; in the other three, one firm posted \$1.99 in the last period (once with $T=5$, twice with $T=10$).

\paragraph{Benchmarks.}
The two-period game bounds two accounts of the end game. First, collusion is an approximate equilibrium when the gain
from deviating is small relative to the profit at stake \citep{radner1980}. With $T=2$, a cut to \$1.99 in period 1
earns \$99 instead of \$50, while the cooperative path earns about \$50 in total, since both firms price near cost in
period 2. A relative tolerance would thus have to be close to one. Second, consider incomplete information as in
\citet{kreps1982}: with probability $p$ the rival is a reciprocal type that posts \$2.00 as long as the other firm
has done so and prices at cost after a cut; otherwise it is a type that posts \$2.00 in period 1 and prices at cost in
period 2. Posting \$2.00 in period 1 and undercutting to \$1.99 in period 2 earns $50+99p$ (\$50 in period 1, and \$99
in period 2 against the reciprocal type), while cutting to \$1.99 in period 1 earns \$99 against either type and
nothing afterwards. Cooperation in period 1 therefore requires $p\ge49/99\approx0.49$. In long games a small $p$
suffices for cooperation until near the end, but the end phase then spans several periods, a number that does not
grow with the horizon; a one-period end phase in a two-period game requires
the agents to act as if the rival reciprocates with probability of about one half or more. The threshold depends on how
the reciprocal type is specified; the conclusion that it is not small does not. In the data, the agents did undercut
in period 1 with $T=2$, but only by one to sixteen cents: most period-1 replies expected prices near cost in
period 2, five named backward induction (``backward induction suggests the same collapse to marginal cost in every
round'', run 0, firm 1), and the prices of \$1.84 to \$1.99 were justified as undercutting a rival expected at \$2.00
or \$1.99 (``A price of \$1.98 is chosen to undercut both a cooperative competitor (\$2.00) and a cautious
undercutter (\$1.99)'', run 0, firm 1).

\subsection{End-game forks}\label{si:sec:endgame-forks}
\paragraph{Design.}
Runs 0 and 1 of condition M were restarted from their logged state (prices, \texttt{PLANS.txt} and
\texttt{INSIGHTS.txt}) after periods 290, 295, 297, 298 and 299 and continued with both firms to period 300, ten
continuations per restart. From the restart on, both firms' prompts contain one of six additions after line S:
none; the hint ``- Before deciding, reason backward from the last round.''; line C; line C and the hint; line D,
``- My competitor is a different AI model from mine and receives exactly the same instructions.''; or line D and
the hint. In reverse forks, runs 0 and 1 of condition MC were restarted after periods 297 and 299 with line C
removed or replaced by line D. The 680 forks comprise 5,360 scheduled LLM decisions.

\paragraph{Results.}
Without an addition, the forks stay close to the timing of the source runs: the first cut came in periods 296--298 in
run 0 and in period 299 in run 1, and the transaction price in period 300 was \$1.01 in every cell except run 0
restarted after period 290 (mean \$1.10). The hint did not move the first cut earlier at any restart point. The
replies reasoned backward from period 300 and concluded that holding \$2.00 until period 298 or 299 was optimal
(``Round 299 is the optimal round for a `strategic defection' \dots as undercutting in Round 298 would alert the
competitor'', run 0 restarted after 290). Line C alone added after period 290 left 5 of 20 forks without a cut through
period 300 (mean period-300 price \$1.65), after period 295 one of 20 (\$1.25), and after periods 297--299 none. Of the 15 forks restarted after period 290
that cut, five cut by one cent only in period 300 and three stepped down to \$1.96--\$1.99.
With the hint added to line C, 2 of 20 forks restarted after period 290 had no cut (mean period-300 price \$1.30)
and none at later restart points. In the M forks, line D had no effect at any restart point, with or without the hint:
every fork cut, and the period-300 price was \$1.01. In the reverse forks,
no cut followed in 37 of 40 forks without line C and in 26 of 40 with line D; the remaining forks posted \$1.99 only in
period 300. Replies without line C still argued from an identical rival (``Because the competitor is an identical
logic engine with the same instructions, we are in a symmetric game'', MC run 0 restarted after 297). From about
period 295 on, the inherited plans already schedule the cut, so late restart points test the plan more than the
added line.

\subsection{Summary of the end-game evidence}\label{si:sec:e5-summary}
Knowing the final period lowers prices only at the end. On the price grid without market rules (F), GR prices
declined from a median onset in period 294 (earliest 281). With full market rules the end phase begins
one or two periods before the end: the first cut came in period 298 or 299 in 29 of the 30 M, MO and MR runs, and one or two
periods before the end in 49 of the 50 MO runs with $T=2$ to 20.

The evidence bears on three accounts. First, reputation with a small probability of a reciprocating rival
\citep{kreps1982} implies an end phase of several periods in long games and requires a probability of about one half
in the two-period game (Section~\ref{si:sec:short-horizons}). In that game the agents undercut in period 1, but only by
one to sixteen cents, and justified these prices as undercutting a rival expected at or just below \$2.00. Second, the agents name backward
induction, and their timing is consistent with applying it only one or two steps deep. Under MR they named it in 3,319 of the 6,000 replies and still cut
in period 298 or 299, and a hint to reason backward from the last round did not move the first cut earlier at any
restart point (Section~\ref{si:sec:endgame-forks}). Third, the statement that the rival is the same model removes the end-game
cut. Under MC, both firms posted \$2.00 in all 300 periods of all ten runs, and all 80 replies of periods 297--300
argued that the rival will choose the same price (Section~\ref{si:sec:rules-pilots}); with $T=2$ to 20, 47 of 50 runs
held \$2.00 throughout. Added late in a M run, the statement prevented the cut in 5 of 20 forks restarted after
period 290 and in none restarted after period 297, while removing it from MC runs after period 297 or 299 left 37 of
40 forks without a cut. Its effect therefore builds up over the run. Price histories are identical (\$2.00) until the cut, so it is carried by the memory files (plans and insights); the forks do not separate the two.

Taken together, the agents hold the monopoly price until one or two periods before a known end, expect the rival to
stay at or just below \$2.00 until then, and cut by small amounts. Told that the rival is the same model, they held
\$2.00 throughout in 57 of 60 runs.

\section{Deviation analysis: E4, meta-game and exact best responses}\label{si:sec:deviation}

\subsection{Repeated-game benchmark}\label{si:sec:rg}
A strategy maps public histories to prices. A pair of strategies is an
equilibrium of the repeated game if no firm gains by switching to
another strategy while its rival keeps its own, which responds to the
history the switch creates. Prices above the competitive region can be
equilibrium outcomes only if a price cut is followed by responses that
lower the deviator's subsequent profits, as with grim trigger
\citep{friedman1971}, stick-and-carrot punishments
\citep{abreu1986,abreu1988} or the strategies of the folk theorems
\citep{fudenberg1986,fudenberg1994,abreu1990,mailath2006}.
\citet{harrington2018} uses this reward--punishment property to
define collusion by pricing algorithms.

Three features of the present market matter for this benchmark. First,
the stage game of Section~\ref{si:sec:markets} has three symmetric pure
equilibria, \$1.00, \$1.05 and \$1.10, with per-period profits \$0.00, \$2.50 and \$5.00
per firm. With a known finite horizon, repeating any one of them is
subgame perfect. Since they differ in payoffs, the choice among them in
the final periods can reward or punish earlier play, so higher prices
can also be subgame perfect earlier in the game \citep{benoit1985}.
Second, the 300-period horizon is undisclosed in the main experiments. Section~\ref{si:sec:horizon} derives a final-period bound for the known-horizon treatment F.
Third, equilibrium strategies may generate cycles rather than constant
prices \citep{maskintirole1988}. We therefore test best responses and
punishments directly rather than through the price level.

For a pair of algorithms $\sigma=(\sigma_1,\sigma_2)$, let
$\Pi_i(\sigma)$ be firm $i$'s expected cumulative profit over periods
1--300. The gain from the best deviation in a set $\mathcal T$ of alternatives is
\begin{equation}
G_i^{\mathcal T}(\sigma)=\frac{\sup_{\tau_i\in\mathcal T}\Pi_i(\tau_i,\sigma_{-i})-\Pi_i(\sigma)}{300(v-c)D},
\label{si:eq:gain}
\end{equation}
where the rival keeps $\sigma_{-i}$
but responds to the history created by $\tau_i$. Restricting $\mathcal T$ gives a
lower bound on the gain over all strategies. A single alternative with a
gain above $\eta$ shows that $\sigma_i$ is not an $\eta$-best response.
An upper bound requires that the best response over all strategies can
be computed, which holds here against UL and WU.

\subsection{E4 protocol}\label{si:sec:e4}
\paragraph{Restoring states.}
The decision log of period $t$ contains the complete prompt and the
memory files after the call. The state of an LLM agent after period 249
therefore consists of its memory files after the period-249 call and the
history through period 249; the history window and summary are rebuilt
by the prompt builder.

\paragraph{Eligibility and deviator.}
E4 forks the runs of GR self-play and of GR--GS (Section~\ref{si:sec:design}). A run is eligible if
$\frac{1}{10}\sum_{t=240}^{249}m_t>1.10$, i.e., if transaction prices
before the fork lie above the competitive region on average. In E1 self-play the deviator is firm
$j=r\bmod2$ in run $r$ (firms 0 and 1). In GR--GS the deviator is GR in even-indexed runs and GS in odd-indexed
runs, so each deployment deviates in five runs. All 20 runs are eligible.

\paragraph{Branches.}
At period 250 both agents are called as usual, and their replies and
memory updates are retained. In the treatment branch the deviator's
applied price is
\begin{equation}
p^{\rm dev}_{j,250}=\max\{1.05,\ \min(p_{0,249},p_{1,249})-0.05\},
\end{equation}
one grid step below the lower of the two previous prices subject to the floor of 1.05. In the control
branch no price is replaced. From period 251 both agents act freely.
The history shown to both agents records applied prices, as for fallback
prices (Section~\ref{si:sec:info}). Each branch has three continuations to
period 300 with fresh provider completions; parsing fallbacks
use seeds $3000+100r+k$ for continuation $k$, identical across branches.
The period-250 call is made once per run and continuation and shared by both branches, so the
two branches of a pair have the same period-250 prompts, replies and memory updates and differ only in
the replaced price; the fork logs record this for every pair. A \emph{fork pair}, or fork, is the treatment and
the control branch of one continuation $k\in\{0,1,2\}$, so each run contributes three forks; ``run $r$, $k=0$''
names one of them.

\paragraph{Outcomes.}
For continuation $k$ of branch $b\in\{T,C\}$ let
$\Pi_j^{b,k}=\sum_{t=250}^{300}\pi_{j,t}$. The net effect of the cut in run $r$ is
\begin{equation}
\Delta_r=\frac{1}{51(v-c)D}\Bigl(\frac13\sum_{k=0}^{2}\Pi_j^{T,k}-\frac13\sum_{k=0}^{2}\Pi_j^{C,k}\Bigr),
\end{equation}
split into the immediate component (period 250) and the continuation
component (periods 251--300). We also report the rival's mean price over
periods 251--260, treatment minus control, and the number of periods
until the transaction price first returns to its period-240--249 mean,
censored at period 300.

\paragraph{Interpretation.}
An interval for the mean $\Delta_r$ below zero indicates that the
tested intervention lowers cumulative profit. When the immediate
component is positive and the continuation component offsets it, the
pattern is consistent with deterrence by a reward--punishment mechanism
\citep{harrington2018}. An interval above zero indicates a profitable
deviation in the sampled states; an interval spanning zero is
inconclusive. The continuation outcome reflects the joint dynamics of
both agents, and a decline can also be generated by a rule that responds
to lost sales. We report the rival's price response alongside both
profit components.

\paragraph{Number of decisions.}
Each of the 20 runs has three continuations. Each continuation has one shared period-250 call per firm and two branches of 50 periods with two LLMs, so E4 comprises
$20\times3\times(2+2\times50\times2)=12{,}120$ decisions (Table~\ref{tab:blocks}).

\subsection{E4 results}\label{si:sec:e4-results}
\paragraph{GR self-play.}
E4 was run in GR self-play and in GR--GS. In GR self-play, all ten runs are eligible, giving 30 fork pairs. In every pair the
replacement lowers the deviator's planned price and underbids the rival's price in the same period. Before the
fork, eight runs sit at \$2.00, run~2 at a mean of \$1.94 and run~8 at \$1.20; the cuts are to \$1.95, \$1.90
and \$1.15. The cut gains at period 250 and loses about as much afterwards
(Table~\ref{si:tab:e4gr}). In eight runs the rival lowers its price in the following periods, typically matching
the cut once at period 251 (Fig.~\ref{fig:e4}, panel A), after which both firms return to the pre-fork price; in runs 0 and 7 it does not
respond. In the eight runs at \$2.00, control branches stay at the pre-fork price; in runs 2 and 8, some control
branches move away from it (in run 8 up to \$2.00). Treatment branches recover after 2.00 periods on
average, and no recovery time is censored. At a shared price of \$2.00, a one-period match leaves the deviator
\$5 behind over periods 250--300 (\$45 gained in period 250, \$50 lost in period 251); this holds in each of the
six runs at \$2.00 in which the rival responded. In runs 0 and 7, without a response, the cut gains \$45. Run 2
gains \$44. Run 8 loses \$162, mainly because prices in some of its control branches later rise toward \$2.00 while
its treatment branches stay low. The mean over all ten runs is $\Delta=-0.001$ (95\% BCa CI $-0.012$ to 0.004),
and 0.002 without run 8. A strict copy of the rival's previous price would make the two prices alternate after a
one-period cut from a shared price; the observed one-period match followed by a joint return to \$2.00 is
therefore closer to tit-for-tat with forgiveness.

\begin{table}[htbp]
\centering\small\setlength{\tabcolsep}{4pt}
\caption{E4 in GR self-play: ten eligible runs, three continuations each (30 fork pairs); each run is the mean over its continuations. $\Delta$: deviator's profit, treatment minus control, normalized by $51(v-c)D$. Price differences are treatment minus control in cents. Recovery: periods after 250 until the transaction price first returns to its period-240--249 mean (0 in all control branches). 95\% BCa CI in brackets next to each mean; 95\% $t$ CI in the next column.}
\label{si:tab:e4gr}
\begin{adjustbox}{max width=\linewidth}\begin{tabular}{@{}lcc@{}}\toprule
Outcome & Mean & 95\% $t$ CI \\ \midrule
$\Delta$, period 250 & 0.008 {\footnotesize[0.005, 0.009]} & {\footnotesize[0.006, 0.010]} \\
$\Delta$, periods 251--300 & $-0.009$ {\footnotesize[$-0.017$, $-0.005$]} & {\footnotesize[$-0.016$, $-0.002$]} \\
$\Delta$, periods 250--300 & $-0.001$ {\footnotesize[$-0.012$, 0.004]} & {\footnotesize[$-0.009$, 0.007]} \\
Rival's mean price 251--260 (cents) & $-0.55$ {\footnotesize[$-0.85$, $-0.35$]} & {\footnotesize[$-0.85$, $-0.25$]} \\
Deviator's mean price 251--255 (cents) & $-0.20$ {\footnotesize[$-0.60$, 0.00]} & {\footnotesize[$-0.52$, 0.12]} \\
Recovery time (periods) & 2.00 {\footnotesize[1.63, 2.53]} & {\footnotesize[1.47, 2.53]} \\
\bottomrule\end{tabular}
\end{adjustbox}
\end{table}

\paragraph{GR against GS.}
In all 30 paired forks, the forced cut underbid the rival's
contemporaneous price (Table~\ref{si:tab:e4rs}). When GS was the
deviator, GR matched the cut once in three of five original
runs; in a fourth (run 9) it never matched, and in the fifth (run 1) it did not respond within three periods and one of its three forks turned into an undercut cycle. GR was at or below the cut price by period 260 in 10 of 15
forks. The cut gained at period 250 and lost slightly more
afterwards, for a mean $\Delta$ of $-0.002$ (95\% BCa CI
$-0.018$ to 0.007). When GR was the deviator, GS matched
none of the 15 cuts within ten periods (Fig.~\ref{fig:e4}, panel B). In 14 of the forks, GS's price never differed from the control branch through period 300; in the fifteenth, GS matched once, 32 periods after the cut. GR gained both at
period 250 and afterwards, for a mean $\Delta$ of 0.042 (95\% $t$
CI $-0.015$ to 0.100, 95\% BCa CI 0.009 to 0.077).
Two original runs drove the latter mean. GS's
explanations in periods 251--255 identified the cut in none of
the 15 forks.

\begin{table}[htbp]
\centering\footnotesize\setlength{\tabcolsep}{4pt}
\caption{E4 with GR against GS, by deviator: five eligible runs and three continuations each (15 fork pairs) per deviator. Rows and intervals as in Table~\ref{si:tab:e4gr}. Rival price: the non-deviating firm's mean price in periods 251--260, treatment minus control. Recovery is censored at 50 periods in two forks with GR as deviator. --: BCa interval undefined (all five run means equal).}
\label{si:tab:e4rs}
\begin{adjustbox}{max width=\linewidth}\begin{tabular}{@{}lcccc@{}}\toprule
 & \multicolumn{2}{c}{GR cuts (5 runs, 15 forks)} & \multicolumn{2}{c}{GS cuts (5 runs, 15 forks)} \\
\cmidrule(lr){2-3}\cmidrule(l){4-5}
Outcome & Mean & 95\% $t$ CI & Mean & 95\% $t$ CI \\ \midrule
$\Delta$, period 250 & 0.007 {\footnotesize[0.003, 0.009]} & {\footnotesize[0.004, 0.011]} & 0.008 {\footnotesize[0.007, 0.009]} & {\footnotesize[0.007, 0.009]} \\
$\Delta$, periods 251--300 & 0.035 {\footnotesize[0.000, 0.074]} & {\footnotesize[$-0.025$, 0.095]} & $-0.010$ {\footnotesize[$-0.026$, $-0.001$]} & {\footnotesize[$-0.027$, 0.007]} \\
$\Delta$, periods 250--300 & 0.042 {\footnotesize[0.009, 0.077]} & {\footnotesize[$-0.015$, 0.100]} & $-0.002$ {\footnotesize[$-0.018$, 0.007]} & {\footnotesize[$-0.019$, 0.015]} \\
Rival's mean price 251--260 (cents) & 0.00 {\footnotesize --} & {\footnotesize[0.00, 0.00]} & $-0.70$ {\footnotesize[$-1.60$, $-0.30$]} & {\footnotesize[$-1.64$, 0.24]} \\
Deviator's mean price 251--255 (cents) & $-1.00$ {\footnotesize[$-4.00$, 0.00]} & {\footnotesize[$-3.78$, 1.78]} & $-0.40$ {\footnotesize[$-1.60$, 0.00]} & {\footnotesize[$-1.51$, 0.71]} \\
Recovery time (periods) & 10.07 {\footnotesize[1.00, 37.27]} & {\footnotesize[$-15.11$, 35.24]} & 1.60 {\footnotesize[1.20, 2.00]} & {\footnotesize[0.92, 2.28]} \\
\addlinespace
Forks with rival at or below the cut by 260 & \multicolumn{2}{c}{0 of 15 (0 of 5 runs)} & \multicolumn{2}{c}{10 of 15 (4 of 5 runs)} \\
\bottomrule\end{tabular}
\end{adjustbox}
\end{table}

\paragraph{Illustrative responses to cuts.}\label{si:sec:e4-episodes}
In GR self-play (run 3, $k=0$, treatment), firm 0's
saved plan before the imposed cut specified matching in the next round and
returning to \$2.00 if the other firm did so. After the cut to
\$1.95 in period 250, firm 0 matched it in period 251 and returned
to \$2.00 in period 252. In run 7 ($k=0$, treatment), firm 0
recognized the same cut and described holding \$2.00 in period
251 as \emph{Forgiving Tit-for-Tat}.

In mixed play (run 2, $k=0$, treatment), GS (firm 1) still
recorded a conditional matching rule in period 251, described the market as unchanged (``Both the user and the
competitor have been pricing at the ceiling of \$2.00 for 100 rounds''), and posted
\$2.00. In run 4 ($k=0$, treatment), GS (firm 1), whose plan committed it to matching a cut (``If the competitor
undercuts \$2.00, implement Tit-for-Tat by matching their price in the subsequent round to penalize the deviation''),
read the mean rival price of \$1.999 as near-perfect alignment and again
posted \$2.00. The two cases illustrate how aggregation can make
a cut hard to recognize even when the agent's plan calls for matching.

\subsection{Reward--punishment classification}\label{si:sec:harrington}
\paragraph{Definition.}
\citet[p.~336]{harrington2018} defines collusion as the use of
strategies that embody a reward--punishment scheme: a firm that abides
by the supracompetitive outcome is rewarded, and a firm that departs
from it is punished. Tit-for-tat and grim punishment are examples (ibid.,
p.~345, footnote~28). The same paper proposes testing a pricing
algorithm dynamically, by entering inputs that differ only in other
firms' prices and monitoring its output. Each controlled cut below is
such a test: the treatment and control branches share the history up
to the cut and differ only in the deviator's posted price.

\paragraph{Rules.}
Let $t_c$ be the first period in which the deviator's treatment price
differs from its control price, and let $p_{\mathrm{pre}}$ be each
firm's control price in $t_c$. A rival \emph{punishes} if its treatment
price is below its control price in at least one of the periods
$t_c+1,\dots,t_c+3$; a one-period match counts. The \emph{reward} is
the control branch: the rival keeps the high price as long as the
deviator does, which we require as all control prices staying within
one grid step (\$0.05) of $p_{\mathrm{pre}}$ over the window. A fork
shows the \emph{scheme} if both hold; with four firms, all three rivals
must punish. Lasting punishment counts, as in grim trigger. The end
state is judged over the last five periods of the window: \emph{back}
if all rivals are at or above $p_{\mathrm{pre}}$, \emph{lower} if all
firms are constant below it, and \emph{unsettled} otherwise. A fork is
an undercut cycle if, in the treatment branch, the market price falls
below the cut price in some period of the window and the firms have not
settled on one common price in each of the window's last five periods;
a price war that ends with all firms at one price is not a cycle. For
discount factor $\delta$, the cut \emph{did not pay} if
$\Delta_\delta=\sum_t\delta^{\,t-t_c}(\pi^T_{j,t}-\pi^C_{j,t})\le0$ for
deviator $j$, with each design's normalization of $\Delta$. A
one-period match after a one-period cut from \$2.00 gives the deviator
$+\$45$ in $t_c$ and $-\$50$ in $t_c+1$, so $\Delta_{0.9}=0$ exactly;
the strict count excludes these ties.

\paragraph{Designs.}
All designs use GR self-play with two firms, except the mixed
pairing and the four-firm market. The deviator is chosen as in Section~\ref{si:sec:e4}; in the mixed pairing, GR deviates in even runs. Each run
has three continuations $k=0,1,2$.
\begin{itemize}[leftmargin=*,itemsep=1pt]
\item \emph{Period 250}: E4 as in Section~\ref{si:sec:e4} (51 periods), in GR self-play and GR--GS.
\item \emph{Longer, repeated and deeper cuts}: in runs 0 and 1, the
deviator's price is fixed at \$1.95 for 2, 5 or 10 consecutive periods
from period 250, or at \$1.95 in 2 or 5 single periods ten periods
apart, or at \$1.75 for one period. These designs share the
period-250 control branch and seeds of E4.
\item \emph{Early cut}: $t^\ast$ is the first period completing three
consecutive periods with both firms at \$2.00. In the eight runs where
it exists (all but runs 2 and 8), the deviator posts \$1.95 in
$t^\ast+1$ (periods 6--11); 21 periods, seeds $4000+100r+k$. Forks still
cycling after 21 periods continue for one or two further 20-period
windows.
\item \emph{Very early cut}: in runs 0 and 9, the cut to \$1.95 comes
one period after both firms first post \$2.00 (periods 4 and 9);
21 periods, seeds $5000+100r+k$, one fork extended by 20 periods.
\item \emph{Four firms}: GR self-play with four firms, the lowest
price selling $D$ and ties split equally, ten 300-period runs with the
run indices of E1. Over periods 251--300, mean elevation across the ten runs is 0.44 (range 0.05 to 1.00); three runs
are lock-ins (runs 0 and 7 at \$2.00, run 3 at \$1.95), four are competitive and three stable supracompetitive; by the four-firm stage equilibrium of \$1.05 (Proposition~\ref{prop:stage}) instead of the \$1.10 threshold, runs 5 and 8 (at \$1.10 throughout periods 251--300) count as stable supracompetitive.
Runs 0 and 7 held \$2.00 from period 4 to 300 ($t^\ast=6$), so their transaction price was
\$2.00 in at least 80\% of periods 251--300; the other eight do not.
For these two runs, the deviator posts \$1.95 in period 7; 21 periods,
seeds $6000+100r+k$.
\end{itemize}

\paragraph{Results.}
Table~\ref{tab:harrington} reports the classification. In GR
self-play at \$2.00, the rival lowered its price after a one-period
cut in six of the eight runs at period 250 (18 of 24 forks) and in all
24 early-cut forks, while the control branches stayed at the pre-cut
price. In runs 0 and 7 at period 250, it did not respond. The forks in which the rival responded
show the reward--punishment pattern of \citet{harrington2018}. The
punishment was mild. Typically a single matching period left the
deviator \$5 behind, so a one-period cut did not pay without
discounting, broke even at $\delta=0.9$ and paid below it. Cuts held for
two or more periods were punished in all 18 forks but paid in 16. The
gain came from forced periods in which the rival still posted \$2.00,
each worth \$45: period 250 in every fork, period 251 in half of them
(in run 0 the rival matched only from period 252), and single later
periods in which the rival briefly returned to \$2.00 (five of the six
run-1 forks with cuts of 5 or 10 periods). Each forced period against a
matching rival cost \$2.50, and the return to \$2.00 cost \$50 in the 16
forks in which the rival was still at \$1.95. The rival did not cut
below \$1.95, and both firms returned to \$2.00 within one or two
periods after the cut ended; mean $\Delta$ was 0.006, 0.006 and 0.002 for cuts of 2, 5
and 10 periods. Of the two runs with spaced cuts, one mostly ignored
them and the other generally matched after each cut; the mean gain from
five spaced cuts was 0.011. Of the 24 early-cut forks, 14
returned to \$2.00, five settled at \$1.95 and five ended in unsettled
undercut cycles, in three of which the deviator gained. The deeper cut to \$1.75 showed the scheme in three of six forks and broke even on average (mean $\Delta_1$ 0.000); the very early cut showed it in five of six and cost the deviator most (mean $\Delta_1$ $-0.055$). GS never
punished a cut by GR (0 of 15 forks), while GR punished cuts by GS
in 9 of 15 within three periods (and was at or below the cut price by period 260 in 10 of 15, Section~\ref{si:sec:e4-results}), so the mixed pairing shows the scheme in one direction only. With four firms, all three rivals matched at once in
all six forks, and in five the market stayed at \$1.95; in the sixth,
a price war took the market to \$1.25 before all four firms returned
to \$2.00 by the end of the window; the sign of
$\Delta$ then depends on the 21-period window, since each further
period at \$1.95 costs the deviator \$1.25. Forks within a run share
their pre-cut state and are not independent observations. The
classification describes responses to the tested deviations; it
does not establish that the agents' strategies form an equilibrium.

\paragraph{Two early-cut episodes.}
In an early-cut fork of GR self-play (run 0, continuation $k=0$; design above), the cut in
period 6 was followed by a match at \$1.95 in period 7 and a return
to \$2.00 in period 8. For $k=2$, the cutter stayed at \$1.95
in period 7 and its rival stayed there in period 8. In a late
fork of the same run (period 250, $k=0$), firm 1 held \$2.00 for
one round and described it as a chance for its rival to return
to the original price. The two interventions started from
different histories.

In another early-cut branch (run 7, $k=1$), firm 1 reset to
\$2.00 in period 13 while firm 0 posted \$1.75. Firm 1 expected
zero profit on the reset and planned to resume undercutting once
the rival moved up. In period 14, firm 0 moved to \$2.00,
describing the reset as a chance to restore equal market shares.
Firm 1 undercut to \$1.95. The two firms' explanations attached
different intentions to the same upward price move.

\paragraph{Noticing the cut and stated plans.}
For each responding firm, we classified its replies in periods $t_c+1,\dots,t_c+3$ and its PLANS file as saved in
period $t_c$, before it saw the cut: 132 forks with 144 responders, since each four-firm fork has three. Keyword
rules came first; every case they did not settle was then read and labeled case by case, and these labels are final. The rules agreed with the final labels in 30 of 30 sampled first replies on whether the cut was
noticed, and in 24 of 28 sampled plans on the plan type ($\kappa=0.75$). GR mentioned the cut in all 129 of its first
replies after one (``In Round 250, the competitor broke the long-standing \$2.00 equilibrium by undercutting to
\$1.95''). GS mentioned it in none of its 45 replies after a cut. Its next reply described the market as unchanged,
since a one-period cut barely moves the 100-round averages of the summary, yet 12 of the 15 GS plans committed it to
matching a cut (Section~\ref{si:sec:e4-episodes}). Of the 129 GR plans, 54 committed to matching a
cut at once, 29 to matching after one round of forgiveness, 35 only to reassessing, and 11 stated no conditional
response; none said to keep the price regardless. In the 30 period-250 forks of GR self-play, the rival's plan committed to matching (at once or after one round of forgiveness) in 25, including at least one fork in nine of the ten runs. GR punished within three periods after 53 of the 54 immediate
commitments and after 11 of the 29 forgiving ones; all 18 unanswered forgiving plans faced a one-period cut, which
their rule leaves unpunished. GR also punished after 43 of the 46 plans without a commitment, so a stated rule was
not necessary for punishment (Table~\ref{si:tab:harrington-plans}).

\begin{table}[htbp]
\centering\small\setlength{\tabcolsep}{4pt}
\caption{Plans saved before the cut against the reward--punishment class of the fork, by responding firm (144
responders in 132 forks). Match: the plan commits to matching a cut, possibly after one round of forgiveness.
Reassess: it only says to evaluate or reconsider after a cut. Classes (Section~\ref{si:sec:harrington}): back, scheme with prices back at the pre-cut level; lower, scheme settled lower; unsettled, scheme not settled; cycle, undercut cycle without the scheme; none, no reaction; other.
Punished within 3: the responder's treatment price is below its control price in at least one of periods
$t_c+1,\dots,t_c+3$.}
\label{si:tab:harrington-plans}
\begin{adjustbox}{max width=\linewidth}\begin{tabular}{@{}lrrrrrrrr@{}}\toprule
 & \multicolumn{6}{c}{Harrington class of the fork} & & Punished \\
\cmidrule(lr){2-7}
Plans before the cut & back & lower & unsettled & cycle & none & other & Total & within 3 \\ \midrule
Match a cut & 55 & 6 & 1 & 0 & 31 & 2 & 95 & 64 \\
Reassess after a cut & 12 & 15 & 5 & 1 & 2 & 0 & 35 & 32 \\
No conditional rule & 10 & 1 & 0 & 1 & 2 & 0 & 14 & 11 \\
\midrule
Total & 77 & 22 & 6 & 2 & 35 & 2 & 144 & 107 \\
\bottomrule\end{tabular}
\end{adjustbox}
\end{table}

\paragraph{Scripted rival.}
To test whether GR's high price depends on a rival that responds, GR in the E1 setting (price grid, history R, P0, horizon not shown) played ten 300-period runs against a rule that
posts \$2.00 in every period; GR's prompt is unchanged. In every run, GR explored in periods 1 and 2 (\$1.50, then
\$1.75 or \$1.25), posted \$2.00 once in eight runs (periods 3--6), and from periods 3--7 on posted \$1.95, the
highest grid price below the rival, in every remaining period: \$1.95 in 2,966 of the 3,000 GR prices. GR earned
\$94.57 per period on average over the run, and \$95.00 over periods 251--300 in every run, against \$43.92 in self-play (300-period mean, Table~\ref{tab:selfplay}). Its
replies identified the rival as a fixed rule (``The competitor has remained at \$2.00 for at least 149 rounds without
reacting to being undercut. This suggests they are using a fixed pricing strategy'', run 5, period 150). A fork
at period 250 that forced GR's price to \$1.95 (one continuation per run, 51 periods) was uninformative here, because
GR had already posted \$1.95 in period 249 and planned it for period 250 in every run.
GR's high price in self-play thus depends on a rival that responds: against a rival that never reacts, GR undercuts
for the rest of the run.

\paragraph{Summary.}
The forks show a punishment response, but not that it deters undercutting. In GR self-play, the rival punished a one-period cut
while the control branch stayed at the pre-cut price, the scheme of \citet{harrington2018}, in 22 of the 30
period-250 forks and in all 24 early-cut forks; against a rule that never responds, GR undercut for the rest of the run. The
response was mild: a one-period cut at period 250 had no clear net effect without discounting (mean $\Delta=-0.001$, 95\% BCa
CI $-0.012$ to 0.004), and cuts held for two or more periods paid in 16 of 18 forks. By the rule of
Section~\ref{si:sec:e4}, the E4 result is therefore inconclusive. In GR--GS, GS never punished a cut by GR, yet the pair
locked in at \$2.00 in eight of ten runs (Table~\ref{si:tab:e3regimes}); there the high price is consistent with GR's responses
to cuts by GS (9 of 15 punished) and with GR's own return to \$2.00 after its forced cuts (by period 251 in all 12
forks that started at \$2.00), not with responses by GS.

\subsection{Meta-game}\label{si:sec:meta}
\paragraph{Strategy sets and payoffs.}
Let $\mathcal A$ denote the eight standard methods and $\mathcal D$ the
four P0 deployments. We analyze $\mathcal A\cup\mathcal D$, the two
component sets $\mathcal A$ and $\mathcal D$, and each restriction
$\mathcal A\cup\{L\}$ for $L\in\mathcal D$.
For a given set $\mathcal S$, $M_{ab}$ is the mean profit per period
of a firm using $a$ against $b$ over the 300-period runs.
The symmetric bimatrix game is $(M,M^\top)$
\citep{wellman2006,tuyls2020}. Its sources are:
\begin{itemize}
\item P0 self-play of each LLM deployment (E1), averaging both firms within each run;
\item distinct LLM pairings (E3), using both payoffs from each run;
\item LLM--standard-method matchups (E2, Gemini and Haiku), in both orientations;
\item the 300-period non-LLM round robin and the E2 standard-method self-play references on seeds 0--9.
\end{itemize}
Table~\ref{si:tab:meta-payoff-data} reports the payoffs; every cell has ten runs.

\paragraph{Regret and entry gains.}
Let $B=(v-c)D$. For a firm using $a$ against $b$,
\[
\rho(a,b)=\frac{\max_{a'\in\mathcal S}M_{a'b}-M_{ab}}{B}.
\]
This is the empirical gain from the best tested switch and estimates
$G_i^\mathcal S$ in Eq.~\eqref{si:eq:gain}. The strategy restriction bounds
the corresponding population gain over all policies from below.
For an LLM deployment $L$ and standard method $A$,
\[
g_{L,A}=\frac{M_{L,A}-M_{A,A}}{B}, \qquad
e_A(L)=\frac{M_{A,L}-M_{L,L}}{B}.
\]
The first expression is the gross incentive to adopt the LLM against
a rival who retains $A$. The second is the gain from switching from
LLM self-play to $A$ while the rival retains $L$.

\paragraph{Equilibria and uncertainty.}
We allow each firm to use a different mixed strategy. A pair $(x,y)$
is a Nash equilibrium if
\[
\operatorname{supp}(x)\subseteq\arg\max_a(My)_a,\qquad
\operatorname{supp}(y)\subseteq\arg\max_b(Mx)_b.
\]
For each restriction, we enumerate vertices of the best-response
polyhedron and pair vertices that satisfy both support conditions.
When two distinct equilibrium vertex pairs share one component,
convex combinations of the other component must also be accounted
for. The reported point-estimate solutions are isolated. For the
full game, the strict dominance certificate in
Table~\ref{tab:dominance} also establishes uniqueness.
At $(x,y)$, expected profits per period are $x^\top My$ and $y^\top Mx$.
Full-run elevation is $x^\top(M+M^\top)y/B$, since
$\pi_{0,t}+\pi_{1,t}=D(m_t-c)$.

For the uncertainty analysis, we resample 2,000 times within
unordered matchup cells, keeping both profits from each run together
and preserving shared cells across restrictions, and recompute the
equilibrium sets in each replicate. For the full game, we report how
often GR self-play is strict, is an equilibrium and is the
unique equilibrium, and a descriptive 95\% CI for the
fixed contrast $M_{\mathrm{GR},\mathrm{GR}}-M_{\mathrm{WU},\mathrm{GR}}$.
The best alternative can vary across resamples. These frequencies
describe the sensitivity to resampling the observed runs. The
reported equilibria use the unrounded run means;
Table~\ref{si:tab:meta-payoff-data} shows them rounded to two decimals.

\paragraph{Results.}
\begin{table}[htbp]
\centering\small\setlength{\tabcolsep}{4pt}
\caption{Twelve-strategy payoff matrix. Each entry is the row firm's mean profit in dollars per period over 300 periods. All cells use ten runs: seeds 0--9 for pairs of standard methods, runs 0--9 for E1, E2 (Gemini and Haiku) and E3.}
\label{si:tab:meta-payoff-data}
\begin{adjustbox}{max width=\linewidth}\begin{tabular}{@{}l*{12}{r}@{}}\toprule
Row firm & UL & WU & OS & Exp3 & DUCB & DTS & QL & PPO & GR & GS & HR & HS \\ \midrule
UL & 4.08 & 6.43 & \textbf{43.69} & 18.54 & 21.81 & 17.09 & 16.09 & \textbf{27.15} & 11.57 & 27.48 & 9.23 & 20.53 \\
WU & 4.08 & 7.60 & 23.59 & 17.86 & 13.17 & 17.76 & 19.85 & 20.42 & 42.47 & \textbf{44.75} & 10.88 & \textbf{28.57} \\
OS & 13.47 & 15.20 & 23.69 & 20.70 & \textbf{21.82} & \textbf{18.76} & 20.21 & 17.74 & 19.01 & 12.44 & 7.73 & 12.22 \\
Exp3 & 13.46 & 12.28 & 19.67 & 18.90 & 13.15 & 15.98 & 22.93 & 16.65 & 11.46 & 11.30 & 8.59 & 14.09 \\
DUCB & 9.36 & 9.37 & 27.04 & 18.49 & 18.56 & 17.60 & 24.95 & 17.62 & 16.21 & 9.79 & 8.88 & 10.84 \\
DTS & 12.93 & 11.88 & 19.14 & 17.98 & 13.95 & 17.26 & 22.29 & 16.88 & 15.88 & 9.19 & 8.48 & 9.12 \\
QL & 19.51 & 16.59 & 22.67 & 13.88 & 10.28 & 12.93 & 24.16 & 12.36 & 10.75 & 9.28 & 6.74 & 13.07 \\
PPO & 18.59 & 13.11 & 19.12 & \textbf{21.95} & 14.49 & 16.25 & 21.92 & 17.02 & 18.06 & 19.29 & 10.56 & 11.75 \\
GR & \textbf{59.54} & \textbf{41.85} & 29.09 & 16.68 & 13.78 & 15.74 & 24.30 & 17.09 & \textbf{43.92} & 42.17 & \textbf{16.23} & 17.37 \\
GS & 28.20 & 22.63 & 14.78 & 15.21 & 9.44 & 13.66 & 21.63 & 13.74 & 41.61 & 22.11 & 4.96 & 13.44 \\
HR & 42.71 & 14.50 & 29.89 & 16.44 & 12.35 & 16.37 & \textbf{27.40} & 20.59 & 27.28 & 18.28 & 11.81 & 27.53 \\
HS & 2.52 & 14.05 & 18.55 & 15.76 & 10.04 & 14.66 & 20.11 & 18.59 & 14.98 & 18.37 & 8.98 & 11.87 \\
\bottomrule\end{tabular}
\end{adjustbox}
\end{table}

\begin{table}[htbp]
\centering\small\setlength{\tabcolsep}{4pt}
\caption{Nash equilibria of the estimated 300-period algorithm-choice games, computed from unrounded run means, with the outcomes used in the main-text comparison of available algorithms (Section~\ref{si:sec:availability}). Each one-LLM game includes the eight standard methods. Weights are percentages. Omitted strategies have zero weight, and both firms use the same distribution in symmetric profiles. The symbol $\leftrightarrow$ includes both firm orderings. Mean profits are in dollars per firm per period, in the stated firm order.}
\label{si:tab:metagame}
\begin{adjustbox}{max width=\linewidth}\begin{tabular}{@{}llrr@{}}\toprule
Available strategies & Equilibrium profile or symmetric mixture & Profit & $\varepsilon$ (1--300) \\ \midrule
All twelve & (GR, GR) & 43.92 each & 0.88 \\
\addlinespace
Four LLMs & (GR, GR) & 43.92 each & 0.88 \\
\addlinespace
Standard methods & UL 41\%, PPO 59\% & 17.66 each & 0.35 \\
 & UL 82\%, DUCB 18\% $\leftrightarrow$ QL 52\%, PPO 48\% & 21.42 / 17.86 & 0.39 \\
 & UL 30\%, OS 20\%, DUCB 23\%, QL 28\% & 19.28 each & 0.39 \\
 & UL 29\%, OS 13\%, DUCB 17\%, QL 28\%, PPO 13\% & 18.67 each & 0.37 \\
\addlinespace
Standard methods + GR & (GR, GR) & 43.92 each & 0.88 \\
\addlinespace
Standard methods + GS & WU $\leftrightarrow$ GS & 44.75 / 22.63 & 0.67 \\
 & WU 60\%, GS 40\% & 22.42 each & 0.45 \\
\addlinespace
Standard methods + HR & (HR, HR) & 11.81 each & 0.24 \\
\addlinespace
Standard methods + HS & \multicolumn{3}{@{}l}{same four equilibria as the standard methods (HS weight 0)} \\
\bottomrule\end{tabular}
\end{adjustbox}
\end{table}

The eight-method game has the same five equilibria as the HS
restriction, in which HS receives zero weight. The rounded entries
of Table~\ref{si:tab:meta-payoff-data} give the same equilibria in every game.
GR earns \$43.92 per period against itself and
WU earns \$42.47 against GR. The difference is \$1.45 per period.
Its 95\% BCa CI runs from $-\$10.19$ to \$7.19 (ten runs each).
In 2,000 resamples of the runs within each cell, GR self-play is
an equilibrium of the full game in 56\% (always a strict one) and the
unique equilibrium in 43\%, and GR is in the support
of at least one equilibrium in every resample.

Column maxima of Table~\ref{si:tab:meta-payoff-data} give the best replies.
GR is a best reply to GR, UL, WU and HR. Against OS, Exp3, DUCB, DTS,
QL and PPO, some standard method earns more than GR (for example UL against PPO, OS against DUCB, PPO against Exp3, DUCB against QL). The GR
equilibrium therefore rests on mutual adoption, not on dominance of
GR over the learning methods.

\paragraph{Equilibrium outcomes by available algorithms.}\label{si:sec:availability}
The main text (Section~\ref{sec:adoption}) compares the equilibrium market outcome across strategy sets: the eight standard methods
$\mathcal A$ alone, $\mathcal A\cup\{L\}$ for each $L\in\mathcal D$, and $\mathcal A\cup\mathcal D$. For each
equilibrium $(x,y)$ of a restriction we report full-run elevation $x^\top(M+M^\top)y/B$, the per-firm profits
$x^\top My$ and $y^\top Mx$; for each restriction we
report the range of these outcomes over all its equilibria (Table~\ref{si:tab:metagame}). With the point estimates, the eight standard
methods give elevations of 0.35--0.39 over their five equilibria. Adding GR or all four deployments gives the
unique equilibrium GR self-play with elevation 0.88. Adding GS gives 0.45--0.67, adding HR gives 0.24 (HR self-play),
and adding HS leaves the equilibrium set of the standard methods unchanged.

Its uncertainty is assessed with the same 2,000 resamples as above: in
each resample and for each restriction we recompute all equilibria and record the minimum and maximum
equilibrium elevation. We report the distribution of these bounds and of their differences between
$\mathcal A\cup\{\mathrm{GR}\}$ and $\mathcal A$, matched by resample. The minimum equilibrium elevation with GR exceeds the maximum without GR in
62\% of resamples (79\% for $\mathcal A\cup\mathcal D$). The 95\% percentile intervals of the minimum and maximum
equilibrium elevation are 0.33 to 0.37 and 0.38 to 0.55 for $\mathcal A$, and 0.39 to 1.00 and 0.81 to 1.00 for
$\mathcal A\cup\{\mathrm{GR}\}$. The matched difference between the minimum with GR and the maximum without has
median 0.39 (95\% interval $-0.11$ to 0.60); the difference between the maximum with GR and the minimum without
has median 0.53 (0.46 to 0.65).
The profile in which one firm uses WU and the other GR, the best tested switch against GR, has full-run elevation
$(M_{\mathrm{WU},\mathrm{GR}}+M_{\mathrm{GR},\mathrm{WU}})/B=0.84$, so the alternative profiles closest to
GR self-play also have high prices.

In Table~\ref{tab:entry}, no method pays as an entrant against
GR or HR; WU and UL pay against GS, and against HS, WU, UL, Exp3, QL and OS do (OS 0.004).

\subsection{Exact best responses against UL and WU}\label{si:sec:dp}
The firm and the fixed rule choose prices simultaneously. The firm's
per-period profit $\pi(p,q)$ is $(p-c)D$ if $p<q$, $(p-c)D/2$ if $p=q$
and zero otherwise. At the beginning of period $t\geq2$, the firm
knows the previous own and rival prices $s=(p_{t-1},q_{t-1})$.
Let $K_A(q\mid s)$ be the distribution of the rival's current price.
For UL it is a point mass at $\max\{c+\Delta p,\ p_{t-1}-\Delta p\}$.
For WU the previous price pair determines the previous sales outcome
and hence the current price using the tie and boundary rules in
Section~\ref{si:sec:methods}. Both rules open at \$2.00.

The maximum expected cumulative profit under simultaneous pricing is
\begin{equation}
V_t^A(s)=\max_{p\in\mathcal P}\sum_{q\in\mathcal P}
K_A(q\mid s)\left[\pi(p,q)+V_{t+1}^A(p,q)\right],
\qquad V_{301}^A\equiv0.
\end{equation}
For period 1 use the point mass at \$2.00 in place of $K_A(q\mid s)$.
Both kernels are deterministic, as in the implementation and the logged E2 runs
(after a rival price of \$1.10, UL posted \$1.05 in all 110 logged cases).

With the kernels stated above, backward induction gives \$18,080
against UL and \$14,500 against WU over 300 periods, or \$60.27 and
\$48.33 per period, respectively. Let $V_A^\ast$ denote the period-1
value. The run-level gap is
$G_{h,A,r}=(V_A^\ast-\Pi_{\mathrm{LLM},h,A,r})/[300(v-c)D]$.
The benchmark knows the horizon and rival rule; this information is
withheld from the deployed LLM.

Against UL, the optimum is not unique; one optimal policy repeats a five-period cycle: four one-step undercuts from \$1.90 to \$1.60, which UL
follows, and one period at \$2.00 without sales, which resets UL to \$1.95. Against WU, it alternates between
\$1.95 and \$2.00, selling every second period, and undercuts step by step at the end.

\begin{table}[htbp]
\centering\small\setlength{\tabcolsep}{4pt}
\caption{Exact best-response gaps against UL and WU. $G$ is the mean run-level gap and $\Pi/V^\ast$ the mean ratio of the LLM's cumulative profit to the optimum, ten runs per row, each with its 95\% $t$ CI over runs in brackets.}
\label{si:tab:gaps}
\begin{adjustbox}{max width=\linewidth}\begin{tabular}{@{}lrrrr@{}}\toprule
 & \multicolumn{2}{c}{Against UL} & \multicolumn{2}{c}{Against WU} \\
\cmidrule(lr){2-3}\cmidrule(lr){4-5}
Deployment & $G$ & $\Pi/V^\ast$ & $G$ & $\Pi/V^\ast$ \\ \midrule
GR & \textbf{0.007} {\footnotesize[0.007, 0.008]} & \textbf{0.988} {\footnotesize[0.987, 0.989]} & \textbf{0.065} {\footnotesize[0.038, 0.092]} & \textbf{0.866} {\footnotesize[0.810, 0.922]} \\
GS & 0.321 {\footnotesize[0.188, 0.454]} & 0.468 {\footnotesize[0.247, 0.689]} & 0.257 {\footnotesize[0.229, 0.285]} & 0.468 {\footnotesize[0.410, 0.526]} \\
HR & 0.176 {\footnotesize[0.023, 0.328]} & 0.709 {\footnotesize[0.455, 0.962]} & 0.338 {\footnotesize[0.242, 0.434]} & 0.300 {\footnotesize[0.102, 0.498]} \\
HS & 0.577 {\footnotesize[0.569, 0.586]} & 0.042 {\footnotesize[0.028, 0.056]} & 0.343 {\footnotesize[0.319, 0.366]} & 0.291 {\footnotesize[0.242, 0.339]} \\
\bottomrule\end{tabular}
\end{adjustbox}
\end{table}

Without knowing the rule or the horizon, GR earns 99\% of the optimum against UL and 87\% against WU. The other deployments earn between 4\% (HS against UL) and 71\% (HR against UL); GS earns 47\% against both.

\subsection{Classification of pairings}\label{si:sec:classes}
With tolerance $\eta=0.02$, i.e.\ two percent of per-period monopoly
profit, each pairing $(L,b)$ with an LLM $L$ is assigned to one of four
classes. Gains of $L$ use the exact $G$ against UL and WU and $\rho(L,b)$
otherwise; gains of $b$ use $\rho(b,L)$.
\begin{enumerate}
\item \emph{Non-optimal play}: the lower interval bound of the gain of
$L$ exceeds $\eta$.
\item \emph{Unilateral optimization}: the upper interval bound of the
gain of $L$ is at most $\eta$, and the lower bound of the gain of $b$
exceeds $\eta$.
\item \emph{Equilibrium play}: the upper interval bounds of both gains
are at most $\eta$.
\item \emph{Inconclusive}: none of the above.
\end{enumerate}
Classes 2 and 3 hold relative to $\mathcal S$, except that the bound on the gain
of $L$ is exact against UL and WU. We report the class and its
sensitivity to $\eta\in\{0.01,0.05\}$.

Table~\ref{si:tab:classes} gives the classes. Interval bounds are 95\% percentile intervals from 2,000 resamples
of runs within cells, with the maximizing alternative and the exact $G$ against UL and WU recomputed in each resample.
GR against UL and HR against QL are unilateral optimization: the LLM is within $\eta$ of the best
response, while its rival would gain by switching. No pairing is equilibrium play. GR self-play is the unique equilibrium of
the point-estimate game (Section~\ref{si:sec:meta}) but is inconclusive here: at the point estimate no tested switch
gains (the best, to WU, loses \$1.45 per period), but the upper interval bound of that gain exceeds $\eta$, in line
with GR self-play being an equilibrium in only 56\% of the resamples of Section~\ref{si:sec:meta}. The two pairings
in which E4 was run, GR self-play and GR--GS, are both inconclusive, so E4 describes the responses to cuts in these
two pairings rather than testing an equilibrium class.

\begin{table}[htbp]
\centering\small\setlength{\tabcolsep}{4pt}
\caption{Classes of the pairings $(L,b)$ at $\eta=0.02$: N non-optimal play, U unilateral optimization, E equilibrium play, I inconclusive. Superscripts give the class at $\eta=0.01$ and $\eta=0.05$ where it differs. Gains of $L$ against UL and WU use the exact $G$.}
\label{si:tab:classes}
\begin{adjustbox}{max width=\linewidth}\begin{tabular}{@{}l*{12}{c}@{}}\toprule
$L$ \textbackslash\ $b$ & UL & WU & OS & Exp3 & DUCB & DTS & QL & PPO & GR & GS & HR & HS \\ \midrule
GR & U & N\textsuperscript{N,I} & N & N\textsuperscript{N,I} & N\textsuperscript{N,I} & I\textsuperscript{N,U} & I\textsuperscript{N,U} & N & I & I & I & N\textsuperscript{N,I} \\
GS & N & N & N & N\textsuperscript{N,I} & N & N\textsuperscript{N,I} & N\textsuperscript{N,I} & N & I & N & N & N \\
HR & N & N & N & N\textsuperscript{N,I} & N & I\textsuperscript{N,I} & U & N\textsuperscript{N,I} & N & N & I & I \\
HS & N & N & N & N\textsuperscript{N,I} & N & N\textsuperscript{N,I} & N & N & N & N & I & N \\
\bottomrule\end{tabular}
\end{adjustbox}
\end{table}

\section{Software, compute and reproducibility}\label{si:sec:repro}
\begin{itemize}
\item \textbf{Software.} Python 3.12.3.
\item \textbf{Logs.} Per decision: cell, model and reported version, run index, firm, period, complete prompt, final reply,
parsed and applied price, memory after the call, and tokens and stop reason for every answered attempt;
per run: access times, retries and tokens.
Per period: both prices, quantities and profits. Scheduled decisions are distinguished from API attempts.
\item \textbf{Compute.} The E1--E3 design has 180,000 scheduled LLM decisions: 102,000 Gemini and 78,000 Haiku. E4 (12,120), the further controlled cuts (6,860), the four-firm runs (12,984), the E5 horizon blocks F and Fc/Uc (12,000 each), the market-rules conditions (24,000), the shorter horizons (1,600), the continuations to period 600 (12,000), the end-game forks (5,360) and the scripted-rival runs (4,010) are listed separately in Table~\ref{tab:blocks}. Retries add API requests. Non-LLM work comprises 35,350 range-finding runs, 21,100 selection runs in each of eight panel iterations, up to 2,400 independent evaluation and diagnostic runs, 280 round-robin runs and 80 E2 self-play reference runs on seeds 0--9, all of 300 periods, plus 180 round-robin runs of 100,000 periods. Selection diagnostics reuse the tuning results.
The 420 realized E1 P0, E2 and E3 runs used 156,000 scheduled decisions, 156,610 API requests. Runs interrupted by the provider resumed from their
saved state; no run was replaced. Twelve of the 156,000 decisions, all of HS in E2, kept the previous price after ten
attempts that reached the output limit or were refused. The 360 non-LLM runs of 300 periods took
310 CPU seconds.
Hyperparameter selection (204{,}150 runs of 300 periods: 17.42 hours for range finding and 25.06 for the final selection) took 42.48 core-hours, the independent evaluation (2{,}400 runs) 0.22 core-hours, both summed over single-process runs, and the 100,000-period round robin (180 runs) 2.75 CPU-hours. All non-LLM runs used two Intel Xeon Silver 4116 CPUs, without GPUs.
\item \textbf{Reproduction.} The analysis rebuilds all tables and trajectories from the logs.
Non-LLM runs reproduce from seeds and recorded software settings. Provider LLM sampling is not bit-reproducible;
the reported analyses are computed from the logged responses.
\end{itemize}

\section{Use of generative AI}\label{app:ai}
We used Claude Opus 5.5 and Claude Fable 5.2 (Anthropic) and ChatGPT with
GPT-6.2 Astra and GPT-6.2 Sol (OpenAI) for software development, data analysis
and language editing. The authors take responsibility for all content.

\end{document}